\documentclass{article}
\ifdefined\pdfglyphtounicode
  \pdfglyphtounicode{Delta}{0394}
  \pdfglyphtounicode{Omega}{03A9}
  \pdfglyphtounicode{mu}{03BC}
  \pdfglyphtounicode{mapsto}{21A6}
  \pdfglyphtounicode{summationtext}{2211}
  \pdfglyphtounicode{summationdisplay}{2211}
  \pdfglyphtounicode{producttext}{220F}
  \pdfglyphtounicode{productdisplay}{220F}
  \pdfglyphtounicode{uniontext}{22C3}
  \pdfglyphtounicode{hatwide}{02C6}
  \pdfglyphtounicode{tildewide}{02DC}
  \pdfglyphtounicode{radicalbt}{23B7}
  \pdfglyphtounicode{radicalvertex}{23D0}
  \pdfglyphtounicode{radicaltp}{231C}
  \pdfglyphtounicode{bracehtipdownleft}{23DF}
  \pdfglyphtounicode{bracehtipdownright}{23DF}
  \pdfglyphtounicode{bracehtipupleft}{23DE}
  \pdfglyphtounicode{bracehtipupright}{23DE}
  \begingroup
  \def\mapmathsize#1#2{%
    \pdfglyphtounicode{#1big}{#2}%
    \pdfglyphtounicode{#1Big}{#2}%
    \pdfglyphtounicode{#1bigg}{#2}%
    \pdfglyphtounicode{#1Bigg}{#2}}
  \mapmathsize{parenleft}{0028}
  \mapmathsize{parenright}{0029}
  \mapmathsize{bracketleft}{005B}
  \mapmathsize{bracketright}{005D}
  \mapmathsize{braceleft}{007B}
  \mapmathsize{braceright}{007D}
  \mapmathsize{radical}{221A}
  \endgroup
\fi

\usepackage{microtype,graphicx,booktabs}
\usepackage{xurl}
\usepackage[hyperfootnotes=false]{hyperref}

\usepackage[preprint]{icml2027} % [preprint] [accepted]
\usepackage{amsmath,amssymb,amsthm,mathtools}
\usepackage{multirow}
\usepackage{placeins}
\usepackage{enumitem}
\usepackage[capitalize,noabbrev]{cleveref}

\theoremstyle{plain}
\newtheorem{theorem}{Theorem}
\newtheorem{corollary}[theorem]{Corollary}
\newtheorem{lemma}[theorem]{Lemma}
\newtheorem{proposition}[theorem]{Proposition}
\theoremstyle{definition}
\newtheorem{definition}{Definition}

\theoremstyle{remark}

\newcommand{\Gap}{\operatorname{Gap}}
\newcommand{\Reg}{\operatorname{Reg}}
\newcommand{\E}{\mathbb E}
\newcommand{\ind}{\mathbf 1}

\newcommand{\ours}{DA-FTRL}
\newcommand{\numablkappamax}{1.87}
\newcommand{\numablkappamin}{1.08}

\newcommand{\numablunitmax}{3.2}
\newcommand{\numablunitmin}{1.2}

\newcommand{\numadaptivebelowleducTfour}{8}

\newcommand{\numadaptivebelowliarsfourTfour}{7}

\newcommand{\numbalancedbelowleducTsix}{20}

\newcommand{\numbalancedbelowliarsfourTsix}{21}
\newcommand{\numbenchseeds}{5}

\newcommand{\numcombslopeadaptive}{1.7}

\newcommand{\numcombslopeda}{2.7}
\newcommand{\numcombslopedaterm}{1.1}

\newcommand{\numcostratioleducadaptive}{144}
\newcommand{\numcostratioleducixomd}{246}

\newcommand{\numcostratioliarsfiveadaptive}{264}
\newcommand{\numcostratioliarsfiveixomd}{473}
\newcommand{\numepisoderatioleducadaptive}{17}
\newcommand{\numepisoderatioleducixomd}{25}
\newcommand{\numepisoderatioliarsfouradaptive}{17}
\newcommand{\numepisoderatioliarsfourixomd}{18}

\newcommand{\numgapleducadaptiveTfive}{14.85}
\newcommand{\numgapleducadaptiveTsix}{16.52}
\newcommand{\numgapleducadaptiveTseven}{10.99}

\newcommand{\numhoursleducdaTeight}{3.6}
\newcommand{\numhoursliarsfourdaTeight}{2.6}
\newcommand{\numlateslopeadaptive}{2.3}

\newcommand{\numlateslopeda}{1.5}

\newcommand{\nummaxresidual}{9.6\cdot10^{-8}}
\newcommand{\numperactionmax}{0.13}
\newcommand{\numperactionmin}{0.10}
\newcommand{\numprofilewins}{9}

\newcommand{\numratiokuhnadaptiveTseven}{5.1}

\newcommand{\numratiokuhnixomdTseven}{2.9}

\newcommand{\numratioleducadaptiveTsix}{1.9}
\newcommand{\numratioleducadaptiveTseven}{3.6}

\newcommand{\numratioleducixomdTsix}{1.8}
\newcommand{\numratioleducixomdTseven}{3.8}

\newcommand{\numratioliarsfouradaptiveTsix}{2.7}
\newcommand{\numratioliarsfouradaptiveTseven}{4.8}

\newcommand{\numratioliarsfourixomdTsix}{3.0}
\newcommand{\numratioliarsfourixomdTseven}{5.2}
\newcommand{\numrootrepslopeadaptive}{2.5}

\newcommand{\numrootrepslopeda}{2.1}

\newcommand{\numstepsleducda}{3.2}

\newcommand{\numstepsliarsfiveda}{1.7}
\newcommand{\numtimeratioleducadaptive}{10}
\newcommand{\numtimeratioleducixomd}{12}
\newcommand{\numtimeratioliarsfouradaptive}{11}
\newcommand{\numtimeratioliarsfourixomd}{21}
\newcommand{\numtotalhours}{6.8}
\newcommand{\numtunedcases}{21}
\newcommand{\numtunededgeoffset}{14}

\newcommand{\numtunedgainmaxadaptive}{6.4}

\newcommand{\numtunedgainmaxda}{3.1}
\newcommand{\numtunedgainmaxixomd}{7.5}
\newcommand{\numtunedgainminadaptive}{1.6}

\newcommand{\numtunedgainminda}{1.4}
\newcommand{\numtunedgainminixomd}{2.0}

\newcommand{\numtunedmaxoffset}{1/16}

\newcommand{\numtunedrows}{6}
\newcommand{\numtunedshortfall}{2}
\newcommand{\numtunedsmalloffset}{19}
\newcommand{\numtunedwins}{5}

\newcommand{\numuniformgapleduc}{0.183}
\newcommand{\numuniformgapliarsfour}{0.655}

\newcommand{\numusleducda}{84}
\newcommand{\numusleducdaTseven}{128}



\icmltitlerunning{Learning Nash Equilibria in Unknown Game Trees with Bandit Feedback}
\begin{document}
\twocolumn[
\icmltitle{Learning Nash Equilibria in Unknown Game Trees\texorpdfstring{\\}{} with Bandit Feedback}
\begin{icmlauthorlist}
\icmlauthor{Yuriy Dorn}{a}
\icmlauthor{Nikita Yudin}{b,c}
\icmlauthor{Alexander Gasnikov}{c,d}
\icmlauthor{Nhat Trung Nguyen}{c}
\icmlauthor{Alexander Rogozin}{c}
\icmlauthor{Filipp Molodtsov}{c,e}
\icmlauthor{Fedor Ermolaev}{c}
\end{icmlauthorlist}
\icmlaffiliation{a}{MSU AI Institute}
\icmlaffiliation{b}{HSE University}
\icmlaffiliation{c}{MIRAI}
\icmlaffiliation{d}{Innopolis University}
\icmlaffiliation{e}{YSDA}
\icmlcorrespondingauthor{Nikita Yudin}{nikita.yudin.math@gmail.com}
\icmlkeywords{extensive-form games, imperfect information, bandit feedback, regret minimization, sample complexity, follow the regularized leader}
\vskip 0.3in
]
\printAffiliationsAndNotice{}

\begin{abstract}
We study two-player zero-sum extensive-form games in which neither player knows the tree and each sees only its own trajectory and rewards. We propose depth-adaptive FTRL, which sets learning rates from estimated reach probabilities and the number of distinct actions sampled at each stage. For $H$ stages, rewards in $[0,1]$ per stage and $C$ actions across both players' information sets, it finds an $\varepsilon$-Nash equilibrium with high probability in $\widetilde O(HC/\varepsilon^2)$ episodes, matching the known-tree rate. On a family of deterministic games, Adaptive FTRL with a uniform reference needs $\Omega(H^2C/\varepsilon^2)$ episodes. For small $\varepsilon$, the minimax rate for a given action profile is $\max_{h\in\{1,\dots,H\}}(A_h-1)(H-h+1)^2/\varepsilon^2$ up to logarithmic factors, where $A_h$ is the larger of the two players' action counts at stage $h$, and only the last stage counts for a terminal payoff. With the prescribed parameters, our method attains smaller mean Nash gaps than the earlier unknown-tree methods on Kuhn poker, Leduc poker and Liar's dice at $10^5$, $10^6$ and $10^7$ episodes.
\end{abstract}

\section{Introduction}\label{sec:intro}

A poker player sees how a hand ended, but not what would have happened after a different bet. Can two players who learn only from such outcomes reach equilibrium play, and how many hands do they need if nobody has shown them the game tree?

We study this question for two-player zero-sum extensive-form games with perfect recall. One play of the game, an \emph{episode}, has $H$ stages and pays a reward in $[0,1]$ at each stage. One player maximizes the expected total reward and the other minimizes it. After an episode each player knows only its own trajectory: the information sets it visited, the actions that were available there, the actions it took and the rewards. This is \emph{bandit feedback}. In the \emph{unknown-tree} setting the players start without any description of the game, and information sets and menus are revealed only when they are visited. The quality of a pair of strategies is its \emph{Nash gap}, the sum of what each player could gain by deviating unilaterally. We ask how many episodes are needed until the gap is at most $\varepsilon$ with probability at least $1-\delta$.

\paragraph{Known and unknown trees.}
Let $C=C_X+C_Y$ count the actions of the two players, an action being counted once at every information set where it is available. When the tree is known, Balanced FTRL needs $\widetilde O(HC/\varepsilon^2)$ episodes, a worst-case optimal rate when $C$ is sufficiently large relative to $H$ \citep{fiegel23}. Its regularizer is built from the shape of the tree: for every information set it uses the number of actions in the subtree below. Without the tree this construction is unavailable. The best previous method for unknown trees, Adaptive FTRL \citep{fiegel23}, needs $\widetilde O(H^2C/\varepsilon^2)$ episodes, and its authors ask whether the extra factor $H$ can be saved. Table~\ref{tab:rates} lists the known rates.

\paragraph{This paper.}
We save this factor of $H$ with depth-adaptive FTRL (\ours{}), which attains $\widetilde O(HC/\varepsilon^2)$ without prior knowledge of the tree, and we show that Adaptive FTRL with a uniform reference needs $\Omega(H^2C/\varepsilon^2)$ episodes on a family of deterministic games, even if its rates are changed by constant factors. The analysis also leads to a finer description of what makes a game hard to learn from bandit feedback.

\begin{table*}[t]
\centering\small
\caption{Episodes needed for an $\varepsilon$-Nash equilibrium with high probability, up to logarithmic factors, for small $\varepsilon$. Each of the $H$ stages pays a reward in $[0,1]$. The players have $X,Y$ information sets and $C=C_X+C_Y$ actions in total, with $A_{i,h}$ actions for player $i\in\{X,Y\}$ at stage $h\in[H]=\{1,\dots,H\}$. The third column lists inputs beyond $H$, the budget and confidence. Earlier rates follow \citet[Table~1]{fiegel23}, with fixed menu sizes for IXOMD. The total-action lower bound here assumes $C\ge4H$ (Appendix~\ref{app:caps}).}\label{tab:rates}
\begin{tabular*}{\textwidth}{@{\extracolsep{\fill}}lllc@{}}
\toprule
Method & Reference & Must know & Episodes\\
\midrule
IXOMD & \citet{kozuno21} & menu size & $H^2(X\,C_X+Y\,C_Y)/\varepsilon^2$\\
Balanced OMD & \citet{bai22} & the tree & $H^3C/\varepsilon^2$\\
Balanced FTRL & \citet{fiegel23} & the tree & $HC/\varepsilon^2$\\
Adaptive FTRL & \citet{fiegel23} & number of actions & $H^2C/\varepsilon^2$\\
\quad on the game of Figure~\ref{fig:hard}(b) & \textbf{this paper}, Theorem~\ref{thm:comb} & & at least $H^2C/\varepsilon^2$\\
\midrule
\ours{} & \textbf{this paper}, Corollary~\ref{cor:hc} & nothing & $HC/\varepsilon^2$\\
\quad refined bound & \textbf{this paper}, Theorem~\ref{thm:regret} & & $\bigl(\sum_{i\in\{X,Y\}}\sum_{h=1}^{H}\sqrt{A_{i,h}}\bigr)^2/\varepsilon^2$\\
\midrule
Lower bound, at most $C$ actions & \citet{fiegel23} & & $HC/\varepsilon^2$\\
Lower bound, $A_{i,h}$ actions per stage & \textbf{this paper}, Theorem~\ref{thm:profile} & & $\max\limits_{\substack{i\in\{X,Y\}\\h\in[H]}}(A_{i,h}-1)(H-h+1)^2/\varepsilon^2$\\
\bottomrule
\end{tabular*}
\end{table*}

\subsection{Main Ideas}\label{sec:ideas}

\paragraph{Balance against observed reach, not against the tree.}
An action $e$ is sampled with probability $q(e)\,p(e)$: the mass $q(e)$ that the player's plan puts on it, times the \emph{reach} $p(e)$, the probability that chance and the opponent lead the player to its information set. For $q(e)>0$, dividing the sampled loss by $q(e)$ gives an unbiased estimate whose second moment can be as large as $p(e)/q(e)$. This favors smaller steps for actions reached often. Balanced methods read a proxy for the reach off the tree. We estimate the cumulative reach $n_t(e)$ of every sampled action from the same episodes and use the learning rate
\[
 \eta_t(e)=\frac{r}{1+r^2\,n_t(e)},
\]
where $r$ is a scale common to the stage. The rate lies between $r/2$ and $r$ while $r^2n_t(e)\le1$. Above this threshold it is within a factor of two of $1/(r\,n_t(e))$.

\paragraph{One scale per stage, set by what has been sampled.}
The right scale for a stage with $A$ actions is $\sqrt{A/T}$, but $A$ is unknown. We use $r_{h,t}=\sqrt{(1+V_h(t))/T}$, where $V_h(t)$ is the number of distinct actions sampled so far at stage $h$. Because the scale grows during learning, each new piece of regularization is a divergence centered at the plan just played, so that a larger scale never penalizes that plan.

\paragraph{A decision costs its remaining horizon squared.}
The two games of Figure~\ref{fig:hard}(a) have the same number of actions. In the first the player chooses between two actions at the first stage and one random outcome is paid at every stage; in the second it chooses among $H+1$ actions at the last stage. The first needs about $H^2/\varepsilon^2$ episodes and the second about $H/\varepsilon^2$: a choice with $d$ stages to go can change the total reward by $d$, while an episode still gives one sample. By Theorem~\ref{thm:profile}, the worst case over games with $A_{i,h}$ actions at stage $h$ is governed by $\max_{i\in\{X,Y\},\,h\in[H]}(A_{i,h}-1)(H-h+1)^2$, where $[H]=\{1,\dots,H\}$, and \ours{} attains it without knowing the counts.

\paragraph{Coupling rates along a path costs a factor $H$.}
Adaptive FTRL penalizes, at every information set, the departure of the local action distribution from uniform, with a rate tied to all information sets below. Along $H$ consecutive decisions these penalties add up. Theorem~\ref{thm:comb} turns this into a lower bound of $\Omega(H^2C/\varepsilon^2)$ episodes on the deterministic game of Figure~\ref{fig:hard}(b), for all rates up to constant multiples of the prescribed ones.

\paragraph{Contributions.}
(i) The method \ours{} (Algorithm~\ref{alg:player}), whose only inputs are $H$, $T$ and $\delta$. (ii) Theorem~\ref{thm:regret}: the regret of each player is at most $22I\sum_{h=1}^{H}\sqrt{TV_h}+25I^2\sum_{h=1}^{H}V_h$, where $V_h$ counts the actions sampled at stage $h$ and $I=O(\ln(HT/\delta))$ with the natural logarithm $\ln$; hence $\widetilde O(HC/\varepsilon^2)$ episodes suffice (Corollary~\ref{cor:hc}). (iii) The minimax complexity for prescribed per-stage action counts (Theorem~\ref{thm:profile}) and for terminal payoffs (Corollary~\ref{cor:terminal}). (iv) A lower bound for Adaptive FTRL (Theorem~\ref{thm:comb}). (v) A Newton method with linear cost per iteration for bounded menus (Section~\ref{sec:implementation}) and experiments on synthetic families and card games (Section~\ref{sec:experiments}).

\subsection{Related Work}\label{sec:related}

Counterfactual regret minimization \citep{zinkevich07,lanctot09} underlies the strongest poker programs \citep{bowling15,moravcik17,brown18}, and first-order methods on the sequence form \citep{vonstengel96,koller96} rely on dilated regularizers \citep{hoda10,kroer20,farina21dgf,fan24,soleymani26}. These methods traverse the tree or receive full loss vectors. With trajectory feedback, \citet{farina20} and \citet{farinaBLO21} obtained sublinear regret, and \citet{farina21} did so when the decision problem is revealed during play. \citet{kozuno21} gave the first high-probability $\widetilde O(1/\sqrt T)$ rate, using implicit exploration \citep{kocak14,neu15}. Balanced exploration, which uses the tree, led to the rates of \citet{bai22} and to the optimal rate of \citet{fiegel23}. Other work treats correlated equilibria \citep{song22}, local updates \citep{fiegel24} and last-iterate guarantees \citep{cai23,zhao25,fiegel25,fiegel26}. None of these removes the factor $H$ for unknown trees. Our lower bounds combine the change-of-measure argument for bandits \citep{auer02,kaufmann16} with one uncertain outcome that is paid at all remaining stages, as in \citet{fiegel23} and in hard instances for Markov decision processes and Markov games \citep{azar13,bai20,sidford20,domingues21,jin21,liu21}. Appendix~\ref{app:related} gives a longer discussion.

\section{Setting}\label{sec:model}

\subsection{Games and Feedback}

\begin{definition}[Game]\label{def:game}
A finite game tree has two players, $X$ and $Y$, and $H$ stages. At stage $h\in[H]$ each player $i\in\{X,Y\}$ observes an \emph{information set} $x$ and its \emph{menu} $\mathcal A(x)$ of legal actions, and both players act simultaneously. Given the history and both actions, chance determines the reward $R_h\in[0,1]$ and the next node. The initial state can also be random. Chance uses the same conditional laws and fresh randomness in each episode. Under \emph{perfect recall}, all histories leading to $x$ have the same sequence of that player's earlier information sets and actions.
\end{definition}

Player $X$ maximizes the expected total reward $\sum_{h=1}^{H}R_h$ and player $Y$ minimizes it; their stage losses are $1-R_h$ and $R_h$. A menu with one action is a \emph{forced move}. Turn-based games fit the definition by giving the inactive player forced moves, and shorter plays are completed with forced moves and zero rewards. Throughout, $\ln$ is the natural logarithm, $\log_2$ the logarithm to base two and $\exp$ the exponential function.

\begin{definition}[Bandit feedback in an unknown tree]\label{def:feedback}
Before learning, the players know $H$, the number of episodes $T$ and a failure probability $\delta\in(0,1)$, and nothing else about the game. In each episode a player observes, at every stage, its information set $x$ and the menu $\mathcal A(x)$, chooses an action, and at the end of the episode receives its stage losses. Names of information sets and actions persist across visits. The opponent's trajectory and chance draws are private.
\end{definition}

\subsection{Plans, Masses and Reach}

Fix a player and let $\mathcal X$ be its set of information sets. An \emph{action coordinate} is a pair $e=(x,a)$ with $x\in\mathcal X$ and $a\in\mathcal A(x)$; we simply say \emph{action}. The letter $e$ always denotes an action and never the base of $\exp$. Let $\mathcal E_{h}$ be the set of actions at stage $h$ that are reachable under some pair of strategies, $\mathcal E=\bigcup_{h=1}^{H}\mathcal E_h$, and $A_{i,h}=|\mathcal E_h|$ for player $i$, so that $C=\sum_{i\in\{X,Y\}}\sum_{h=1}^{H}A_{i,h}$. A behavioral strategy $\pi$ gives the probability $\pi^x(a)$ of $a$ at $x$. By perfect recall, $x$ determines the player's earlier actions; the \emph{realization mass} $q(e)$ is the product of the player's action probabilities along this sequence, including $\pi^x(a)$. Write $\operatorname{par}(x)$ for the action that immediately precedes $x$, with $q(\operatorname{par}(x))=1$ if there is none. The vector $q$ is a \emph{realization plan}; the set $Q$ of all plans is the polytope \citep{vonstengel96} of vectors with, for all $x\in\mathcal X$ and $a\in\mathcal A(x)$,
\begin{equation}\label{eq:flow}
 q(x,a)\ge0,\qquad\sum_{a\in\mathcal A(x)}q(x,a)=q(\operatorname{par}(x)).
\end{equation}
For positive parent mass, division by it recovers $\pi^x(a)$. At zero mass we use uniform play.

\begin{figure}[t]
\centering
\includegraphics[width=\columnwidth]{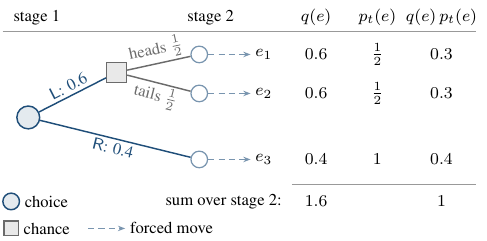}
\caption{Mass and reach. The player chooses $\mathsf L$ with probability $0.6$; after $\mathsf L$ a fair coin gives a private signal, and stage two has only forced moves $e_1,e_2,e_3$. Both $e_1$ and $e_2$ carry the mass of $\mathsf L$, while chance sends half of the plays of $\mathsf L$ to each.}\label{fig:mass}
\end{figure}

In episode $t$, condition on the past and on both players' current strategies. For $e=(x,a)$ let the \emph{reach} $p_t(e)$ be the probability of arriving at $x$ if the player takes all actions leading to $x$ with certainty; it accounts for chance and the opponent only. Let $\ell_t(e)$ be $p_t(e)$ times the conditional expected stage loss of $a$ at $x$, with $\ell_t(e)=0$ if $p_t(e)=0$. Under any plan $q$, action $e$ is sampled with probability $q(e)p_t(e)$ and contributes $q(e)\ell_t(e)$ to the expected loss, and exactly one action is sampled per stage:
\begin{equation}\label{eq:mass}
 0\le\ell_t(e)\le p_t(e)\le1,\qquad\sum_{e\in\mathcal E_h}q(e)\,p_t(e)=1 .
\end{equation}
In Figure~\ref{fig:mass}, $q(e_1)=0.6$ and $p_t(e_1)=\tfrac12$.

\subsection{Nash Gap and Regret}

Let $J(q_X,q_Y)$ be the expected total reward; it is linear in each plan.

\begin{definition}[Nash gap and $(\varepsilon,\delta)$-learning]\label{def:gap}
The Nash gap of a pair of plans is
\[
 \Gap(q_X,q_Y)=\max_{u\in Q_X}J(u,q_Y)-\min_{v\in Q_Y}J(q_X,v)\ \ge0 .
\]
A learning rule with budget $T$ is $(\varepsilon,\delta)$-correct on a game if the pair it returns after $T$ episodes satisfies $\Pr\{\Gap\le\varepsilon\}\ge1-\delta$.
\end{definition}

Let $q_{i,t}$ be the plan of player $i$ in episode $t$ and $\ell_{i,t}$ its loss vector from~\eqref{eq:mass}. The \emph{regret} of player $i$ is
\[
 \Reg_i(T)=\max_{u\in Q_i}\sum_{t=1}^T\langle q_{i,t}-u,\ell_{i,t}\rangle .
\]
The opponent may adapt to earlier episodes. In self-play both players learn from the same episodes, and for the averages $\bar q_i=\frac1T\sum_{t=1}^{T}q_{i,t}$ linearity gives
\begin{equation}\label{eq:online-to-batch}
 T\,\Gap(\bar q_X,\bar q_Y)=\Reg_X(T)+\Reg_Y(T).
\end{equation}
Each player can play $\bar q_i$ by drawing one of its $T$ plans uniformly and using it for a whole episode \citep{kuhn53}.

\section{Depth-Adaptive FTRL}\label{sec:alg}

We describe the update of one player and omit its index.

\subsection{Estimates from One Episode}\label{sec:estimates}

Let $Y_t(e)\in\{0,1\}$ indicate that $e$ is sampled in episode $t$, and let $z_t(e)\in[0,1]$ be the stage loss observed there, or zero off the path. When $q_t(e)>0$, the ratio $Y_t(e)/q_t(e)$ estimates the reach $p_t(e)$ without bias but can have high variance. \emph{Implicit exploration} \citep{kocak14,neu15} adds an offset $g_t(e)>0$ to the denominator:
\begin{equation}\label{eq:estimates}
 \widehat p_t(e)=\frac{Y_t(e)}{q_t(e)+g_t(e)},\qquad
 \widetilde\ell_t(e)=z_t(e)\,\widehat p_t(e).
\end{equation}
Before episode $t$ the player holds the cumulative estimates
\[
 n_t(e)=\sum_{s=1}^{t-1}\widehat p_s(e),\qquad G_t(e)=\sum_{s=1}^{t-1}\widetilde\ell_s(e),
\]
of the reach and of the loss of every action it has sampled.

\subsection{Scales, Rates and Offsets}

Let $V_h(t)$ be the number of distinct actions sampled at stage $h$ before episode $t$. Only the action taken counts, even though the whole menu is visible. With the confidence factor
\begin{equation}\label{eq:I}
 I=\ln\frac{4HT\log_2(8+28T)}{\delta},
\end{equation}
the scale of stage $h$, the learning rate of an action $e$ at that stage and its offset are
\begin{align}
 r_{h,t}&=\sqrt{\frac{1+V_h(t)}{T}},\label{eq:scale}\\
 \eta_t(e)&=\frac{r_{h,t}}{1+r_{h,t}^2\,n_t(e)},\label{eq:rate}\\
 g_t(e)&=\bigl(\kappa+2I\,r_{h,t}\bigr)\,\eta_t(e),\label{eq:offset}
\end{align}
where $\kappa>0$ controls exploration. We use $\kappa=1$. At a fixed scale $r_{h,t}$ the rate equals $r_{h,t}$ at $n_t(e)=0$ and decreases as $n_t(e)$ grows. The product $r_{h,t}^2n_t(e)$ compares $n_t(e)$ with the balanced share $T/(1+V_h(t))$. The offset is proportional to the rate, as in the bandit case. The term $2I r_{h,t}$ helps control the reach estimates after the first visit (Appendix~\ref{app:regret}).

\subsection{Objective and Algorithm}

\begin{figure*}[t]
\centering
\includegraphics[width=\textwidth]{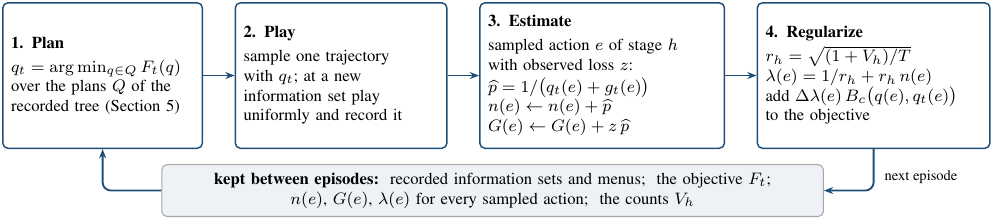}
\caption{One episode of \ours{} for one player. The shaded box lists what is kept between episodes. Statistics are attached to sampled actions only, so the player never needs a part of the tree that it has not visited.}\label{fig:flow}
\end{figure*}

An action enters the regularizer when it is first sampled. Its weight is the inverse rate,
\begin{equation}\label{eq:weights}
 \lambda_t(e)=\frac{\ind\{n_t(e)>0\}}{\eta_t(e)} .
\end{equation}
To measure the cost of moving mass from $v$ to $u$ we use the shifted entropy divergence
\[
 B_c(u,v)=(u+c)\ln\frac{u+c}{v+c}-u+v,\qquad c=\frac{4I}{9T},
\]
which is nonnegative, vanishes at $u=v$ and has a finite derivative at $u=0$. Let $\Delta\lambda_s(e)=\lambda_{s+1}(e)-\lambda_s(e)$. At the start of episode $t$ the player minimizes over $q\in Q$
\begin{equation}\label{eq:objective}
 F_t(q)=\langle q,G_t\rangle+\sum_{s=1}^{t-1}\sum_{e\in\mathcal E}\Delta\lambda_s(e)\,B_c\bigl(q(e),q_s(e)\bigr).
\end{equation}
Every increment of regularization is centered at the plan $q_s$ that was played when it was added. The increments can have either sign, but they telescope. Thus $F_t$ is the sum of an affine function and $\sum_{e\in\mathcal E}\lambda_t(e)(q(e)+c)\ln(q(e)+c)$ and is convex on~\eqref{eq:flow}. Algorithm~\ref{alg:player} states the method and Figure~\ref{fig:flow} shows one episode.

\begin{algorithm}[t]
\caption{Depth-adaptive FTRL (\ours{}) for one player}\label{alg:player}
\begin{algorithmic}[1]
\REQUIRE stages $H$, budget $T$, failure probability $\delta$
\STATE \textbf{Initialize:} empty record; $n\equiv0$, $G\equiv0$, $\lambda\equiv0$; $V_h=0$ for all $h\in[H]$
\FOR{episode $t=1,\dots,T$}
\STATE \textit{Plan.} $q_t\leftarrow\arg\min_{q\in Q}F_t(q)$ on the recorded tree \hfill(Section~\ref{sec:implementation})
\STATE \textit{Play.} At a recorded information set play $q_t$; at a new one play uniformly and record it with its menu
\FOR{each stage $h$, sampled action $e$, loss $z$}
\STATE compute $r_{h,t}$, $\eta_t(e)$, $g_t(e)$ by \eqref{eq:scale}--\eqref{eq:offset}
\STATE $\widehat p\leftarrow1/(q_t(e)+g_t(e))$
\STATE $n(e)\leftarrow n(e)+\widehat p$;\quad $G(e)\leftarrow G(e)+z\,\widehat p$
\STATE \textbf{if} $e$ is sampled for the first time \textbf{then} $V_h\leftarrow V_h+1$
\ENDFOR
\STATE \textit{Regularize.} For every action whose weight \eqref{eq:weights} changed (the sampled actions, and all sampled actions of a stage whose count $V_h$ grew), add $\Delta\lambda_t(e)\,B_c(q(e),q_t(e))$ to the objective
\ENDFOR
\STATE \textbf{return} $\bar q=\frac1T\sum_{t=1}^Tq_t$
\end{algorithmic}
\end{algorithm}

\paragraph{The recorded tree suffices.}
Every recorded information set has its predecessors on record. Actions that were never sampled have zero loss estimate and zero weight, so a plan on the recorded part extends to the rest of the tree by uniform play without changing the objective. Remaining ties are broken by splitting mass equally among unsampled actions of a menu.

\paragraph{Forced moves and terminal payoffs.}
Two refinements use structure that is visible to the player. First, a forced move repeats the mass of the last \emph{strategic} action before it, the last action chosen from a menu of at least two actions. Forced actions at a stage that follow the same strategic action can therefore share one estimate and one weight, even if private signals separate them (\emph{pooling}, Proposition~\ref{prop:pool}). Second, if the players know that only the reward of the last stage varies, as in most card games, they apply the update to the last stage alone (Corollary~\ref{cor:terminal}). Both variants keep the constraints~\eqref{eq:flow} at every stage.

\section{Guarantees}\label{sec:bounds}

\subsection{Regret and Episode Complexity}

\begin{theorem}[Regret of \ours{}]\label{thm:regret}
Let $V_{i,h}$ be the number of distinct actions sampled by player $i$ at stage $h$ during $T$ episodes of self-play, and let $I$ be as in~\eqref{eq:I}. With probability at least $1-\delta$, simultaneously for both players,
\begin{equation}\label{eq:reg}
 \Reg_i(T)\le22\,I\sum_{h=1}^H\sqrt{T\,V_{i,h}}+25\,I^2\sum_{h=1}^HV_{i,h},
\end{equation}
and consequently
\begin{equation}\label{eq:gap}
 \Gap(\bar q_X,\bar q_Y)\le\sum_{i\in\{X,Y\}}\sum_{h=1}^{H}\Bigl(\frac{22\,I}{\sqrt T}\sqrt{V_{i,h}}+\frac{25\,I^2}{T}V_{i,h}\Bigr).
\end{equation}
The bound~\eqref{eq:reg} holds for each player against an arbitrary adaptive opponent.
\end{theorem}

At stage $h$ the second term is smaller than the first when $T\ge2I^2V_{i,h}$ and $V_{i,h}>0$. It never exceeds $25I^2\sqrt{TV_{i,h}}$ since $V_{i,h}\le T$. Since $V_{i,h}\le\min\{A_{i,h},T\}$, the bound adapts to the part of the tree that play reaches. Stages before a player's first choice can be dropped from both sums (Corollary~\ref{cor:strategic}). Appendix~\ref{app:regret} proves a version with explicit dependence on $\kappa$ (Proposition~\ref{apd:general}); with $\kappa=\sqrt I$ the leading coefficient becomes $O(\sqrt I\ln(1+T))$, giving linear dependence on $\ln(1/\delta)$ up to iterated logarithms (Corollary~\ref{cor:confidence}).

\begin{corollary}[Unknown trees at the known-tree rate]\label{cor:hc}
For every $\varepsilon\in(0,H]$, \ours{} is $(\varepsilon,\delta)$-correct on every game with $C$ actions whenever
\[
 T\ \ge\ \frac{4000\,I^2\,HC}{\varepsilon^2}.
\]
\end{corollary}
\begin{proof}
There are $2H$ pairs $(i,h)$, so the Cauchy--Schwarz inequality gives $\sum_{i\in\{X,Y\}}\sum_{h=1}^{H}\sqrt{V_{i,h}}\le\sqrt{2HC}$, and $\sum_{i\in\{X,Y\}}\sum_{h=1}^{H}V_{i,h}\le C$. Under the stated condition the first part of~\eqref{eq:gap} is at most $22\sqrt{2}\,\varepsilon/\sqrt{4000}=22\varepsilon/\sqrt{2000}<\varepsilon/2$, because $44^2=1936<2000$, and the second part is at most $25\varepsilon^2/(4000H)\le\varepsilon/160$, because $\varepsilon\le H$.
\end{proof}

When every menu has at least two actions, perfect recall gives $A_{i,h+1}\ge2A_{i,h}$, the sum of square roots is geometric, and $\widetilde O(C/\varepsilon^2)$ episodes suffice (Corollary~\ref{cor:branch}).

\subsection{Minimax Complexity by Depth Profile}

Perfect recall makes $A_{i,h}$ nondecreasing in $h$: after completion with forced moves, different actions have different continuations. We therefore describe a class of games by nondecreasing integer bounds.

\begin{definition}[Profile class and minimax complexity]\label{def:class}
For $\boldsymbol a=(a_{i,h})$ with $1\le a_{i,1}\le\dots\le a_{i,H}$, let $\mathcal G(\boldsymbol a)$ be the set of games with $A_{i,h}\le a_{i,h}$ for all $i\in\{X,Y\}$ and $h\in[H]$. The minimax episode complexity $N^*_{\boldsymbol a}(\varepsilon,\delta)$ is the smallest budget $T$ for which some learning rule is $(\varepsilon,\delta)$-correct on every game of $\mathcal G(\boldsymbol a)$. With $d_h=H-h+1$ the number of stages from $h$ on, put
\begin{equation}\label{eq:profile-scale}
 \Phi(\boldsymbol a)=\max_{i\in\{X,Y\},\,h\in[H]}\,(a_{i,h}-1)\,d_h^2 ,
\end{equation}
and let $h_*$ be the earliest stage attaining the maximum.
\end{definition}

\begin{theorem}[Minimax episode complexity]\label{thm:profile}
Suppose that $\Phi(\boldsymbol a)>0$. For $0<\delta\le\frac18$ and $0<\varepsilon\le d_{h_*}/16$,
\[
 \frac{\Phi(\boldsymbol a)}{128\,\varepsilon^2}\ln\frac1\delta\ \le\ N^*_{\boldsymbol a}(\varepsilon,\delta)\ \le\ \widetilde O\!\Bigl(\frac{\Phi(\boldsymbol a)}{\varepsilon^2}\Bigr).
\]
\ours{} attains the upper bound without knowing $\boldsymbol a$ or either tree. The lower bound holds even if both trees are known to the learner, the counts are exact ($A_{i,h}=a_{i,h}$), and the players share their observations. If $\Phi(\boldsymbol a)=0$ every pair of strategies has zero gap.
\end{theorem}

\begin{figure*}[t]
\centering
\includegraphics[width=\textwidth]{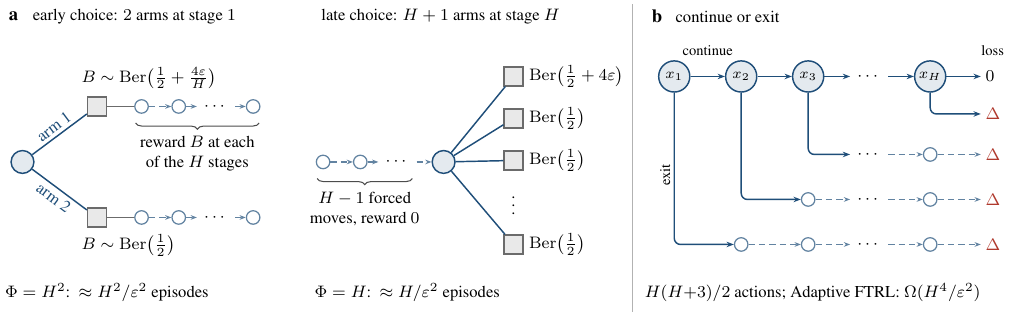}
\caption{Hard instances. (a) Two games with $2H$ actions for the learner; shaded circles are choices, squares are chance outcomes and dashed arrows are forced moves. In the early-choice game one Bernoulli draw of the chosen arm is paid at all $H$ stages, in the late-choice game the draw of one of $H+1$ arms is paid once. (b) The continue-or-exit game of Theorem~\ref{thm:comb}: exiting at any stage costs $\Delta$ at the end, continuing through all $H$ decisions costs nothing.}\label{fig:hard}
\end{figure*}

\paragraph{Why the remaining horizon is squared.}
Give one player $k=a_{i,h_*}$ actions at stage $h_*$ and force all other moves (Figure~\ref{fig:hard}(a)). Each action is a bandit arm: one arm pays a Bernoulli outcome with mean $\frac12+4\varepsilon/d$, $d=d_{h_*}$, the others have mean $\frac12$, and the outcome is paid at each of the $d$ remaining stages. For a minimizing player we complement the rewards. The best arm gains $4\varepsilon$ in expectation, so a gap of at most $\varepsilon$ requires probability at least $\frac34$ on it. An episode gives one sample of one arm, and detecting a shift of $4\varepsilon/d$ in a mean takes order $d^2/\varepsilon^2$ samples per arm (Appendix~\ref{app:profile}). For the upper bound, Theorem~\ref{thm:regret} and $\sqrt{V_{i,h}}\le\sqrt{2\Phi(\boldsymbol a)}/d_h$ from the first choice onward leave a harmonic sum.

\begin{corollary}[Terminal payoff]\label{cor:terminal}
Suppose the rewards before stage $H$ are known constants. For $0<\delta\le\frac18$ and $0<\varepsilon\le\frac1{16}$ the minimax episode complexity over $\mathcal G(\boldsymbol a)$ is $\widetilde\Theta(\max_{i\in\{X,Y\}}(a_{i,H}-1)/\varepsilon^2)$. It is attained by \ours{} applied to the last stage, whose regret is at most $22I\sqrt{TV_{i,H}}+25I^2V_{i,H}$ with $H=1$ in~\eqref{eq:I}.
\end{corollary}

For a terminal payoff the number of stages disappears from the rate, and only actions that can end an episode count: the early choice of Figure~\ref{fig:hard}(a) then needs $\widetilde\Theta(1/\varepsilon^2)$ episodes instead of $H^2/\varepsilon^2$.

\begin{proposition}[Pooling forced moves]\label{prop:pool}
Label an action at stage $h$ by $(h,s)$, where $s$ is the last strategic action up to and including it, and run Algorithm~\ref{alg:player} with one estimate and one weight per label, using the mass $q(s)$. Before the first choice take $s=\bot$ and $q(\bot)=1$. Then Theorem~\ref{thm:regret} holds with the number $W_{i,h}\le V_{i,h}$ of sampled labels in place of $V_{i,h}$, and Theorem~\ref{thm:profile} and Corollary~\ref{cor:terminal} hold with bounds on the numbers of labels in place of $\boldsymbol a$.
\end{proposition}

\begin{table}[t]
\centering\footnotesize
\setlength{\tabcolsep}{3pt}
\caption{Minimax episode complexity in four settings, for $0<\delta\le\frac18$ and small $\varepsilon$ (logarithmic factors omitted). For total budgets each player has at most $a$, respectively $b$, actions, and $K(v)=(v-H)\min\{v-H,H\}$. The last row is an upper bound.}\label{tab:settings}
\begin{tabular*}{\columnwidth}{@{\extracolsep{\fill}}lcl@{}}
\toprule
Setting & Episodes & Result\\
\midrule
Stage rewards, profile $\boldsymbol a$ & $\max\limits_{\substack{i\in\{X,Y\}\\h\in[H]}}(a_{i,h}-1)d_h^2/\varepsilon^2$ & Thm.~\ref{thm:profile}\\
Terminal payoff & $\max_{i\in\{X,Y\}}(a_{i,H}-1)/\varepsilon^2$ & Cor.~\ref{cor:terminal}\\
Total budgets $a,b$ & $(K(a)+K(b))/\varepsilon^2$ & Thm.~\ref{thm:cap-complexity}\\
All menus of size $\ge2$ & $C/\varepsilon^2$ & Cor.~\ref{cor:branch}\\
\bottomrule
\end{tabular*}
\end{table}

Table~\ref{tab:settings} collects these rates together with those for total action budgets, whose lower bound is due to \citet{fiegel23}, and for branching trees (Appendix~\ref{app:caps}). Appendix~\ref{app:stop} gives a stopping rule for players who do not know the size of the tree.

\subsection{A Lower Bound for Adaptive FTRL}\label{sec:separation}

Adaptive FTRL \citep[Algorithm~2]{fiegel23} uses the estimates~\eqref{eq:estimates} with offset $\gamma/(1+n_t(e))$ and minimizes
\[
 \langle q,G_t\rangle+\sum_{x\in\mathcal X}\frac{q(\operatorname{par}(x))}{\eta_t(x)}\,D_{\mathrm{KL}}\bigl(\pi_q^x\,\|\,\pi^{0,x}\bigr),
\]
where $\pi_q^x$ is the action distribution of $q$ at $x$ and $\pi^{0,x}$ a reference, here uniform. The local rate $\eta_t(x)$ is a base rate $\eta$ divided by one plus the largest average of $n_t$ over a menu at $x$ or at any information set below $x$. Theorem~5.1 of \citet{fiegel23} prescribes, for a player with $A$ actions and $\iota=\ln(3AT/\delta_0)$, $v=1+\log_2(1+T)$,
\[
 \eta_0=2\sqrt{\frac{\iota T}{vA}},\qquad\gamma_0=\sqrt{\frac{2\iota HT}{vA}} .
\]

\paragraph{The continue-or-exit game.}
At each of $H$ stages the row player chooses between continuing and exiting, until its first exit; afterwards it has only forced moves and remembers the exit stage (Figure~\ref{fig:hard}(b)). Continuing to the end costs nothing, an exit costs $\Delta$ at stage $H$, and the column player has one strategy. The row player has $A_0=H(H+3)/2$ actions; to reach any $A\ge A_0$, the last move after an exit at stage one is given $A-A_0$ additional actions with the same loss.

\begin{theorem}[Adaptive FTRL needs $H^2C/\varepsilon^2$ episodes]\label{thm:comb}
Fix $\delta_0\in(0,1)$ and $M,N>0$. There are $c_0>0$ and $H_0$, depending only on $\delta_0,M,N$, such that for every $H\ge H_0$, $A\ge A_0$ and $0<\varepsilon\le\frac1{16}$ and integer $1\le T\le c_0H^2A/\varepsilon^2$, Adaptive FTRL with the uniform reference and any base parameters $0<\eta\le M\eta_0$, $0<\gamma\le N\gamma_0$ satisfies, in the game above with $\Delta=16\varepsilon$,
\[
 \Pr\bigl\{\Gap(\bar q_X,\bar q_Y)\ge2\varepsilon\bigr\}\ge\tfrac34.
\]
\end{theorem}

Since $C=A+H$, Adaptive FTRL needs $\Omega(H^2C/\varepsilon^2)$ episodes on this family. At $A=A_0$ this is $\Omega(H^4/\varepsilon^2)$, whereas \ours{} needs $\widetilde O(H^3/\varepsilon^2)$ episodes in its general form and $\widetilde O(H/\varepsilon^2)$ in its terminal form.

\paragraph{Where the factor $H$ comes from.}
The uniform plan reaches the end with probability $2^{-H}$. A plan that continues to the end with probability at least $\frac12$ pays a relative entropy of at least $(H/2-1)\ln2$, summed over the path, before the inverse rates are applied, whereas the uniform plan pays only its estimated loss. Frequent continuation raises all inverse rates on the path to order $T/\eta$, which makes the path more expensive than uniform play as long as $\eta\Delta\le H/2048$ (Appendix~\ref{app:published-lower}).

\subsection{Proof Idea for Theorem~\ref{thm:regret}}\label{sec:sketch}

The regret splits into the regret on the estimated losses, the loss removed by the offsets, the estimation error of the comparator and a martingale term. For the first, the stability of an update at $e$ costs at most $\widehat p_t(e)\,\eta_{t+1}(e)/2$, which sums to $\sqrt{T/j}$ times a logarithm over the visits to the $j$th sampled action of a stage, and to order $\sqrt{TV_h}$ over $j\in[V_h]$. The penalty of a comparator $u$ at stage $h$ depends on $\sum_{e\in\mathcal E_h:\,n_{T+1}(e)>0}u(e)/\eta_{T+1}(e)$. With $r=r_{h,T+1}$ this sum is at most $V_h/r+r\sum_{e\in\mathcal E_h}u(e)\,n_{T+1}(e)$. By~\eqref{eq:mass} the true cumulative reaches satisfy $\sum_{e\in\mathcal E_h}u(e)\sum_{t=1}^{T}p_t(e)=T$ for \emph{every} plan $u$, so if $n$ tracks the reach, the penalty is of order $V_h/r+rT\approx\sqrt{TV_h}$. The main work is to show $n_t(e)\le2\sum_{s=1}^{t-1}p_s(e)+O(I\sqrt{T/j})$ for all sampled actions at once. Which action is discovered at a first visit depends on the draw of that episode, so we condition on the first visit and run a supermartingale argument from there.

\section{Implementation}\label{sec:implementation}

By~\eqref{eq:objective}, the plan $q_t$ minimizes
\begin{equation}\label{eq:subproblem}
 \sum_{e\in\mathcal E}\Bigl(\alpha_t(e)\,q(e)+\lambda_t(e)\,(q(e)+c)\ln(q(e)+c)\Bigr)
\end{equation}
over the plans of the recorded tree, where $\alpha_t(e)=G_t(e)-\lambda_t(e)-\sum_{s=1}^{t-1}\Delta\lambda_s(e)\ln(q_s(e)+c)$. Three numbers per sampled action, $\alpha_t(e)$, $\lambda_t(e)$ and $n_t(e)$, summarize the history. The Hessian is diagonal and the flow constraints link each menu to one parent action.

\paragraph{A Newton step in two passes.}
A leaf-to-root pass computes the marginal costs and curvatures of the quadratic model. With positive effective curvatures $\chi_a$ and no active bounds, a menu $\mathcal A(x)$ with marginal costs $\mu_a$ passes the curvature $\kappa_x=1/\sum_{a\in\mathcal A(x)}\chi_a^{-1}$ and the price $\nu_x=\kappa_x\sum_{a\in\mathcal A(x)}\mu_a/\chi_a$ to its parent. A root-to-leaf pass distributes each change in parent mass among the actions of the menu. We handle local bounds by water filling. For bounded menu sizes the two passes take linear time in the number of recorded actions (Appendix~\ref{app:solver}).

\paragraph{Certificate and warm start.}
The first pass also gives the Frank--Wolfe gap $\max_{v\in Q}\langle\nabla F_t(q),q-v\rangle$, which enters the regret additively (Appendix~\ref{app:approx}). We target $10^{-7}$ and start each solve from the preceding plan. Only the component of the sampled path needs an update unless the episode changes a stage's scale. Table~\ref{tab:timing} reports the iteration counts.

\section{Experiments}\label{sec:experiments}

We compare \ours{} with the two published methods for unknown trees, IXOMD and Adaptive FTRL, and with Balanced FTRL, which needs the tree and serves as a reference. The main comparison uses the published parameter formulas with $\delta=0.05$. Each budget $T$ is a separate run, and we report the exact Nash gap of the average plans as the mean over five seeds with a $95\%$ Student-$t$ interval (details in Appendix~\ref{app:experiments}). The code of the experiments is in the GitHub repository\footnote{\url{https://github.com/neyudin/Adaptive-FTRL}}.

\begin{figure}[t]
\centering
\includegraphics[width=\columnwidth]{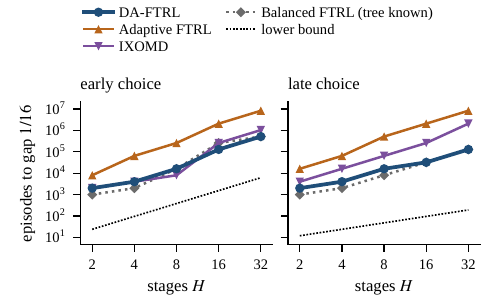}
\caption{Scaling with the horizon in the two games of Figure~\ref{fig:hard}(a): the smallest budget on a doubling grid at which the mean gap over five seeds is at most $\varepsilon=\frac1{16}$. The dotted line is the lower bound of Theorem~\ref{thm:profile} for $\delta=0.05$.}\label{fig:profile}
\end{figure}

\paragraph{Scaling with the horizon.}
Figure~\ref{fig:profile} compares the budgets on the two hard instances of Figure~\ref{fig:hard}(a), for which Theorem~\ref{thm:profile} gives $\Phi=H^2$ and $\Phi=H$. The fitted exponents of $H$ for \ours{} are $\numrootrepslopeda$ for the early choice and $\numlateslopeda$ for the late one. Among methods that do not know the tree, \ours{} needs the smallest budget or ties for it in $\numprofilewins$ of the ten cases. Adaptive FTRL needs $4$ to $64$ times as many episodes. The budget of \ours{} stays within a factor of two of that of Balanced FTRL.

\begin{table}[t]
\centering\scriptsize
\setlength{\tabcolsep}{2pt}
\caption{Nash gap of the average plans, in units of $10^{-2}$ of the payoff range, after $T$ episodes of self-play with the prescribed parameters: mean $\pm$ half-width of the $95\%$ confidence interval over five seeds. Bold: smallest mean among the methods that do not know the tree; a dash: not run.}\label{tab:bench}
\begin{tabular*}{\columnwidth}{@{\extracolsep{\fill}}llcccc@{}}
\toprule
 & & \multicolumn{3}{c}{tree unknown} & tree known\\
\cmidrule(lr){3-5}\cmidrule(l){6-6}
 & $T$ & \ours{} & Adaptive & IXOMD & Balanced\\
\midrule
Kuhn & $10^4$ & $\mathbf{4.65}\pm1.27$ & $8.19\pm0.31$ & $9.15\pm0.49$ & $4.18\pm0.61$ \\
 & $10^5$ & $\mathbf{1.66}\pm0.23$ & $4.12\pm0.25$ & $3.87\pm0.27$ & $1.56\pm0.11$ \\
 & $10^6$ & $\mathbf{0.51}\pm0.08$ & $1.77\pm0.04$ & $1.42\pm0.11$ & $0.52\pm0.08$ \\
 & $10^7$ & $\mathbf{0.14}\pm0.02$ & $0.71\pm0.02$ & $0.41\pm0.03$ & $0.17\pm0.04$ \\
\addlinespace
Leduc & $10^4$ & $18.5\pm0.2$ & $\mathbf{17.0}\pm0.1$ & $18.00\pm0.04$ & $16.6\pm0.4$ \\
 & $10^5$ & $\mathbf{14.3}\pm0.2$ & $14.8\pm0.2$ & $17.5\pm0.1$ & $10.9\pm0.1$ \\
 & $10^6$ & $\mathbf{8.81}\pm0.03$ & $16.5\pm0.1$ & $15.9\pm0.1$ & $7.07\pm0.04$ \\
 & $10^7$ & $\mathbf{3.04}\pm0.02$ & $11.0\pm0.1$ & $11.43\pm0.03$ & -- \\
\addlinespace
Liar's dice & $10^4$ & $57.3\pm0.8$ & $\mathbf{53.5}\pm0.5$ & $60.3\pm0.3$ & $63.0\pm0.7$ \\
 & $10^5$ & $\mathbf{39.5}\pm0.8$ & $45.4\pm0.4$ & $50.5\pm0.2$ & $23.2\pm0.4$ \\
 & $10^6$ & $\mathbf{11.8}\pm0.2$ & $31.5\pm0.2$ & $34.8\pm0.4$ & $9.34\pm0.16$ \\
 & $10^7$ & $\mathbf{3.10}\pm0.06$ & $14.9\pm0.1$ & $16.1\pm0.2$ & -- \\
 
\bottomrule
\end{tabular*}
\end{table}

\paragraph{Card games.}
Table~\ref{tab:bench} covers Kuhn poker ($12$ actions per player), Leduc poker ($1092$) and Liar's dice with four-sided dice ($1020$), the families used by \citet{fiegel23}. These games pay at the end, so \ours{} runs in its terminal form (Corollary~\ref{cor:terminal}). For $T\ge10^5$ it has the smallest gap among the methods that do not know the tree in every row, at $T=10^7$ by factors of $\numratiokuhnadaptiveTseven$, $\numratioleducadaptiveTseven$ and $\numratioliarsfouradaptiveTseven$ against Adaptive FTRL. On Leduc poker we estimate that Adaptive FTRL and IXOMD need $\numepisoderatioleducadaptive$ and $\numepisoderatioleducixomd$ million episodes to match \ours{} at $10^6$ (interpolation from Table~\ref{tab:large}). At $T=10^4$ all methods are still close to uniform play on the two larger games, and Adaptive FTRL is slightly ahead.

\paragraph{Constants and cost.}
The prescribed exploration offsets are conservative for every method. Selecting rate and offset multipliers in hindsight for each game and budget, as in \citet{fiegel23}, improves every method. Among the methods that do not know the tree, \ours{} has the smallest mean gap in $\numtunedwins$ of $\numtunedrows$ cases. In all six, its interval overlaps that of its closest competitor by mean gap (Table~\ref{tab:tune}). Most of the advantage in Table~\ref{tab:bench} is thus an advantage of the prescribed parameters, the ones a learner can use without a search. One episode of \ours{} costs about $\numusleducda\,\mu$s on Leduc poker, against less than $1\,\mu$s for the path updates, which reach the same target sooner on this game. The savings in episodes matter most when sampling is expensive.

\paragraph{Further results.}
On the continue-or-exit game the terminal form of \ours{} reaches the target in $500H$ episodes for $4\le H\le64$ on our grid. Adaptive FTRL takes $32$ to $256$ times as many episodes. The general form is ahead only for $H\le8$. Theorem~\ref{thm:comb} concerns larger horizons. A unit prior count in the place of~\eqref{eq:rate} worsens the gap by factors of up to $\numablunitmax$, and pooling removes the dependence on the number of private signals (Appendix~\ref{app:experiments}).

\section{Discussion and Future Work}\label{sec:discussion}

\paragraph{Limitations.}
\ours{} takes the budget $T$ as an input; restarts on a doubling schedule with the stopping test of Appendix~\ref{app:stop} remove this requirement at the cost of restarting and one public bit per player per epoch. Its update solves a global convex program, whereas Adaptive FTRL and IXOMD update along the sampled path, and whether a path update can attain the rate of Theorem~\ref{thm:profile} is open. Theorem~\ref{thm:comb} covers a uniform reference and constant-factor changes of the prescribed rates; multipliers that grow with $H$ remain open.

\paragraph{Adaptive implementations.}
The rates adapt to the number of sampled actions and to their reach. Natural next steps are rates that also adapt to the observed losses, so that stages with constant losses cost nothing without being declared, an anytime version, and inexact Newton steps near the sampled path.

\paragraph{Sequential games in machine learning.}
Nash learning from human feedback, debate protocols and sequential adversarial training are zero-sum games seen only along sampled trajectories, with a terminal payoff: the regime of Corollary~\ref{cor:terminal}. Appendix~\ref{app:ml} discusses what is needed to use it there.

\section*{Impact Statement}
This paper presents work whose goal is to advance the theory of learning in games. Sample-efficient learning from private trajectories can reduce the simulation needed to approximate equilibria in large games. In applications that involve people, a small Nash gap bounds the gains from unilateral deviations; it gives no guarantee about the welfare of the participants or of third parties.

\section*{AI Disclosure Statement}
We used LLMs during the preparation of this work draft, check and revision of the text parts, proof derivation and verification. The Lean~4 formalization was completed with LLM assist. The code of the Lean~4 formalization is in the GitHub repository\footnote{\url{https://github.com/neyudin/Adaptive-FTRL}}. We also used LLMs to perform an extensive literature search and check the bibliographic records, to write code for the experiments alongside the reproduction of IXOMD runs. During reproduction of IXOMD runs the LLM-assisted review has identified a numerical underflow in the IXOMD baseline and a counting error for a pooled label on stages that mix forced and strategic moves.

\emph{How the outputs were verified.} Lean~4 checks the formal statements of the regret and sample bounds, the lower-bound constructions and the real-arithmetic arguments for the solver (Appendix~\ref{app:verification}). Separate scripts evaluate the inequalities on simulated paths. Unit tests cover the two implementation corrections, published game sizes, reference values and the solver residual. We repeated the three affected IXOMD runs and checked that the reported comparisons were unchanged. The supplement includes the original observations. We also checked the bibliographic records against publication and preprint metadata. We have verified the correspondence between the formal statements, the arguments in the paper and the implementation. The authors take full responsibility for the content of this article.

\bibliography{refs}
\bibliographystyle{icml2027}

\clearpage
\appendix
\onecolumn
% ---------------------------------------------------------------------------
\section{Related Work, Applications, Notation and a Worked Example}\label{app:related}
% ---------------------------------------------------------------------------

\subsection{Related Work in More Detail}

\paragraph{Equilibrium computation with a known tree.}
The sequence form \citep{vonstengel96,koller96} represents a strategy by
its realization plan, which turns the computation of a Nash equilibrium of a
zero-sum game with perfect recall into a bilinear saddle-point problem over
two polytopes of the form~\eqref{eq:flow}. First-order methods for this
problem need a regularizer that is compatible with the tree. Dilated
regularizers apply a local regularizer at every information set and scale it
by the incoming mass \citep{hoda10,kroer20,farina21dgf}; the Kullback--Leibler
penalty of Adaptive FTRL in Section~\ref{sec:separation} is of this kind.
\citet{fan24} show that dilated entropy is optimal up to logarithmic factors
for online learning with full feedback, and \citet{soleymani26} refine this
to instance-dependent bounds. Counterfactual regret minimization
\citep{zinkevich07} decomposes the regret over information sets, and its
sampled variants \citep{lanctot09} are the basis of large-scale solvers
\citep{bowling15,moravcik17,brown18}. All of these methods either traverse
the tree or receive, in every round, the loss of every action. Our
regularizer is not dilated: it is a separable function of the masses
$q(e)$, which is what allows a different weight for every action and a
different scale for every stage.

\paragraph{Learning from trajectories.}
In the bandit setting a player observes one trajectory per episode.
\citet{farina20} give a general reduction from sampled to full feedback,
\citet{farinaBLO21} obtain $O(\sqrt T)$ expected regret by bandit linear
optimization on the sequence form, and \citet{farina21} obtain sublinear
regret when the decision problem itself is discovered during play, which is
the unknown-tree setting of this paper. The first high-probability bound of
order $1/\sqrt T$ is due to \citet{kozuno21}, whose IXOMD combines online
mirror descent with implicit exploration \citep{kocak14,neu15}; its bound has
an extra factor equal to the number of information sets. \citet{bai22} remove
this factor with \emph{balanced} exploration policies, which are computed
from the numbers of actions in the subtrees and hence require the tree, and
\citet{fiegel23} obtain the optimal rate $\widetilde O(HC/\varepsilon^2)$
with Balanced FTRL together with a matching lower bound. The same paper
introduces Adaptive FTRL, which replaces the balanced policy by estimates of
the reach collected during play and needs only the total number of actions
to set its rates; its guarantee is larger by a factor $H$. Our method also
estimates the reach, but uses the estimates to set one learning rate per
action in a separable regularizer, and it adapts its scale to the number of
actions that have been sampled, so that no size parameter is needed.
\citet{song22} extend balanced methods to correlated equilibria of
multi-player games. \citet{fiegel24} analyze mirror descent with local
updates under a fixed sampling policy. Guarantees for the last iterate
instead of the average are studied by \citet{cai23}, \citet{zhao25},
\citet{fiegel25} and \citet{fiegel26}. \citet{maiti25} treat online shortest
paths in directed acyclic graphs with bandit feedback against adaptive
adversaries, \citet{pasteris26} study switching regret in extensive-form
games, \citet{tang24} study double-oracle methods, and \citet{zhang21} certify
near-optimal strategies in black-box games.

\paragraph{Adaptive regularization.}
Adding at every round a regularization term centered at the current iterate
is the proximal form of FTRL \citep{mcmahan17}. We use it because our
weights can change in either direction. For a sampled action the weight is
$1/r+r n$. Discovering an action at the same stage raises $r$, which reduces
$1/r$ and increases $r n$. Centering each increment at the plan just played
lets us treat both signs in the same argument
(Lemma~\ref{apd:ftrl}).

\paragraph{Lower bounds and the role of the horizon.}
Lower bounds for bandits compare an instance with a perturbed one through
the relative entropy of the observations \citep{auer02,kaufmann16}. In
sequential problems one uncertain outcome can be paid at many stages, which
is the source of the horizon factors in the sample complexity of Markov
decision processes \citep{azar13,sidford18,jin21,domingues21} and of Markov
games \citep{bai20,sidford20,liu21}. The drawings of hard instances in
Figure~\ref{fig:hard} follow the style of this literature, in particular of
\citet{jin21}. The lower bound of \citet{fiegel23} repeats a Bernoulli reward
along a path of an extensive-form game; Theorem~\ref{thm:profile} places the
choice at an arbitrary stage and shows that the resulting bound can be
matched stage by stage.

\subsection{Sequential Games in Machine Learning}\label{app:ml}

Several learning problems are zero-sum games whose tree is seen only along
sampled trajectories: Nash learning from human feedback
\citep{munos24,swamy24}, in which a response of a language model is a path in
a token tree; debate protocols for AI alignment \citep{irving18}, in which a
judge supplies terminal feedback to two models; and adversarial training of
generative models \citep{goodfellow14} when generation is sequential. In all
three the feedback is a terminal payoff along one path, the regime of
Corollary~\ref{cor:terminal}, whose bound depends on the terminal actions that
play reaches and not on the depth. Using it there requires reach-balanced
rates with function approximation.

\subsection{Notation}

An episode is one play of the game. The subscript $t$ on a plan or on a
cumulative estimate refers to the start of episode $t$. Quantities computed
from the observation of that episode, such as $\widehat p_t(e)$, enter the
next cumulative estimate. We omit the player index when describing the
update of one player.

\begin{center}
\renewcommand{\arraystretch}{1.15}
\begin{tabular*}{\linewidth}{@{\extracolsep{\fill}}p{.2\linewidth}p{.76\linewidth}@{}}
\toprule
\textbf{Game} & \\
\midrule
$i\in\{X,Y\}$ & Player; $X$ maximizes the total reward and $Y$ minimizes it.\\
$h,H$ and $t,T$ & Stage and number of stages; episode and number of episodes.\\
$[n]$ & The set $\{1,\dots,n\}$; for example, $h\in[H]$.\\
$\ln$, $\log_2$, $\exp$ & Natural logarithm, logarithm to base two and exponential function.\\
$x$, $\mathcal A(x)$, $e=(x,a)$ & Information set, its menu, and an action (coordinate); $e$ never denotes the base of $\exp$.\\
$\mathcal X$, $\mathcal E_h$, $\mathcal E$ & Information sets of a player, its reachable actions at stage $h$ and $\mathcal E=\bigcup_{h=1}^{H}\mathcal E_h$.\\
$Q_i$, $q_{i,t}$, $\bar q_i$ & Realization plans of player $i$, the plan of episode $t$, and the average plan.\\
$J$, $\Gap$ & Expected total reward and Nash gap (Definition~\ref{def:gap}).\\
$\varepsilon,\delta$ & Target gap and failure probability.\\
\midrule
\textbf{Counts at stage $h$} & \\
\midrule
$A_{i,h}$, $a_{i,h}$ & Number of reachable actions and a bound on it; $C=\sum_{i\in\{X,Y\}}\sum_{h=1}^{H}A_{i,h}$.\\
$V_h(t)$, $V_{i,h}$ & Distinct actions sampled before episode $t$, and during all $T$ episodes.\\
$W_{i,h}$, $D_{i,h}$ & Sampled and reachable labels when forced moves are pooled.\\
$d_h$, $\Phi(\boldsymbol a)$ & Remaining stages $H-h+1$, and $\max_{i\in\{X,Y\},\,h\in[H]}(a_{i,h}-1)d_h^2$.\\
\midrule
\textbf{Update} & \\
\midrule
$p_t(e)$, $\ell_t(e)$ & Reach of $e$, and reach times expected stage loss (Section~\ref{sec:model}).\\
$Y_t(e)$, $z_t(e)$ & Indicator that $e$ is sampled, and the loss observed there.\\
$\widehat p_t(e)$, $\widetilde\ell_t(e)$ & Estimates~\eqref{eq:estimates} of $p_t(e)$ and $\ell_t(e)$.\\
$n_t(e)$, $G_t(e)$ & Cumulative estimates $\sum_{s=1}^{t-1}\widehat p_s(e)$ and $\sum_{s=1}^{t-1}\widetilde\ell_s(e)$.\\
$I$, $\kappa$ & Confidence factor~\eqref{eq:I} and exploration parameter.\\
$r_{h,t}$, $\eta_t(e)$, $g_t(e)$ & Stage scale~\eqref{eq:scale}, learning rate~\eqref{eq:rate} and offset~\eqref{eq:offset}.\\
$\lambda_t(e)$, $\Delta\lambda_t(e)$ & Weight~\eqref{eq:weights} and its change after episode $t$.\\
$c$, $B_c(u,v)$ & Shift $4I/(9T)$ and shifted entropy divergence.\\
$F_t$, $F_t^{\mathrm A}$ & Objectives of \ours{} and of Adaptive FTRL.\\
\bottomrule
\end{tabular*}
\end{center}

\subsection{The First Updates in Two Small Games}\label{app:worked}

\begin{figure}[ht]
\centering
\includegraphics[width=\textwidth]{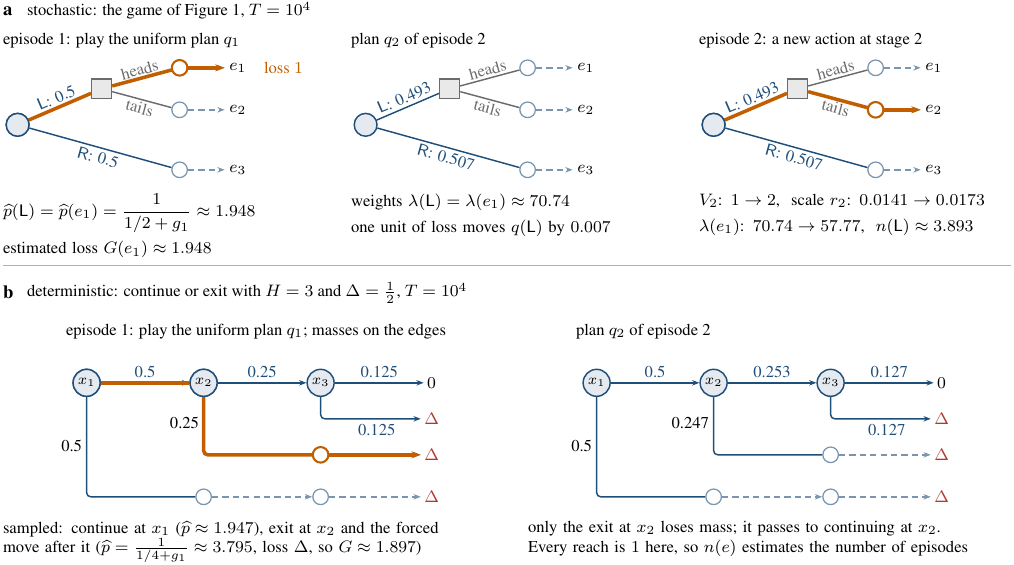}
\caption{The first updates of \ours{}. Thick lines mark the sampled
trajectory, numbers on edges are realization masses, and symbols are as in
Figures~\ref{fig:mass} and~\ref{fig:hard}. (a) In the game of
Figure~\ref{fig:mass} one observed loss lowers the mass of $\mathsf L$
slightly, and a new action at stage two changes the scale of that stage and
hence the weight of $e_1$. (b) In the continue-or-exit game with three stages
the estimated loss is charged to the exit at $x_2$, and the released mass
passes to the other action of the same menu.}\label{fig:updates}
\end{figure}

Figure~\ref{fig:updates} follows Algorithm~\ref{alg:player} through its first
updates in a game with a chance move and in a deterministic game, for
$T=10^4$, $\delta=0.05$ and $\kappa=1$. The script
\texttt{verification/numeric/worked\_example.py} reproduces all numbers.

\paragraph{A game with a chance move.}
In the game of Figure~\ref{fig:mass} we have $H=2$, so $I\approx17.18$ and
$c\approx7.6\cdot10^{-4}$.

\emph{Episode 1.} The record is empty and the player plays uniformly, so
$q_1(\mathsf L)=q_1(\mathsf R)=\frac12$. Suppose it takes $\mathsf L$, sees
heads, and pays a loss of one at $e_1$ and nothing at the first stage. No
action has been sampled before, so both stages have scale
$r_{h,1}=1/\sqrt T=0.01$, both sampled actions have learning rate
$\eta_1=0.01$ and offset
$g_1=(1+2I\cdot0.01)\cdot0.01\approx0.0134$, and
\[
 \widehat p_1(\mathsf L)=\widehat p_1(e_1)=\widetilde\ell_1(e_1)=\frac1{1/2+g_1}\approx1.948 .
\]
The estimate of the reach of $e_1$ uses the player's mass $\frac12$, although
the probability of choosing $\mathsf L$ and seeing heads is $\frac14$: the
factor $\frac12$ of the coin is what the reach $p_1(e_1)=\frac12$ accounts for,
and $\widehat p_1(e_1)$ equals $2$ up to the offset on the event that has
probability $\frac14$. After the episode each stage has one sampled action,
the scales grow to $\sqrt{2/T}\approx0.0141$, and both actions enter the
regularizer with weight
$\lambda_2=1/r_{h,2}+r_{h,2}\widehat p_1(e_1)\approx70.74$.

\emph{The plan of episode 2.} Since $e_1$ is a forced move after $\mathsf L$
and heads, $q(e_1)=q(\mathsf L)=m$, and the objective is
$F_2=\widetilde\ell_1(e_1)m+2\lambda_2 B_c(m,\frac12)$. Its minimizer
satisfies $\ln\frac{m+c}{1/2+c}=-\widetilde\ell_1(e_1)/(2\lambda_2)$,
which gives $q_2(\mathsf L)\approx0.4932$. One loss lowers the probability
of $\mathsf L$ by about $0.68$ percentage points.

\emph{Episode 2.} Suppose the player takes $\mathsf L$ again and the coin
shows tails. At stage one, $\mathsf L$ is visited for the second time:
$g_2(\mathsf L)\approx0.0210$, $\widehat p_2(\mathsf L)\approx1.945$ and
$n_3(\mathsf L)\approx3.893$. At stage two, $e_2$ is a new action, the count
$V_2$ rises to two and the scale to $\sqrt{3/T}\approx0.0173$. The weight of
$e_1$ changes from $70.74$ to $57.77$ although $e_1$ was not sampled: the
first term $1/r$ of the weight decreases. This is a negative increment
$\Delta\lambda_2(e_1)$, which the proximal form of the objective handles
without difficulty. With pooling (Proposition~\ref{prop:pool}) the actions
$e_1$ and $e_2$ share the label $(2,\mathsf L)$: the scale stays at
$\sqrt{2/T}$ and the second observation updates the same estimate as the
first, $n_3(2,\mathsf L)\approx3.893$.

\paragraph{A deterministic game.}
In the continue-or-exit game of Section~\ref{sec:separation} with $H=3$ and
$\Delta=\frac12$ we have $I\approx17.59$ and $g_1\approx0.0135$. Suppose that
in the first episode the player, playing uniformly, continues at $x_1$ and
exits at $x_2$; it then has a forced move at stage three, where it pays
$\Delta$. The three sampled actions have masses $\frac12$, $\frac14$ and
$\frac14$, so their reach estimates are $1/(\frac12+g_1)\approx1.947$ and
$1/(\frac14+g_1)\approx3.795$ twice, and the estimated loss of the forced move is
$\Delta\cdot3.795\approx1.897$. Neither chance nor an opponent intervenes, so
every reach equals one. Each count estimates the number of past episodes,
with a downward bias from the offset. The forced
move carries the mass of the exit at $x_2$. In the next plan this mass,
which is tied to two weights of about $70.76$ each, decreases from $\frac14$ to
$0.2467$, and the mass of continuing at $x_2$ increases to $0.2533$. The mass
of continuing at $x_1$ stays at $\frac12$. In this update the unsampled
continuation at $x_2$ has zero weight and can absorb the entire decrease
in the mass of the exit. This lets both the entering mass and the exit
mass attain their separate minima. The
information set $x_3$ has not been visited, and the plan splits the mass
that arrives there equally.

% ---------------------------------------------------------------------------
\section{Proof of the Regret Bound (Theorem~\ref{thm:regret})}\label{app:regret}
% ---------------------------------------------------------------------------

The player updates its plan with estimated losses, whereas regret compares
expected losses. The proof has four parts. Appendix~\ref{app:setup} restates the
update for one player. Appendix~\ref{app:conc} controls the estimates of every
action from its first visit onward. Appendix~\ref{app:ftrl} bounds the regret
on the estimated losses, and Appendix~\ref{app:assembly} adds the estimation
errors and proves the theorem. Appendix~\ref{app:approx} treats approximate
minimization, and Appendix~\ref{app:variants} collects the variants used in the
main text: stages before a player's first choice, other exploration
parameters, terminal payoffs and pooled forced moves.

\subsection{The Update for One Player}\label{app:setup}

Fix a player and omit its index. Let $Q$ be its set of realization plans and
$\mathcal E_h$ its reachable action coordinates at stage $h$ (\emph{actions} for short, as in the main text); write
$\mathcal E=\bigcup_{h=1}^H\mathcal E_h$. Every episode samples exactly one
action at each stage, also at a forced move.

\paragraph{Filtration.}
Let $\mathcal F_{t-1}$ contain the history through episode $t-1$ and the two
policies chosen for episode $t$, before the random draws of that episode. The
opponent may use the preceding episodes to select its policy. The quantities
$p_t(e)$ and $\ell_t(e)$ of Section~\ref{sec:estimates} are
$\mathcal F_{t-1}$-measurable, and by~\eqref{eq:mass}, for every $q\in Q$ and
every stage $h$,
\begin{equation}\label{apd:mass}
 0\le \ell_t(e)\le p_t(e)\le 1,\qquad
 \sum_{e\in\mathcal E_h}q(e)\,p_t(e)=1 .
\end{equation}
For the played plan, $Y_t(e)\in\{0,1\}$ indicates that $e$ is sampled and
$z_t(e)\in[0,1]$ is the stage loss observed there (zero if $e$ is not sampled), so
\begin{equation}\label{apd:means}
 \E\bigl[Y_t(e)\mid\mathcal F_{t-1}\bigr]=q_t(e)\,p_t(e),\qquad
 \E\bigl[Y_t(e)z_t(e)\mid\mathcal F_{t-1}\bigr]=q_t(e)\,\ell_t(e).
\end{equation}
We write $P_s(e)=\sum_{t=1}^{s}p_t(e)$ for the cumulative reach, with
$P_0(e)=0$. Summing the identity in~\eqref{apd:mass} over episodes gives, for
every $q\in Q$,
\begin{equation}\label{apd:cumreach}
 \sum_{e\in\mathcal E_h}q(e)\,P_s(e)=s .
\end{equation}

\paragraph{Parameters.}
Fix the budget $T\ge1$, the failure probability $\delta\in(0,1)$ and the
exploration parameter $\kappa>0$. Recall
\[
 I=\ln\frac{4HT\log_2(8+28T)}{\delta},\qquad
 c=\frac{4I}{9T},\qquad
 r_{h,t}=\sqrt{\frac{1+V_h(t)}{T}},
\]
where $V_h(t)$ counts the distinct actions sampled at stage $h$ before
episode $t$. Since one action is sampled per episode, $V_h(t)\le t-1$, hence
\begin{equation}\label{apd:rbounds}
 \frac1{\sqrt T}\le r_{h,t}\le 1\quad(t\le T),\qquad
 r_{h,t}\le r_{h,t+1}\le\sqrt2\,r_{h,t},\qquad r_{h,T+1}\le\sqrt2 .
\end{equation}
Moreover $I\ge\ln(4\log_2 36)>3$. Indeed, $2^{41}\le36^8$ gives
$\log_236\ge\frac{41}8$, so $4\log_236\ge\frac{41}2$, whereas
$\exp(3)<(\frac{68}{25})^3<\frac{41}2$ because $\exp(1)<\frac{68}{25}$.

\paragraph{Estimates, rates and weights.}
For $e\in\mathcal E_h$ let $n_t(e)$ be the cumulative reach estimate, with
$n_1(e)=0$. It is convenient to work with the inverse rate
\[
 \Lambda_t(e)=\frac1{\eta_t(e)}=\frac1{r_{h,t}}+r_{h,t}\,n_t(e),
\]
in terms of which the offset, the estimates and the regularization weight
of~\eqref{eq:rate}--\eqref{eq:weights} read
\begin{align*}
 g_t(e)&=\frac{\kappa+2I\,r_{h,t}}{\Lambda_t(e)},&
 \widehat p_t(e)&=\frac{Y_t(e)}{q_t(e)+g_t(e)},&
 \widetilde\ell_t(e)&=z_t(e)\,\widehat p_t(e),\\
 n_{t+1}(e)&=n_t(e)+\widehat p_t(e),&
 \lambda_t(e)&=\ind\{n_t(e)>0\}\,\Lambda_t(e).
\end{align*}
All of $r_{h,t}$, $n_t(e)$, $\Lambda_t(e)$, $g_t(e)$ and $\lambda_t(e)$ are
$\mathcal F_{t-1}$-measurable. A sampled action has
$\widehat p_t(e)>0$, so $n_t(e)>0$ exactly when $e$ was sampled before
episode $t$. Two elementary consequences of the definitions are used
repeatedly:
\begin{equation}\label{apd:gbounds}
 g_t(e)\ \ge\ \max\Bigl\{\frac{\kappa}{\Lambda_t(e)},\ \frac{2I}{r_{h,t}^{-2}+n_t(e)}\Bigr\},
 \qquad
 \widehat p_t(e)\le\frac1{g_t(e)}=\frac{\Lambda_t(e)}{\kappa+2I\,r_{h,t}} .
\end{equation}

\paragraph{Objective.}
Let $\phi(v)=(v+c)\ln(v+c)$ on $[0,1]$. Its Bregman divergence is
$B_c(u,v)=\phi(u)-\phi(v)-\phi'(v)(u-v)=(u+c)\ln\frac{u+c}{v+c}-u+v\ge0$.
With $\Delta\lambda_s(e)=\lambda_{s+1}(e)-\lambda_s(e)$, the plan $q_t$ minimizes
over $Q$
\begin{equation}\label{apd:objective}
 F_t(q)=\sum_{s=1}^{t-1}\langle q,\widetilde\ell_s\rangle
        +\sum_{s=1}^{t-1}\sum_{e\in\mathcal E}\Delta\lambda_s(e)\,B_c\bigl(q(e),q_s(e)\bigr).
\end{equation}
The increments $\Delta\lambda_s(e)$ may be negative: when a new action is
sampled at stage $h$, the scale $r_{h,t}$ grows and the term $1/r_{h,t}$ of
every weight at that stage shrinks. Because $\lambda_1\equiv0$, the increments
telescope and
\begin{equation}\label{apd:affine}
 F_t(q)=\text{(affine function of $q$)}+\sum_{e\in\mathcal E}\lambda_t(e)\,\phi\bigl(q(e)\bigr),
 \qquad\lambda_t(e)\ge0 ,
\end{equation}
so $F_t$ is convex and continuously differentiable on a neighborhood of $Q$
(recall $c>0$).

\paragraph{Ranks.}
Order the actions sampled at stage $h$ by the episode of their first visit.
If $e$ is first sampled in episode $\tau$, its \emph{rank} is
$j=V_h(\tau)+1$. Then $V_h(\tau)=j-1$ and $V_h(t)\ge j$ for $t>\tau$, so
\begin{equation}\label{apd:rank}
 r_{h,\tau}=\sqrt{j/T},\qquad r_{h,t}\ge\sqrt{(1+j)/T}\quad\text{for all }t>\tau .
\end{equation}
We write $V_h=V_h(T+1)$ for the final count and $r_{h,\mathrm f}=r_{h,T+1}$ for the
final scale. Two sums over ranks recur:
\begin{equation}\label{apd:ranksums}
 \sum_{j=1}^{V}\frac1{\sqrt j}\le2\sqrt V,\qquad
 \sum_{j=1}^{V}\frac1{\sqrt{1+j}}\le2\bigl(\sqrt{1+V}-1\bigr)\le2\sqrt V .
\end{equation}

\subsection{Concentration from the First Visit Onward}\label{app:conc}

\begin{lemma}[One-step inequality]\label{apd:onestep}
Fix an action $e$ and an episode $t$. Let $(U_t,v_t)$ be either
$(\widehat p_t(e),p_t(e))$ or $(\widetilde\ell_t(e),\ell_t(e))$, and let
$\alpha$ be an $\mathcal F_{t-1}$-measurable random variable with
$0\le\alpha\le2g_t(e)$. Then
$\E[\exp(\alpha U_t)\mid\mathcal F_{t-1}]\le\exp(\alpha v_t)$.
\end{lemma}
\begin{proof}
If $q_t(e)=0$ then $U_t=0$ almost surely and the claim holds. Otherwise write
$U_t=Y_t(e)\,z/(q_t(e)+g_t(e))$ with $z=1$ for the reach estimate and
$z=z_t(e)\in[0,1]$ for the loss estimate. On $\{Y_t(e)=1\}$, with
$\gamma=\alpha/2\le g_t(e)$ and $y=\gamma z/q_t(e)\ge0$,
\[
 \alpha U_t=\frac{2\gamma z}{q_t(e)+g_t(e)}\le\frac{2\gamma z}{q_t(e)+\gamma z}
 =\frac{2y}{1+y}\le\ln(1+2y).
\]
The last step holds because $y\mapsto\ln(1+2y)-2y/(1+y)$ vanishes at $0$ and
has derivative $2y^2/((1+2y)(1+y)^2)\ge0$. Hence
$\exp(\alpha U_t)\le1+\alpha\,Y_t(e)z/q_t(e)$ in all cases, and
by~\eqref{apd:means} the conditional expectation of the right side is
$1+\alpha v_t\le\exp(\alpha v_t)$.
\end{proof}

\begin{lemma}[Concentration after the first visit]\label{apd:conc}
There is an event $\mathcal G$ with
$\Pr(\mathcal G)\ge1-2HT\bigl(\lceil\log_2(1+\tfrac72T)\rceil+1\bigr)\exp(-I)$ on
which the following holds for every stage $h$, every action
$e\in\mathcal E_h$ that is sampled during the $T$ episodes, and every
$s\in\{\tau,\dots,T\}$, where $\tau$ is the first episode sampling $e$ and $j$
is its rank:
\begin{align}
 n_{s+1}(e)&\le 2P_s(e)+\min\Bigl\{\varsigma_j,\ \tfrac32T\Bigr\},
 \qquad \varsigma_j=\frac{2(1+I)}{\kappa}\sqrt{\frac Tj},\label{apd:counts}\\
 \sum_{t=1}^{s}\bigl(\widetilde\ell_t(e)-\ell_t(e)\bigr)
 &\le\frac{1+I}{\kappa}\sqrt{\frac Tj}+\frac I\kappa\,r_{h,s}\,n_s(e).\label{apd:excess}
\end{align}
In particular $n_{s+1}(e)\le\frac72T$ for all $s\le T$ on $\mathcal G$.
\end{lemma}
\begin{proof}
\emph{Construction of the event.}
Put $J=\lceil\log_2(1+\frac72T)\rceil+1$. Fix a stage $h$, an episode $\tau$,
a level index $k\in\{0,\dots,J-1\}$ and one of the two pairs $(U,v)$ of
Lemma~\ref{apd:onestep}. If episode $\tau$ samples at stage $h$ an action
that was never sampled before, call it $e$; it is determined by
$\mathcal F_\tau$, and so is the level
\[
 \alpha_k=2^{1-k}\,g_{\tau+1}(e).
\]
Let $\sigma_k$ be the first episode $t>\tau$ with $2g_t(e)<\alpha_k$, or $T+1$
if there is none, and define for $\tau\le s\le T$
\[
 M_s=\exp\Bigl(\alpha_k\sum_{t=\tau+1}^{\min\{s,\sigma_k-1\}}(U_t-v_t)\Bigr),
 \qquad M_\tau=1 .
\]
The event $\{t<\sigma_k\}$ belongs to $\mathcal F_{t-1}$, and on it
$\alpha_k\le2g_t(e)$. Lemma~\ref{apd:onestep} therefore gives
$\E[M_t\mid\mathcal F_{t-1}]\le M_{t-1}$ for $t>\tau$, and Ville's inequality
for nonnegative supermartingales yields
$\Pr(\max_{s\in\{\tau,\dots,T\}}M_s\ge\exp(I)\mid\mathcal F_\tau)\le\exp(-I)$. If the
action sampled at $(h,\tau)$ is not new, no event is attached to
$(h,\tau)$. Let $\mathcal G$ be the event that none of these maxima reaches
$\exp(I)$. There are $HT$ pairs $(h,\tau)$, $J$ levels and two estimators, so
$\Pr(\mathcal G^{\mathsf c})\le2HTJ\exp(-I)$.

\emph{The first visit.}
Fix a sampled action $e$ with first visit $\tau$ and rank $j$, and work on
$\mathcal G$. For $t<\tau$ both estimates vanish, so $U_t-v_t\le0$. At
$t=\tau$ we have $n_\tau(e)=0$ and $r_{h,\tau}=\sqrt{j/T}$
by~\eqref{apd:rank}, so~\eqref{apd:gbounds} gives
\begin{equation}\label{apd:first}
 U_\tau\le\frac1{g_\tau(e)}\le\min\Bigl\{\frac1{\kappa r_{h,\tau}},\frac1{2I\,r_{h,\tau}^2}\Bigr\}
 =\min\Bigl\{\frac1\kappa\sqrt{\frac Tj},\ \frac{T}{2Ij}\Bigr\}.
\end{equation}

\emph{Induction on $s$.}
We prove~\eqref{apd:counts} by induction on $s\ge\tau$. For $s=\tau$,
$n_{\tau+1}(e)=\widehat p_\tau(e)$ and~\eqref{apd:first} gives the claim.
Let $s>\tau$ and assume~\eqref{apd:counts} for all smaller indices, so that
$n_t(e)\le\frac72T$ for all $t\le s$. Put
$\widehat g_s=\min_{t\in\{\tau+1,\dots,s\}}g_t(e)$. For $\tau<t\le s$, using
$r_{h,t}\ge r_{h,\tau+1}$ and $r_{h,t}\le1$,
\[
 \frac{g_{\tau+1}(e)}{g_t(e)}
 =\frac{\kappa+2I r_{h,\tau+1}}{\kappa+2I r_{h,t}}\cdot
  \frac{r_{h,t}^{-1}+r_{h,t}n_t(e)}{r_{h,\tau+1}^{-1}+r_{h,\tau+1}n_{\tau+1}(e)}
 \le\frac{r_{h,\tau+1}^{-1}+r_{h,t}n_t(e)}{r_{h,\tau+1}^{-1}}
 \le1+n_t(e)\le1+\tfrac72T\le2^{J-1}.
\]
Thus $2^{1-J}g_{\tau+1}(e)\le\widehat g_s\le g_{\tau+1}(e)$, and there is a
level index $k\le J-1$ with $\widehat g_s<\alpha_k\le2\widehat g_s$. For this
level, $2g_t(e)\ge2\widehat g_s\ge\alpha_k$ for all $\tau<t\le s$, so
$\sigma_k>s$ and on $\mathcal G$
\begin{equation}\label{apd:afterfirst}
 \sum_{t=\tau+1}^{s}(U_t-v_t)<\frac I{\alpha_k}<\frac I{\widehat g_s}
 =I\max_{t\in\{\tau+1,\dots,s\}}\frac{\Lambda_t(e)}{\kappa+2I r_{h,t}} .
\end{equation}
For $\tau<t\le s$, by~\eqref{apd:rank},
\[
 \frac{\Lambda_t(e)}{\kappa+2Ir_{h,t}}
 =\frac{r_{h,t}^{-1}}{\kappa+2Ir_{h,t}}+\frac{r_{h,t}\,n_t(e)}{\kappa+2Ir_{h,t}}
 \le\min\Bigl\{\frac1\kappa\sqrt{\frac T{1+j}},\ \frac T{2I(1+j)}\Bigr\}+\frac{n_s(e)}{2I}.
\]
Apply~\eqref{apd:afterfirst} to the reach estimate, add~\eqref{apd:first} and
the nonpositive terms before $\tau$, and use
$\sum_{t=1}^{s}(\widehat p_t(e)-p_t(e))=n_{s+1}(e)-P_s(e)$:
\[
 n_{s+1}(e)-P_s(e)\le
 \min\Bigl\{\frac1\kappa\sqrt{\frac Tj},\frac T{2Ij}\Bigr\}
 +\min\Bigl\{\frac I\kappa\sqrt{\frac T{1+j}},\frac T{2(1+j)}\Bigr\}
 +\frac{n_{s+1}(e)}2 .
\]
Rearranging, $n_{s+1}(e)\le2P_s(e)+\min\{\varsigma_j,\,T/(Ij)+T/(1+j)\}$, and
$T/(Ij)+T/(1+j)\le T/3+T/2\le\frac32T$ because $I>3$ and $j\ge1$. This
is~\eqref{apd:counts}, and $P_s(e)\le s\le T$ gives $n_{s+1}(e)\le\frac72T$,
which closes the induction.

\emph{Loss estimates.}
For $s=\tau$, \eqref{apd:excess} follows from
$\widetilde\ell_\tau(e)\le\widehat p_\tau(e)$ and~\eqref{apd:first}. For
$s>\tau$ apply~\eqref{apd:afterfirst} to the loss estimate, this time bounding
$\Lambda_t(e)/(\kappa+2Ir_{h,t})\le\Lambda_t(e)/\kappa\le
\kappa^{-1}\bigl(\sqrt{T/(1+j)}+r_{h,s}n_s(e)\bigr)$, and add~\eqref{apd:first}.
\end{proof}

An action that is never sampled has $n_t(e)=0$ and
$\widetilde\ell_t(e)=0\le\ell_t(e)$ throughout, so it needs no control.

\subsection{Regret on the Estimated Losses}\label{app:ftrl}

\begin{lemma}[Proximal FTRL with signed weight increments]\label{apd:ftrl}
For every $u\in Q$,
\[
 \sum_{t=1}^T\langle q_t-u,\widetilde\ell_t\rangle\le
 \underbrace{\sum_{t=1}^T\sum_{e\in\mathcal E:\,Y_t(e)=1}
   \frac{(q_t(e)+c)\,\widetilde\ell_t(e)^2}{2\lambda_{t+1}(e)}}_{\text{stability}}
 +\underbrace{\sum_{t=1}^T\sum_{e\in\mathcal E}
   \bigl[\Delta\lambda_t(e)\bigr]_+B_c\bigl(u(e),q_t(e)\bigr)}_{\text{penalty}},
\]
where $[z]_+=\max\{z,0\}$.
\end{lemma}
\begin{proof}
Let $m_t=\min_{q\in Q}F_t(q)=F_t(q_t)$; then $m_1=0$. By~\eqref{apd:affine}, for every
$q\in Q$,
\[
 F_t(q)-m_t=\langle\nabla F_t(q_t),q-q_t\rangle
 +\sum_{e\in\mathcal E}\lambda_t(e)B_c\bigl(q(e),q_t(e)\bigr)
 \ \ge\ \sum_{e\in\mathcal E}\lambda_t(e)B_c\bigl(q(e),q_t(e)\bigr),
\]
where the inequality is first-order optimality of $q_t$ on the convex set $Q$.
Since
$F_{t+1}(q)=F_t(q)+\langle q,\widetilde\ell_t\rangle+\sum_{e\in\mathcal E}\Delta\lambda_t(e)B_c(q(e),q_t(e))$,
evaluating at $q=q_{t+1}$ gives
\[
 m_{t+1}\ge m_t+\langle q_{t+1},\widetilde\ell_t\rangle
 +\sum_{e\in\mathcal E}\lambda_{t+1}(e)B_c\bigl(q_{t+1}(e),q_t(e)\bigr).
\]
The weights $\lambda_{t+1}(e)$ are nonnegative and $\widetilde\ell_t(e)=0$ off
the sampled path, so
\begin{align*}
 \langle q_t,\widetilde\ell_t\rangle+m_t-m_{t+1}
 &\le\sum_{e\in\mathcal E:\,Y_t(e)=1}\Bigl\{\bigl(q_t(e)-q_{t+1}(e)\bigr)\widetilde\ell_t(e)
   -\lambda_{t+1}(e)B_c\bigl(q_{t+1}(e),q_t(e)\bigr)\Bigr\}\\
 &\le\sum_{e\in\mathcal E:\,Y_t(e)=1}\ \sup_{v\in(-c,\infty)}\bigl\{(q_t(e)-v)\,\widetilde\ell_t(e)-\lambda_{t+1}(e)B_c(v,q_t(e))\bigr\}.
\end{align*}
For a sampled action write $\lambda=\lambda_{t+1}(e)>0$,
$l=\widetilde\ell_t(e)\ge0$ and $v_0=q_t(e)$. The supremum is attained at
$v+c=(v_0+c)\exp(-l/\lambda)$ and equals
$\lambda(v_0+c)\bigl(\exp(-l/\lambda)-1+l/\lambda\bigr)\le(v_0+c)l^2/(2\lambda)$,
because $\exp(-y)\le1-y+y^2/2$ for $y\ge0$. Summing over $t$ and using
$m_{T+1}\le F_{T+1}(u)=\sum_{t=1}^{T}\langle u,\widetilde\ell_t\rangle+\sum_{t=1}^{T}\sum_{e\in\mathcal E}\Delta\lambda_t(e)B_c(u(e),q_t(e))$
together with $B_c\ge0$ proves the lemma.
\end{proof}

The stability term uses the weight \emph{after} the observation, which is
positive already on a first visit.

\begin{lemma}[Stability and penalty at one stage]\label{apd:stage}
Work on $\mathcal G$. Fix a stage $h$ and abbreviate $V=V_h$,
$L_V=\ln(\tfrac92+\tfrac72V)$ and $L_c=\ln(1+1/c)$. Restricting both terms of
Lemma~\ref{apd:ftrl} to $e\in\mathcal E_h$,
\begin{align*}
 \text{stability}_h&\le L_V\sqrt{TV},\\
 \text{penalty}_h&\le\bigl(2(1+c)L_c+2\sqrt2L_c+2+3\sqrt2\bigr)\sqrt{TV}
 +\Bigl(\frac{4\sqrt2(1+I)}{\kappa}(L_c+1)+\frac{14\sqrt2}{9}IL_c\Bigr)V,
\end{align*}
simultaneously for all $u\in Q$.
\end{lemma}
\begin{proof}
Let $\mathcal S_h\subseteq\mathcal E_h$ be the set of the $V$ actions of
stage $h$ sampled during the run; only they contribute to the two terms. For
$e\in\mathcal S_h$ let $\tau_e$ be its first visit, and write $r_t=r_{h,t}$
and $r_{\mathrm f}=r_{h,T+1}$.

\emph{The shift is below every offset.}
On $\mathcal G$, $n_t(e)\le\frac72T$ for $t\le T$, and $r_t^{-2}\le T$, so
by~\eqref{apd:gbounds}
$g_t(e)\ge2I/(T+\frac72T)=c$. Since $z_t(e)\le1$,
\[
 (q_t(e)+c)\,\widetilde\ell_t(e)^2\le\frac{q_t(e)+c}{q_t(e)+g_t(e)}\,\widehat p_t(e)\le\widehat p_t(e).
\]

\emph{Stability.}
Consider the action of rank $j$. At each of its visits $t$,
\eqref{apd:rank} gives $r_{t+1}\ge\sqrt{(1+j)/T}$, and $r_{t+1}\le r_{\mathrm f}$, so
\[
 \lambda_{t+1}(e)=\frac1{r_{t+1}}+r_{t+1}n_{t+1}(e)
 \ \ge\ \sqrt{\frac{1+j}{T}}\,\bigl(m_j+n_{t+1}(e)\bigr),
 \qquad m_j=\frac{T}{\sqrt{(1+V)(1+j)}} .
\]
Integrating $1/(m_j+x)$ over $[n_t(e),n_{t+1}(e)]$ at each visit,
\[
 \sum_{t=1}^T\frac{\widehat p_t(e)}{m_j+n_{t+1}(e)}\le\ln\Bigl(1+\frac{n_{T+1}(e)}{m_j}\Bigr)
 \le\ln\bigl(1+\tfrac72(1+V)\bigr)=L_V,
\]
using $n_{T+1}(e)\le\frac72T$ and $j\le V$. Hence the visits to this
action contribute at most $\frac12\sqrt{T/(1+j)}\,L_V$ to the stability
term, and~\eqref{apd:ranksums} gives $\text{stability}_h\le L_V\sqrt{TV}$.

\emph{Positive parts of the increments.}
Let $e\in\mathcal S_h$ and $\tau=\tau_e$. Then
$\Delta\lambda_\tau(e)=r_{\tau+1}^{-1}+r_{\tau+1}\widehat p_\tau(e)$, and for
$t>\tau$
\[
 \Delta\lambda_t(e)=\Bigl(\frac1{r_{t+1}}-\frac1{r_t}\Bigr)+\bigl(r_{t+1}n_{t+1}(e)-r_tn_t(e)\bigr)
 \le D_t(e):=r_{t+1}\widehat p_t(e)+(r_{t+1}-r_t)\,n_t(e).
\]
Setting $D_\tau(e)=r_{\tau+1}\widehat p_\tau(e)$ and $D_t(e)=0$ for $t<\tau$,
we have $D_t(e)\ge0$,
\begin{equation}\label{apd:incr}
 \bigl[\Delta\lambda_t(e)\bigr]_+\le\frac{\ind\{t=\tau\}}{r_{\tau+1}}+D_t(e),
 \qquad\sum_{t=1}^TD_t(e)=r_{\mathrm f}\,n_{T+1}(e).
\end{equation}

\emph{Penalty.}
For $u,v\in[0,1]$ we have $B_c(u,v)\le(u+c)L_c+v$, since
$\ln\frac{u+c}{v+c}\le\ln\frac{1+c}{c}$. Insert this and~\eqref{apd:incr}
into the penalty term. The first-visit terms contribute, by~\eqref{apd:rank}
and~\eqref{apd:ranksums},
\[
 \sum_{e\in\mathcal S_h}\frac{(u(e)+c)L_c+q_{\tau_e}(e)}{r_{\tau_e+1}}
 \le\bigl((1+c)L_c+1\bigr)\sum_{j=1}^V\sqrt{\frac T{1+j}}
 \le2\bigl((1+c)L_c+1\bigr)\sqrt{TV}.
\]
For the terms with $D_t(e)$ we need two consequences of~\eqref{apd:counts}
and~\eqref{apd:cumreach}. For every plan $q\in Q$ and every $t\le T+1$,
\begin{equation}\label{apd:balance}
 \sum_{e\in\mathcal E_h}q(e)\,n_t(e)\le2T+S_\varsigma,\qquad
 S_\varsigma:=\sum_{j=1}^V\varsigma_j\le\frac{4(1+I)}{\kappa}\sqrt{TV},
\end{equation}
and $c\,n_{T+1}(e)\le\frac{4I}{9T}\cdot\frac72T=\frac{14}9I$ for each of the
$V$ sampled actions. Therefore
\[
 L_c\sum_{e\in\mathcal S_h}(u(e)+c)\,r_{\mathrm f}\,n_{T+1}(e)
 \le L_c\,r_{\mathrm f}\Bigl(2T+S_\varsigma+\frac{14}9IV\Bigr).
\]
For the centers, $q_t(e)\widehat p_t(e)\le Y_t(e)$ and one action is
sampled per episode, so with~\eqref{apd:balance} for $q=q_t$,
\[
 \sum_{t=1}^{T}\sum_{e\in\mathcal S_h}D_t(e)\,q_t(e)
 \le r_{\mathrm f}T+\sum_{t=1}^T(r_{t+1}-r_t)\bigl(2T+S_\varsigma\bigr)
 \le r_{\mathrm f}\bigl(3T+S_\varsigma\bigr).
\]
Finally $r_{\mathrm f}T=\sqrt{T(1+V)}\le\sqrt{2TV}$,
$r_{\mathrm f}S_\varsigma\le\frac{4(1+I)}\kappa\sqrt{V(1+V)}\le\frac{4\sqrt2(1+I)}\kappa V$
and $r_{\mathrm f}V\le\sqrt2V$. Adding the three contributions gives the
claimed bound.
\end{proof}

\subsection{Estimation Errors and Assembly}\label{app:assembly}

Let $Z_t=\sum_{e\in\mathcal E}Y_t(e)z_t(e)\in[0,H]$ be the total loss observed
in episode $t$. For every $u\in Q$,
\begin{equation}\label{apd:decomp}
 \langle q_t-u,\ell_t\rangle
 =\underbrace{\langle q_t-u,\widetilde\ell_t\rangle}_{\text{estimated regret}}
 +\underbrace{\langle q_t,\ell_t\rangle-Z_t}_{\text{sampling fluctuation}}
 +\underbrace{Z_t-\langle q_t,\widetilde\ell_t\rangle}_{\text{loss removed by the offset}}
 +\underbrace{\langle u,\widetilde\ell_t-\ell_t\rangle}_{\text{error for the comparator}} .
\end{equation}

\begin{lemma}[Estimation errors at one stage]\label{apd:errors}
Work on $\mathcal G$, fix a stage $h$ and keep the notation of
Lemma~\ref{apd:stage}. Then
\begin{align}
 \sum_{t=1}^T\sum_{e\in\mathcal E_h}\bigl(Y_t(e)z_t(e)-q_t(e)\widetilde\ell_t(e)\bigr)
 &\le\Bigl(3\sqrt2\,\kappa L_V+\sqrt{3\sqrt2\,IL_V}\Bigr)\sqrt{TV},\label{apd:offsetbias}\\
 \sum_{t=1}^T\sum_{e\in\mathcal E_h}u(e)\bigl(\widetilde\ell_t(e)-\ell_t(e)\bigr)
 &\le\frac{2(1+I)+2\sqrt2I}{\kappa}\sqrt{TV}+\frac{4\sqrt2\,I(1+I)}{\kappa^2}V,\label{apd:compbias}
\end{align}
the second simultaneously for all $u\in Q$.
\end{lemma}
\begin{proof}
\emph{Loss removed by the offset.}
By the definition of the estimate,
$Y_t(e)z_t(e)-q_t(e)\widetilde\ell_t(e)=z_t(e)g_t(e)\widehat p_t(e)\le g_t(e)\widehat p_t(e)$,
and this is at most $1$ in every episode, so the left side
of~\eqref{apd:offsetbias} is at most $T$. Next compare consecutive inverse
rates at a visit: by~\eqref{apd:rbounds} and~\eqref{apd:gbounds},
\[
 \Lambda_{t+1}(e)\le\frac1{r_t}+\sqrt2\,r_t\bigl(n_t(e)+\widehat p_t(e)\bigr)
 \le\sqrt2\,\Lambda_t(e)+\sqrt2\,\frac{r_t\Lambda_t(e)}{\kappa+2Ir_t}
 \le\sqrt2\Bigl(1+\frac1{2I}\Bigr)\Lambda_t(e)\le\frac3{\sqrt2}\Lambda_t(e).
\]
Hence
$g_t(e)\widehat p_t(e)\le\frac3{\sqrt2}(\kappa+2Ir_t)\,\widehat p_t(e)/\Lambda_{t+1}(e)$.
For the action of rank $j$, the stability computation of
Lemma~\ref{apd:stage} gives
$\sum_{t=1}^{T}\widehat p_t(e)/\Lambda_{t+1}(e)\le\sqrt{T/(1+j)}\,L_V$. Moreover
$r_t\le r_{t+1}$ and $\Lambda_{t+1}(e)=r_{t+1}(r_{t+1}^{-2}+n_{t+1}(e))\ge r_{t+1}(T/(1+V)+n_{t+1}(e))$, so
\[
 \sum_{t=1}^T\frac{r_t\,\widehat p_t(e)}{\Lambda_{t+1}(e)}
 \le\sum_{t=1}^T\frac{\widehat p_t(e)}{T/(1+V)+n_{t+1}(e)}
 \le\ln\Bigl(1+\frac{(1+V)\,n_{T+1}(e)}{T}\Bigr)\le L_V .
\]
Summing over the $V$ actions with~\eqref{apd:ranksums}, the left side
of~\eqref{apd:offsetbias} is at most
$3\sqrt2\,\kappa L_V\sqrt{TV}+\min\{T,\,3\sqrt2\,IL_VV\}$, and
$\min\{a,b\}\le\sqrt{ab}$ finishes the proof of~\eqref{apd:offsetbias}.

\emph{Error for the comparator.}
Actions that are never sampled contribute nonpositive terms. For the
others apply~\eqref{apd:excess} at $s=T$, use $u(e)\le1$,
\eqref{apd:ranksums}, $r_{h,T}\le r_{\mathrm f}$ and~\eqref{apd:balance}:
\[
 \sum_{e\in\mathcal S_h}u(e)\Bigl(\frac{1+I}{\kappa}\sqrt{\frac T{j_e}}+\frac I\kappa r_{h,T}n_T(e)\Bigr)
 \le\frac{2(1+I)}{\kappa}\sqrt{TV}+\frac I\kappa\,r_{\mathrm f}\bigl(2T+S_\varsigma\bigr),
\]
where $j_e$ is the rank of $e$. The bounds
$r_{\mathrm f}T\le\sqrt{2TV}$ and
$r_{\mathrm f}S_\varsigma\le4\sqrt2(1+I)V/\kappa$ give~\eqref{apd:compbias}.
\end{proof}

\begin{proposition}[Regret for a general exploration parameter]\label{apd:general}
Fix $\kappa>0$ and one player. With probability at least
$1-\bigl[2HT(\lceil\log_2(1+\frac72T)\rceil+1)+1\bigr]\exp(-I)$,
\[
 \sup_{u\in Q}\sum_{t=1}^T\langle q_t-u,\ell_t\rangle
 \le\sum_{h=1}^H\Bigl(C_1(V_h)\sqrt{TV_h}+C_2\,V_h\Bigr),
\]
where, with $L_c=\ln(1+\frac{9T}{4I})$ and $L_V=\ln(\frac92+\frac72V)$,
\begin{align*}
 C_1(V)&=\bigl(2(1+c)+2\sqrt2\bigr)L_c+\bigl(1+3\sqrt2\,\kappa\bigr)L_V
        +\sqrt{3\sqrt2\,IL_V}+\frac{2+(2+2\sqrt2)I}{\kappa}+\sqrt{\frac I2}+2+3\sqrt2,\\
 C_2&=\frac{4\sqrt2(1+I)}{\kappa}(L_c+1)+\frac{14\sqrt2}{9}IL_c+\frac{4\sqrt2\,I(1+I)}{\kappa^2}.
\end{align*}
\end{proposition}
\begin{proof}
The total loss $Z_t\in[0,H]$ has conditional mean
$\langle q_t,\ell_t\rangle$ given $\mathcal F_{t-1}$ by~\eqref{apd:means}. The
Azuma--Hoeffding inequality gives
$\sum_{t=1}^{T}(\langle q_t,\ell_t\rangle-Z_t)\le H\sqrt{TI/2}$ outside an event of
probability at most $\exp(-I)$, and $H\sqrt T\le\sum_{h=1}^{H}\sqrt{TV_h}$ because every
stage is sampled in every episode. On the intersection of this event with
$\mathcal G$, sum~\eqref{apd:decomp} over $t$, bound the estimated regret by
Lemmas~\ref{apd:ftrl} and~\ref{apd:stage} and the two error terms by
Lemma~\ref{apd:errors}. All bounds hold simultaneously for every comparator
$u$.
\end{proof}

\paragraph{Proof of Theorem~\ref{thm:regret}.}
Take $\kappa=1$. Apply Proposition~\ref{apd:general} to both players. The
failure probability is at most
\[
 \bigl[4HT\bigl(\lceil\log_2(1+\tfrac72T)\rceil+1\bigr)+2\bigr]\exp(-I)
 \le4HT\log_2(8+28T)\exp(-I)=\delta,
\]
because $\lceil\log_2(1+\frac72T)\rceil+2\le\log_2(1+\frac72T)+3=\log_2(8+28T)$
and $2\le4HT$. It remains to simplify the constants for $\kappa=1$ and
$c\le\frac19$, that is, $T\ge4I$. With $\kappa=1$, the bounds
$\sqrt{IL_V}\le(I+L_V)/2$ and $\sqrt{I/2}\le(1+I)/(2\sqrt2)$ turn every term of
$C_1(V)$ into a multiple of $L_c$, $L_V$, $I$ or one:
\[
 C_1(V)\le\Bigl(\tfrac{20}9+2\sqrt2\Bigr)L_c+\Bigl(1+3\sqrt2+\tfrac{\sqrt{3\sqrt2}}2\Bigr)L_V
 +\Bigl(2+2\sqrt2+\tfrac{\sqrt{3\sqrt2}}2+\tfrac1{2\sqrt2}\Bigr)I+4+3\sqrt2+\tfrac1{2\sqrt2}.
\]
The three coefficients are approximately $5.05$, $6.27$ and $6.21$, so each is
below $\frac{19}3$, and the constant term, approximately $8.60$, is below $9$.
In $C_2$ the term $\frac{4\sqrt2\,I(1+I)}{\kappa^2}$ joins the first one, and
$4\sqrt2+\frac{14\sqrt2}9=\frac{50\sqrt2}9<8$ because $5000<72^2$. Hence
\[
 C_1(V)\le\tfrac{19}3\,(I+L_c+L_V)+9,\qquad
 C_2\le\Bigl(4\sqrt2+\tfrac{14\sqrt2}9\Bigr)(1+I)(1+I+L_c)\le8(1+I)(1+I+L_c).
\]
Finally we express the logarithms through $I$. Since $H\ge1$ and $\delta<1$,
$I\ge\ln(4T\log_236)\ge\ln(20T)$ and $I>3$. Hence
$1/c=\frac{9T}{4I}<\frac34T$ and $L_c\le\ln(1+\tfrac34T)\le I$; because $V\le T$,
also $L_V\le\ln(\frac92+\frac72T)\le\ln(8T)\le I$; and $9\le3I$. This gives
\[
 C_1(V)\le\tfrac{19}3\cdot3I+3I=22\,I,\qquad
 C_2\le8(1+I)(1+2I)\le25\,I^2 .
\]
The last inequality is equivalent to $9I^2-24I-8\ge0$, which holds because
$9I^2-24I-8=3I(3I-8)-8\ge9-8$ for $I\ge3$.
This is~\eqref{eq:reg} when $T\ge4I$. If $T<4I$ the bound is trivial: the regret
is at most $HT$, and $25I^2\sum_{h=1}^HV_h\ge25I^2H>HT$. The gap
bound~\eqref{eq:gap} follows from~\eqref{eq:online-to-batch}. \hfill$\square$

\subsection{Approximate Minimization}\label{app:approx}

Suppose that in episode $t$ the player uses a plan $q_t\in Q$ that minimizes
$F_t$ only approximately, and let
\[
 \rho_t=\max_{v\in Q}\langle\nabla F_t(q_t),q_t-v\rangle\ \ge0
\]
be its first-order (Frank--Wolfe) residual. By~\eqref{apd:affine} and
$F_t(q_t)\ge\min_{q\in Q}F_t(q)$, for every $v\in Q$,
\[
 F_t(v)\ge F_t(q_t)-\rho_t+\sum_{e\in\mathcal E}\lambda_t(e)B_c\bigl(v(e),q_t(e)\bigr).
\]
Using this in place of exact first-order optimality in the proof of
Lemma~\ref{apd:ftrl}, with $m_t$ replaced by $F_t(q_t)$ and
$F_{T+1}(q_{T+1})\le F_{T+1}(u)+\rho_{T+1}$, adds at most
$\sum_{t=1}^{T+1}\rho_t$ to the bound on the estimated regret. No other step
of the proof uses optimality: the concentration argument only requires that
$q_t$ be chosen before the draws of episode $t$. In self-play the gap bound
therefore increases by at most $T^{-1}\sum_{i\in\{X,Y\}}\sum_{t=1}^{T+1}\rho_{i,t}$. Since $F_1$ is constant, $\rho_{i,1}=0$. If both players attain a
residual of at most $\tau$ in each subsequent solve, this adds at most
$2\tau$ to the gap in exact arithmetic. We target $\tau=10^{-7}$ and
record the largest residual after a solve
(Section~\ref{sec:implementation}).

\subsection{Variants}\label{app:variants}

\paragraph{Stages before the first choice.}
Let $h^0_i$ be the first stage at which player $i$ has a reachable
information set with at least two actions. At a stage $h<h^0_i$ all moves of
the player up to and including stage $h$ are forced, so every plan has
$q(e)=1$ for every $e\in\mathcal E_h$. The terms of $F_t$ that involve these
actions are constant on $Q$ and do not affect the minimizers, and the stage
contributes $\langle q_t-u,\ell_t\rangle_h=0$ to the regret against every
comparator. The proof above therefore applies verbatim to the remaining
stages: the events of Lemma~\ref{apd:conc} are needed only there, and the
Azuma--Hoeffding step is applied to the loss collected at those stages, whose
range is their number. At every stage $h\ge h^0_i$ the player has at least two
reachable actions, because two actions of one menu have different
continuations at all later stages. We record the conclusion.

\begin{corollary}[Strategic stages]\label{cor:strategic}
Let $S_i=\{h\in[H]:h\ge h^0_i\}$, with $S_i=\emptyset$ if player $i$ never has a
choice. With probability at least $1-\delta$, simultaneously for both players,
\[
 \Reg_i(T)\le\sum_{h\in S_i}\Bigl(22\,I\sqrt{T\,V_{i,h}}+25\,I^2\,V_{i,h}\Bigr)
 \le\Gamma_T\sum_{h\in S_i}\sqrt{T\,V_{i,h}},\qquad\Gamma_T=22\,I+25\,I^2 .
\]
\end{corollary}
\begin{proof}
The first inequality was shown above; its failure probability is bounded as
in the proof of Theorem~\ref{thm:regret}. The second holds because one action
is sampled per stage and episode, so $V_{i,h}\le T$ and
$V_{i,h}\le\sqrt{T\,V_{i,h}}$.
\end{proof}

\paragraph{Smaller logarithmic factors for small target gaps.}
The second inequality of Corollary~\ref{cor:strategic} is convenient because
it holds for every budget. For small target gaps the first inequality gives a
better logarithmic factor. Let
$\Sigma=\sum_{i\in\{X,Y\}}\sum_{h\in S_i}\sqrt{V_{i,h}}$. A sum of squares of nonnegative
numbers is at most the square of their sum, so~\eqref{eq:online-to-batch} and
the first inequality give
\begin{equation}\label{apd:gapcounts}
 \Gap(\bar q_X,\bar q_Y)\le\frac{22\,I\,\Sigma}{\sqrt T}+\frac{25\,I^2\,\Sigma^2}{T}
\end{equation}
with probability at least $1-\delta$. If $0<\varepsilon\le30$ and
$T\ge2000\,I^2\,\Sigma_0^2/\varepsilon^2$ for some $\Sigma_0\ge\Sigma$, then
$I\,\Sigma/\sqrt T\le\varepsilon/\sqrt{2000}<\varepsilon/44$, because
$44^2=1936<2000$. The right-hand side of~\eqref{apd:gapcounts} is then at most
$\frac{22}{44}\varepsilon+\frac{25}{1936}\varepsilon^2\le\varepsilon$, since
$25\varepsilon\le750<\frac{1936}2$.

\paragraph{Dependence on the confidence level.}
For fixed $T$, $I$ and $V$, increasing $\kappa$ raises the
bound~\eqref{apd:offsetbias} on the loss removed by the offsets and lowers
the bound~\eqref{apd:compbias} on the comparator's estimation error.
With $\kappa=1$, the leading coefficient in Theorem~\ref{thm:regret} is
of order $I$. Choosing $\kappa=\sqrt I$ improves the dependence on $\delta$.

\begin{corollary}[Exploration parameter $\kappa=\sqrt I$]\label{cor:confidence}
Run Algorithm~\ref{alg:player} with $\kappa=\sqrt I$ and let
$L=\ln(5+4T)$. With probability at least $1-\delta$, simultaneously for both
players,
\[
 \Reg_i(T)\le15\sqrt I\,L\sum_{h=1}^H\sqrt{T\,V_{i,h}}+12\,I\,L\sum_{h=1}^HV_{i,h}.
\]
Consequently $T\ge1800\,I\,L^2HC/\varepsilon^2$ episodes suffice for a gap of at
most $0<\varepsilon\le H$. For fixed $T$, the right-hand side of this
budget condition is affine in $\ln(1/\delta)$. Solving for $T$ adds
at most iterated logarithms in $1/\delta$.
\end{corollary}
\begin{proof}
Apply Proposition~\ref{apd:general} with $\kappa=\sqrt I$ to both players, as
in the proof of Theorem~\ref{thm:regret}. Assume $T\ge4I$, so that
$c\le\frac19$, and recall $I>3$. Both logarithms are at most $L$:
$L_c\le\ln(1+\frac34T)\le L$ and, since $V\le T$,
$L_V\le\ln(\frac92+\frac72T)\le L$. Moreover $L\ge\ln(5+16I)>\ln53>3$. We bound
every term of $C_1$ by a multiple of $\sqrt I\,L$ and every term of $C_2$ by a
multiple of $I\,L$. Only the following elementary facts are needed:
\[
 1\le\frac L3,\qquad
 1\le\frac{\sqrt I}{\sqrt3}\le\frac35\sqrt I,\qquad
 \frac1{\sqrt I}\le\frac{\sqrt I}3,\qquad
 \sqrt{L_V}\le L,\qquad
 \sqrt2<\frac32 ,
\]
where $\sqrt3>\frac53$ gives the second one. With $\kappa=\sqrt I$ the terms of
$C_1$ in Proposition~\ref{apd:general} are bounded as follows:
\begin{align*}
 \bigl(2(1+c)+2\sqrt2\bigr)L_c+L_V&\le\Bigl(\tfrac{29}9+2\sqrt2\Bigr)L
   <\tfrac{56}9\cdot\tfrac35\sqrt I\,L<4\sqrt I\,L,\\
 3\sqrt2\,\kappa L_V&\le3\sqrt2\,\sqrt I\,L<\tfrac92\sqrt I\,L,\\
 \sqrt{3\sqrt2\,IL_V}&\le\sqrt{3\sqrt2}\,\sqrt I\,L<\tfrac{17}8\sqrt I\,L,\\
 \frac2\kappa&\le\tfrac23\sqrt I\le\tfrac29\sqrt I\,L,\\
 \frac{(2+2\sqrt2)I}{\kappa}+\sqrt{\frac I2}&=\Bigl(2+\tfrac{5\sqrt2}2\Bigr)\sqrt I
   <\tfrac{23}4\sqrt I\le\tfrac{23}{12}\sqrt I\,L,\\
 2+3\sqrt2&<\tfrac{13}2\le\tfrac{13}2\cdot\tfrac35\sqrt I\cdot\tfrac L3=\tfrac{13}{10}\sqrt I\,L .
\end{align*}
The third line uses $3\sqrt2<\frac92<(\frac{17}8)^2$. Since
$4+\frac92+\frac{17}8+\frac29+\frac{23}{12}+\frac{13}{10}=\frac{5063}{360}<15$,
we get $C_1\le15\sqrt I\,L$. For $C_2$ we also use $1+I\le\frac43I$ and
$L_c+1\le\frac43L$:
\begin{align*}
 \frac{4\sqrt2(1+I)}{\sqrt I}(L_c+1)&\le4\sqrt2\cdot\tfrac{16}9\sqrt I\,L
   \le4\sqrt2\cdot\tfrac{16}9\cdot\tfrac35\,I\,L<\tfrac{32}5\,I\,L,\\
 \tfrac{14\sqrt2}9\,IL_c&<\tfrac73\,I\,L,\\
 \frac{4\sqrt2\,I(1+I)}{\kappa^2}=4\sqrt2(1+I)&\le4\sqrt2\cdot\tfrac49\,I\,L<\tfrac83\,I\,L,
\end{align*}
and $\frac{32}5+\frac73+\frac83=\frac{57}5<12$, so $C_2\le12\,I\,L$.
If $T<4I$, the regret is at most $HT<4IH\le12\,I\,L\sum_{h=1}^HV_{i,h}$. For the
last claim, $\sum_{i\in\{X,Y\}}\sum_{h=1}^{H}\sqrt{V_{i,h}}\le\sqrt{2HC}$ and
$\sum_{i\in\{X,Y\}}\sum_{h=1}^{H}V_{i,h}\le C$. Since $\sqrt{1800}=30\sqrt2$, the
two terms of the gap are at most
$15\sqrt I\,L\sqrt{2HC/T}\le15\sqrt2\,\varepsilon/\sqrt{1800}=\varepsilon/2$ and
$12\,I\,LC/T\le\varepsilon^2/(150LH)\le\varepsilon/2$.
\end{proof}

\paragraph{Terminal payoffs (regret part of Corollary~\ref{cor:terminal}).}
Suppose the rewards before stage $H$ are known constants. Subtracting them
changes no Nash gap, so let the losses of stages $h<H$ be zero. The player
keeps the constraints~\eqref{eq:flow} at every stage and applies
Algorithm~\ref{alg:player} to stage $H$ only: estimates, weights and the count
$V_H(t)$ are kept for the actions of $\mathcal E_H$, and $F_t$ sums over
$\mathcal E_H$. Every step of the proof restricted to $h=H$ remains valid.
Lemma~\ref{apd:ftrl} uses first-order optimality on the full polytope $Q$ and
sums over the actions that appear in the objective. Lemmas~\ref{apd:conc},
\ref{apd:stage} and~\ref{apd:errors} concern one stage at a time, and the
union bound in Lemma~\ref{apd:conc} now runs over the $T$ possible first
visits at stage $H$. The observed loss $Z_t$ lies in $[0,1]$. Hence, with
$I$ evaluated at $H=1$, both players satisfy
$\Reg_i(T)\le22\,I\sqrt{T\,V_{i,H}}+25\,I^2V_{i,H}$ with probability at least
$1-\delta$.

\paragraph{Pooled forced moves (regret part of Proposition~\ref{prop:pool}).}
Label an action $e\in\mathcal E_h$ by $b=(h,s)$, where $s$ is the last
strategic action on the player's path up to and including $e$, and write
$s=\bot$ with $q(\bot)=1$ if there is none. By perfect recall the action $e$ determines $s$, and every plan satisfies $q(e)=q(s)$, because all
moves after $s$ are forced. For a label $b=(h,s)$ let $p_t(b)$ and $\ell_t(b)$
be the sums of $p_t(e)$ and $\ell_t(e)$ over the actions with this label. If
the player takes the actions leading to $s$ with certainty, the events of
reaching the different actions with label $b$ are disjoint, so
$0\le\ell_t(b)\le p_t(b)\le1$. Under a plan $q$ the label $b$ is observed with
probability $q(s)\,p_t(b)$, it contributes $q(s)\,\ell_t(b)$ to the expected
loss, and exactly one label is observed per stage, so
$\sum_{b\in\mathcal L_h}q(s_b)\,p_t(b)=1$, where $\mathcal L_h$ is the set of
labels of stage $h$ and $s_b$ is the strategic action of label $b$. These are the
properties~\eqref{apd:mass} and~\eqref{apd:means} with labels in place of
actions. The pooled algorithm keeps $n_t(b)$, $G_t(b)$ and $\lambda_t(b)$ per
label, counts sampled labels in $V_h(t)$, and minimizes
\[
 F_t(q)=\sum_{h=1}^H\sum_{b\in\mathcal L_h}\Bigl(q(s_b)\,G_t(b)+\sum_{t'=1}^{t-1}\Delta\lambda_{t'}(b)\,B_c\bigl(q(s_b),q_{t'}(s_b)\bigr)\Bigr)
\]
over $Q$. A label with $s=\bot$ contributes a constant to the objective.
We may drop this term, but we count the label on its first visit because it
can change the weights of other labels at the same stage. The objective is a convex function of the
plan, Lemma~\ref{apd:ftrl} holds with the sums taken over labels, and the
other lemmas use only the properties just listed. A newly observed label is
identified by its stage and the episode of its first visit, which is what the
union bound of Lemma~\ref{apd:conc} requires. This proves
Theorem~\ref{thm:regret} with the number $W_{i,h}$ of sampled labels in place
of $V_{i,h}$. Every sampled label contains a sampled action, so
$W_{i,h}\le V_{i,h}$. The same argument applies to the terminal variant.

% ---------------------------------------------------------------------------
\section{Minimax Complexity by Depth Profile}\label{app:profile}
% ---------------------------------------------------------------------------

This appendix proves Theorem~\ref{thm:profile} and its companions: the
statement for exact action counts, a regret version that holds for every
budget, the terminal-payoff rate of Corollary~\ref{cor:terminal} and the
pooled version of Proposition~\ref{prop:pool}. A choice made with $d$ stages
left can affect all $d$ rewards. In the upper bounds we sum the regret over
stages; in the lower bounds we select one stage and repeat a single reward
from that stage onward.

\subsection{Proof of Theorem~\ref{thm:profile}}

\paragraph{Effective bounds.}
For each player $i$ and stage $h$ let $a_{i,h}\ge1$ be an integer upper bound
on the number of reachable actions at that stage. After completing short
plays with forced moves, every reachable action before stage $H$ has a
continuation at the next stage, and by perfect recall different actions have
different continuations. The number of reachable actions at stage $h$ is thus
at most every later bound, and replacing $a_{i,h}$ by
$\min_{r\in\{h,\dots,H\}}a_{i,r}$ leaves the class of games unchanged. This is why
Definition~\ref{def:class} takes the bounds to be nondecreasing. Recall
$d_h=H-h+1$, $\Phi=\Phi(\boldsymbol a)=\max_{i\in\{X,Y\},\,h\in[H]}(a_{i,h}-1)d_h^2$, and let
$\mathfrak h_H=\sum_{s=1}^H1/s$ be the $H$th harmonic number.

\begin{theorem}[Episode complexity for a depth profile]\label{thm:depthbudgets}
If $\Phi=0$, every pair of strategies is an equilibrium. Otherwise let $h_*$
be the earliest stage at which some player attains the maximum in $\Phi$.
\begin{enumerate}[leftmargin=*,itemsep=1pt,topsep=2pt]
\item \emph{Lower bound.} For $0<\delta\le\frac18$ and
$0<\varepsilon\le d_{h_*}/16$, every learning rule that is
$(\varepsilon,\delta)$-correct on all games of $\mathcal G(\boldsymbol a)$ uses
at least $\Phi\ln(1/\delta)/(128\,\varepsilon^2)$ episodes. This holds even if
the learner knows both trees and observes both players' trajectories.
\item \emph{Upper bound.} For every $\varepsilon>0$ and $\delta\in(0,1)$,
Algorithm~\ref{alg:player} in self-play is $(\varepsilon,\delta)$-correct on
all games of $\mathcal G(\boldsymbol a)$ whenever
\[
 T\ \ge\ \frac{8\,\Gamma_T^2\,\mathfrak h_H^2\,\Phi}{\varepsilon^2},\qquad\Gamma_T=22\,I+25\,I^2 .
\]
For $\varepsilon\le30$ the smaller budget
$T\ge16000\,I^2\,\mathfrak h_H^2\,\Phi/\varepsilon^2$ suffices.
\end{enumerate}
\end{theorem}

\begin{proof}
\emph{Upper bound.}
By Corollary~\ref{cor:strategic}, with probability at least $1-\delta$ both
players satisfy $\Reg_i(T)\le\Gamma_T\sum_{h\in S_i}\sqrt{TV_{i,h}}$, where
$S_i$ contains the stages from the player's first choice on. At these stages
the player has at least two reachable actions, so $a_{i,h}\ge2$ and
\[
 \sqrt{V_{i,h}}\le\sqrt{a_{i,h}}\le\sqrt{2(a_{i,h}-1)}\le\frac{\sqrt{2\Phi}}{d_h}.
\]
Since $\sum_{h=1}^H1/d_h=\mathfrak h_H$, summing the two regrets and
applying~\eqref{eq:online-to-batch} gives
$\Gap(\bar q_X,\bar q_Y)\le2\,\Gamma_T\,\mathfrak h_H\sqrt{2\Phi/T}$, which is
at most $\varepsilon$ under the stated condition. The same estimate of the
counts gives
$\sum_{i\in\{X,Y\}}\sum_{h\in S_i}\sqrt{V_{i,h}}\le2\sqrt{2\Phi}\,\mathfrak h_H$, and
the remark after Corollary~\ref{cor:strategic} with this bound in the place of
$\Sigma_0$ yields the budget for $\varepsilon\le30$, since $\Sigma_0^2=8\,\mathfrak h_H^2\,\Phi$. If
$\Phi=0$, both players have only forced moves and every pair has gap zero.

\emph{Lower-bound game.}
Choose a player $i$ attaining the maximum at stage $h_*$ and put
$k=a_{i,h_*}\ge2$ and $d=d_{h_*}$. The player has a single menu of $k$
actions at stage $h_*$; we call them \emph{arms}. All its earlier moves are
forced, and after choosing an arm it remembers the choice and has only forced
moves. The other player follows a single forced path. The active player has
one action at each earlier stage and $k$ at each stage from $h_*$ on, which
respects the bounds because they are nondecreasing.

The rewards before $h_*$ are zero. As in \citet[App.~C.1]{fiegel23}, at stage
$h_*$ we draw a binary outcome for the selected arm and pay it at each of the
$d$ remaining stages. The probability of a one is the arm's mean, and given
the arm the draw is independent of the past. Both players receive the rewards
at the end of the episode, so repeating the outcome multiplies its effect on
the expected return by $d$ while giving one observation. We take the active
player to be the maximizer; for a minimizer we pay the complement of the
draw, which gives the same gaps. Figure~\ref{fig:hard}(a) shows the two
extreme cases $h_*=1$ and $h_*=H$.

\emph{An event that distinguishes two games.}
Consider any learner that uses $T$ episodes. Let $P_0$ be the law of its
training record when all means are $\frac12$; the record includes both
players' observations, the learner's randomization and its final
recommendation. For $j=1,\dots,k$ let $P_j$ be the law when only the mean of
arm $j$ is raised to $\frac12+4\varepsilon/d$. Since $h_*$ is the earliest
maximizing stage, the assumed range gives $4\varepsilon/d\le\frac14$. Let
$\rho_j$ be the probability that the recommended strategy assigns to arm $j$.
Under $P_j$ the gap is $4\varepsilon(1-\rho_j)$, so the event
$F_j=\{\rho_j<\frac34\}$ has $P_j(F_j)\le\delta$ for an
$(\varepsilon,\delta)$-correct learner. Under $P_0$ every recommendation
assigns probability at least $\frac34$ to at most one arm, hence
$\sum_{j=1}^kP_0(F_j)\ge k-1$.

\emph{Information per episode.}
For Bernoulli laws with means $p,q$ write
$\mathrm{kl}(p,q)=p\ln(p/q)+(1-p)\ln((1-p)/(1-q))$. Let $N_j$ count the
episodes in which arm $j$ is chosen and let $\E_0$ denote expectation under
$P_0$. Given the same past, the learner acts in the same way in both games,
and only observations of arm $j$ contribute to the likelihood ratio. The
chain rule for relative entropy gives
\[
 D_{\mathrm{KL}}(P_0\|P_j)=\E_0[N_j]\,D_0,\qquad
 D_0=\mathrm{kl}\bigl(\tfrac12,\tfrac12+\tfrac{4\varepsilon}d\bigr)
    =-\tfrac12\ln\bigl(1-64\varepsilon^2/d^2\bigr).
\]
Replacing the record by the indicator of $F_j$ cannot increase the relative
entropy, so
\[
 \E_0[N_j]\,D_0\ \ge\ \mathrm{kl}\bigl(P_0(F_j),P_j(F_j)\bigr)\ \ge\ P_0(F_j)\ln\frac1\delta-\ln2 ,
\]
where the second inequality uses $P_j(F_j)\le\delta$ and the bound $\ln2$
on the binary entropy. Since $\sum_{j=1}^{k}N_j=T$ and
$\ln2\le\frac13\ln(1/\delta)$ for $\delta\le\frac18$, summation over $j$ yields
\[
 T\,D_0\ \ge\ (k-1)\ln\frac1\delta-k\ln2\ \ge\ \frac{k-1}3\ln\frac1\delta
\]
for $k\ge2$, because then $k\le2(k-1)$. For $z=64\varepsilon^2/d^2\le\frac14$ we have
$-\ln(1-z)\le z/(1-z)\le\frac43z$, so $D_0\le\frac23z=128\varepsilon^2/(3d^2)$. Substituting
$(k-1)d^2=\Phi$ proves the lower bound.
\end{proof}

\paragraph{Proof of Theorem~\ref{thm:profile}.}
The two bounds are those of Theorem~\ref{thm:depthbudgets}. The upper bound is
$\widetilde O(\Phi/\varepsilon^2)$ because $\Gamma_T$ and $\mathfrak h_H$ are
polylogarithmic in $T$, $H$ and $1/\delta$. The algorithm takes only $T$, $H$
and $\delta$ as inputs. The statement for exact counts is
Corollary~\ref{cor:exactprofile} below. \hfill$\square$

\begin{corollary}[Exact depth profiles]\label{cor:exactprofile}
For each player $i$ fix a nondecreasing vector of positive integers
$(a_{i,h})_{h=1}^H$. The bounds of Theorem~\ref{thm:depthbudgets} hold for the
class of games with exactly these counts, even when both players know the
counts and both trees.
\end{corollary}
\begin{proof}
The upper bound is unchanged. For the lower bound, construct a deterministic
tree for each player that does not depend on the other player's actions. A
\emph{prefix} is the sequence of actions a player has taken up to a given
stage. Start with one empty prefix, so $a_{i,0}=1$. At stage $h$ give one
prefix from stage $h-1$ a menu of size $1+a_{i,h}-a_{i,h-1}$ and every other
prefix a singleton menu. Each information set records the player's previous
actions. The $a_{i,h-1}$ prefixes thus extend to exactly $a_{i,h}$ prefixes,
each ending in a distinct action, and the player can select any prefix with
probability one. The two trees are the same for every choice of rewards.

Choose a player $i$ attaining the maximum at stage $h_*$. The $k=a_{i,h_*}$
prefixes at this stage serve as arms. Earlier stages pay zero. At stage $h_*$
we draw a Bernoulli outcome for the selected prefix and pay it at each
remaining stage, complementing the rewards if the active player minimizes.
The payoff depends only on the prefix at $h_*$ and the outcome, and the
players observe the outcome after the episode, so it creates no additional
information sets. The recommended strategy induces a distribution on the $k$
prefixes, and the active player can deviate to any of them. If prefix $j$
has a mean advantage of $4\varepsilon/d_{h_*}$ and recommendation probability
$\rho_j$, the gap is $4\varepsilon(1-\rho_j)$, and each episode supplies one
Bernoulli observation of the selected prefix. The change of measure in the
proof of Theorem~\ref{thm:depthbudgets} applies without change.
\end{proof}

When the number of episodes is small compared with the number of actions at a
stage, a player can have sampled at most $T$ of them. Taking this into
account gives a regret bound that is tight for every budget.

\begin{corollary}[Regret for every budget]\label{cor:profile-regret}
For player $i$ and $T\ge1$ define
\[
 M_{i,T}=\max_{h\in[H]:\,a_{i,h}\ge2}d_h\,\min\bigl\{T,\sqrt{a_{i,h}\,T}\bigr\},
\]
where an empty maximum is zero. With probability at least $1-\delta$, the
regret of Algorithm~\ref{alg:player} on every game of
$\mathcal G(\boldsymbol a)$ satisfies
$\Reg_i(T)\le\Gamma_T\,\mathfrak h_H\,M_{i,T}$ for both players. Conversely,
for every $0<\delta\le\frac18$ and every learner, if $M_{i,T}>0$ there is a
game with the exact counts $\boldsymbol a$ on which, with probability greater
than $\delta$,
\[
 \Reg_i(T)>\frac1{32}\max_{h\in[H]:\,a_{i,h}\ge2}d_h\,
 \min\Bigl\{T,\sqrt{(a_{i,h}-1)\,T\ln(1/\delta)}\Bigr\}.
\]
\end{corollary}
\begin{proof}
At every stage of $S_i$ we have $V_{i,h}\le\min\{T,a_{i,h}\}$, hence
$\sqrt{TV_{i,h}}\le M_{i,T}/d_h$, and Corollary~\ref{cor:strategic} gives the
upper bound after summing over $h$.

For the converse choose a stage $h$ attaining the maximum in the lower bound,
write $k=a_{i,h}$ and $d=d_h$, and set
\[
 \varepsilon=\frac d{32}\min\Bigl\{1,\sqrt{(k-1)\ln(1/\delta)/T}\Bigr\}.
\]
Use the trees of Corollary~\ref{cor:exactprofile} with the $k$ prefixes at
stage $h$ as arms. Since $\varepsilon\le d/16$, the change of measure at this
stage shows that an $(\varepsilon,\delta)$-correct recommendation on every
such game requires at least
$(k-1)d^2\ln(1/\delta)/(128\varepsilon^2)\ge8T$ episodes. Now consider the
average of the learner's first $T$ plans. The other player's strategy does
not affect the payoffs, so on every history the gap of this recommendation
equals the regret of the active player divided by $T$. A regret bound of
$T\varepsilon$ with probability at least $1-\delta$ on every game would
therefore give an $(\varepsilon,\delta)$-correct rule with $T$ episodes, a
contradiction.
\end{proof}

\subsection{Terminal Payoff: Proof of Corollary~\ref{cor:terminal}}\label{app:terminal-payoff}

Suppose the only reward that can vary with play is the payoff $U\in[0,1]$ to
the row player at stage $H$; earlier stages may pay known constants. Each
player observes its own trajectory and $U$, and the terminal losses are $1-U$
and $U$. Put $K_{\mathrm{term}}=\max_{i\in\{X,Y\}}(a_{i,H}-1)$.

\emph{Upper bound.} By Appendix~\ref{app:variants}, Algorithm~\ref{alg:player}
applied to the last stage satisfies
$\Reg_i(T)\le\Gamma_T\sqrt{T\,V_{i,H}}$ for both players with probability at
least $1-\delta$, where $I$ is evaluated at $H=1$. For
$K_{\mathrm{term}}\ge1$ each $V_{i,H}\le K_{\mathrm{term}}+1\le2K_{\mathrm{term}}$,
so by~\eqref{eq:online-to-batch} a budget
$T\ge8\,\Gamma_T^2K_{\mathrm{term}}/\varepsilon^2$ suffices. The argument
leading to~\eqref{apd:gapcounts}, applied to the single stage $H$ with
$\sqrt{V_{X,H}}+\sqrt{V_{Y,H}}\le2\sqrt{2K_{\mathrm{term}}}$, shows that
$T\ge16000\,I^2K_{\mathrm{term}}/\varepsilon^2$ suffices as well. If
$K_{\mathrm{term}}=0$, monotonicity implies that each player has one reachable
action at every stage, and every pair has gap zero.

\emph{Lower bound.} Construct the two trees of
Corollary~\ref{cor:exactprofile} with the prescribed counts and choose a
player with $k=K_{\mathrm{term}}+1$ terminal prefixes. In game $j$ the
terminal payoff is Bernoulli with mean $\frac12+4\varepsilon$ on prefix $j$
and mean $\frac12$ on the others, complemented if the player minimizes. Each
episode reveals one Bernoulli outcome, so the change of measure of
Theorem~\ref{thm:depthbudgets} applies with $d=1$ and $k$ arms and gives the
necessary budget $(k-1)\ln(1/\delta)/(128\varepsilon^2)$ for
$0<\varepsilon\le\frac1{16}$ and $0<\delta\le\frac18$. The trees are the same
in all these games, so revealing them does not change the likelihood ratios.
\hfill$\square$

For the two games of Figure~\ref{fig:hard}(a), the player has two terminal
actions when it chooses at the first stage and $H+1$ when it chooses at the
last. With a terminal payoff the rates are therefore
$\widetilde\Theta(1/\varepsilon^2)$ and $\widetilde\Theta(H/\varepsilon^2)$, as
listed in Table~\ref{tab:settings}.

\subsection{Pooled Labels: Minimax Part of Proposition~\ref{prop:pool}}\label{app:compression}

At a given stage a private signal may distinguish many information sets at
which only one action is legal. For example, suppose the player chooses one
of $k$ arms, receives a private signal in $\{1,\dots,m\}$ and then takes only
forced moves. There are $km$ actions at each later stage but only $k$ labels.
Pooling combines the observations of each arm across signals, even if the
loss depends on the signal. The regret statement was proved in
Appendix~\ref{app:variants}. Let $D_{i,h}$ be the number of reachable labels
of player $i$ at stage $h$.

\emph{Upper bound.} Every reachable label at a stage $h<H$ has a reachable
continuation at the next stage. If the next move is forced it keeps $s$; if
it is strategic, perfect recall identifies the preceding strategic action
from the new information set. The continuation thus determines the preceding
label, so $D_{i,h}$ is nondecreasing in $h$. A first strategic choice has at
least two actions, which have distinct labels at all later stages; hence
$D_{i,h}=1$ only if the sole label is $(h,\bot)$, whose mass is constant.
For nondecreasing bounds $a_{i,h}$ on $D_{i,h}$ we omit the stages with
$a_{i,h}=1$ and use $W_{i,h}\le D_{i,h}\le a_{i,h}$ in the upper-bound argument
of Theorem~\ref{thm:depthbudgets}.

\emph{Lower bound.} The game in the proof of Theorem~\ref{thm:depthbudgets}
has one reachable label per stage before the choice and $k$ per stage from
the choice on, so it satisfies the bounds on labels and gives the same lower
bound. For exact counts consider the trees of
Corollary~\ref{cor:exactprofile}. Two distinct prefixes at the same stage
first differ at an information set with at least two actions, because
neither chance nor the opponent influences the player's path, and later
strategic information sets identify this first difference. The two prefixes
thus have distinct labels, and the number of labels at each stage equals the
prescribed number of actions. The same remarks apply to the terminal
variant. \hfill$\square$

% ---------------------------------------------------------------------------
\section{Total Action Budgets and Branching Trees}\label{app:caps}
% ---------------------------------------------------------------------------

This appendix proves the last two rows of Table~\ref{tab:settings}. The first
concerns classes of games described by the total number of actions of each
player, the description used by \citet{fiegel23}. The second concerns trees
in which every menu offers a choice.

\subsection{Total Action Budgets}

Let $a,b\ge H$ be integer upper bounds on the total numbers of reachable
actions of players $X$ and $Y$; a forced move counts once at each distinct
information set. At least one action per stage is unavoidable, so the excess
budgets are $E_X=a-H$ and $E_Y=b-H$. Put
\[
 E=\max\{E_X,E_Y\},\qquad d=\min\{E,H\},\qquad
 K(v)=(v-H)\min\{v-H,H\},\qquad D=K(a)+K(b).
\]
The number $d$ bounds how many stages can remain when the first choice
occurs. For $E>0$ let
\[
 k=1+\lfloor E/d\rfloor,\qquad\theta=1-\frac1{\lfloor k/2\rfloor+1}\ \ge\frac12 .
\]
Write $N^\star(\varepsilon,\delta)$ for the smallest budget for which some
learning rule is $(\varepsilon,\delta)$-correct on every game satisfying
these budgets.

\begin{theorem}[Complexity under total action budgets]\label{thm:cap-complexity}
If $E>0$, $0<\delta\le\frac18$ and $0<\varepsilon<d/2$, then
$N^\star(\varepsilon,\delta)=\widetilde\Theta(D/\varepsilon^2)$. For $E>0$,
the following bounds hold over the indicated ranges. Both lower bounds
assume $0<\delta\le\frac18$.
\begin{enumerate}[leftmargin=*,itemsep=1pt,topsep=2pt]
\item Algorithm~\ref{alg:player}, which takes only $T$, $H$ and $\delta$ as
inputs, is $(\varepsilon,\delta)$-correct for every $\varepsilon>0$ and
$\delta\in(0,1)$ whenever $T\ge8\,\Gamma_T^2D/\varepsilon^2$, with
$\Gamma_T=22I+25I^2$, and for $\varepsilon\le30$ whenever
$T\ge8000\,I^2D/\varepsilon^2$.
\item For $0<\varepsilon\le d/16$ every $(\varepsilon,\delta)$-correct rule
needs at least $D\ln(1/(4\delta))/(512\,\varepsilon^2)$ episodes.
\item For $d/16\le\varepsilon<\theta d$ it needs at least
$3D/(4096\,\varepsilon^2)$ episodes.
\end{enumerate}
The lower bounds hold for a learner that observes both players'
trajectories. If $E=0$, every pair of strategies is an equilibrium.
\end{theorem}

\begin{proof}
\emph{Upper bound.}
Fix a player whose tree has $v$ actions. If the player never has a choice,
its regret is zero. Otherwise let $h_0$ be the first stage at which it can
choose between at least two actions and set $s=H-h_0+1$. By
Corollary~\ref{cor:strategic}, with probability at least $1-\delta$ the regret
of each such player is at most $\Gamma_T\sum_{h=h_0}^{H}\sqrt{TV_h}$. Let $A_h$ be the
number of its reachable actions at stage $h$. Two actions of the first
strategic menu have reachable continuations at every later stage, and perfect
recall distinguishes them, so $A_h\ge2$ for $h\ge h_0$. Each of the last $s$
stages therefore uses at least one of the $v-H$ excess actions, which gives
$s\le\min\{v-H,H\}$. The earlier $H-s$ stages contain at least one action
each, so $\sum_{h=h_0}^{H}A_h\le v-H+s\le2(v-H)$. By the Cauchy--Schwarz
inequality,
\[
 \sum_{h=h_0}^H\sqrt{V_h}\le\sqrt{s\sum_{h=h_0}^HA_h}\le\sqrt{2K(v)} .
\]
Since $K$ is nondecreasing, adding the two regrets bounds the gap of the
average plans by
$\Gamma_T\sqrt2\,(\sqrt{K(a)}+\sqrt{K(b)})/\sqrt T\le2\,\Gamma_T\sqrt{2D/T}$,
which is at most $\varepsilon$ when $T\ge8\,\Gamma_T^2D/\varepsilon^2$. The same
counts give $\sum_{i\in\{X,Y\}}\sum_{h\in S_i}\sqrt{V_{i,h}}\le\sqrt{2K(a)}+\sqrt{2K(b)}\le2\sqrt D$,
and the remark after Corollary~\ref{cor:strategic} yields the second budget,
since the square of this bound is $4D$.

\emph{Lower-bound game.}
Give the player with excess budget $E$ a single information set with $k$
actions at stage $H-d+1$. Each action is one bandit arm. All earlier moves
are forced, and each arm leads to a separate chain of forced moves through
stage $H$. The active player has $H-d+dk=H+d(k-1)\le H+E$ actions; the other
player has one information set and one action at each stage. For a
maximizing active player the first $H-d$ rewards are zero. In each episode
the outcome of the chosen arm is paid at each of the last $d$ stages, so an
episode supplies one binary observation. If the active player minimizes we
complement the rewards. All games of the construction have identical menus
and satisfy both budgets. By the definitions of $D$ and $k$,
\[
 D\le2Ed,\qquad k-1=\lfloor E/d\rfloor\ge\frac E{2d}.
\]

\emph{Lower bound for $0<\varepsilon\le d/16$.}
We follow \citet[Thm.~C.2]{fiegel23}. Fix a learner with budget $N$ that is
$(\varepsilon,\delta)$-correct on the class. Let $P_0$ be the law of its
record when all arms are Bernoulli with mean $\frac12$, and $P_j$ the law
when arm $j$ has mean $\frac12+\alpha$ with $\alpha=4\varepsilon/d\le\frac14$.
Write $\omega_j$ for the probability of arm $j$ under the recommendation. In
game $j$ the gap is $d\alpha(1-\omega_j)$, so accuracy $\varepsilon$ requires
$\omega_j\ge\frac34$, and the event $F_j=\{\omega_j>\frac12\}$ satisfies
$P_j(F_j)\ge1-\delta$. The events $F_j$ are disjoint, so at least $k-1$
indices satisfy $P_0(F_j)\le\frac12$. Let $N_j$ be the number of pulls of arm
$j$. As in Appendix~\ref{app:profile},
\[
 D_{\mathrm{KL}}(P_0\|P_j)=\E_0[N_j]\,\mathrm{kl}\bigl(\tfrac12,\tfrac12+\alpha\bigr)\le4\alpha^2\,\E_0[N_j],
\]
because $\mathrm{kl}(\frac12,\frac12+\alpha)=-\frac12\ln(1-4\alpha^2)\le\frac23\cdot4\alpha^2$ for
$4\alpha^2\le\frac14$, as in Appendix~\ref{app:profile}. For any of the $k-1$ indices with $P_0(F_j)\le\frac12$,
\[
 D_{\mathrm{KL}}(P_0\|P_j)\ge\mathrm{kl}\bigl(P_0(F_j),P_j(F_j)\bigr)\ge\tfrac12\ln\frac1\delta-\ln2=\tfrac12\ln\frac1{4\delta} ,
\]
using $P_0(F_j^{\mathsf c})\ge\frac12$, $P_j(F_j^{\mathsf c})\le\delta$ and the
bound $\ln2$ on the binary entropy. Summing over these indices, using
$\sum_{j=1}^{k}\E_0[N_j]\le N$ and $4\alpha^2=64\varepsilon^2/d^2$, yields
\[
 N\ge\frac{(k-1)d^2}{128\,\varepsilon^2}\ln\frac1{4\delta}\ge\frac{D}{512\,\varepsilon^2}\ln\frac1{4\delta},
\]
where the last step uses $(k-1)d^2\ge\frac{Ed}2\ge\frac D4$.

\emph{Lower bound for $d/16\le\varepsilon<\theta d$.}
Now let arm $j$ always pay one and every other arm always pay zero. Fix the
learner's random choices and follow its actions when every observed reward
is zero. It can test at most $N$ distinct arms. Whenever $j$ is untested, the
learner observes this same record and returns the same arm distribution
$\omega$. Its gap in game $j$ is $d(1-\omega_j)$, so accuracy $\varepsilon$
requires $\omega_j\ge1-\varepsilon/d$. For $\varepsilon<\theta d$ this
threshold exceeds $1/(\lfloor k/2\rfloor+1)$, and at most $\lfloor k/2\rfloor$
arms can receive that much probability. Averaging over a uniform choice of
$j$ and then over the learner's random choices gives
\[
 1-\delta\le\frac{N+\lfloor k/2\rfloor}{k},\qquad\text{hence}\qquad N\ge\frac{3k}8 .
\]
If $\varepsilon\ge d/16$, then $D\le2Ed\le2kd^2\le512\,k\,\varepsilon^2$, which
proves the third claim. Since $\theta\ge\frac12$, the three claims cover
every $0<\varepsilon<d/2$. If $E=0$ both players have only forced moves.
For $a+b=C\ge4H$ we have $E\ge C/2-H\ge C/4\ge H$, so $d=H$ and
$D\ge EH\ge HC/4$. This yields the total-action lower bound in
Table~\ref{tab:rates} for $0<\varepsilon\le H/16$.
\end{proof}

\paragraph{Remark.}
For $d/16\le\varepsilon\le d/3$ the dependence on $\delta$ can be restored.
Let arm $j$ pay one with probability $\frac34$ and all other arms pay zero. A
recommendation with gap at most $\varepsilon$ must give arm $j$ probability
at least $1-4\varepsilon/(3d)>\frac12$. Fix the learner's random choices and
let $n_j$ be the number of pulls of arm $j$ on the all-zero record. For at
least $k-1$ values of $j$ the recommendation on that record gives arm $j$
insufficient probability, and in each such game the all-zero record occurs
with probability $4^{-n_j}$. Averaging over a uniform $j$ and the learner's
random choices, and using the convexity of $t\mapsto4^{-t}$ with
$\sum_{j=1}^{k}n_j\le N$,
\[
 \delta\ge\frac{k-1}k\,4^{-N/(k-1)},\qquad
 N\ge\frac{k-1}{\ln4}\ln\frac{k-1}{k\,\delta}\ge\frac{D}{1024\,\varepsilon^2\ln4}\ln\frac1{2\delta}.
\]

\subsection{Branching Trees}

\begin{corollary}[Branching at every stage]\label{cor:branch}
Suppose every reachable menu of both players has at least two actions and
every action before stage $H$ has a reachable continuation. Then
Algorithm~\ref{alg:player} is $(\varepsilon,\delta)$-correct whenever
$T\ge24\,\Gamma_T^2\,C/\varepsilon^2$, and for $\varepsilon\le30$ whenever
$T\ge47000\,I^2\,C/\varepsilon^2$.
\end{corollary}
\begin{proof}
Different actions at stage $h$ have different continuations at stage $h+1$,
each with at least two actions, so $A_{i,h+1}\ge2A_{i,h}$ and
$A_{i,h}\le2^{-(H-h)}A_{i,H}$. Summing the geometric series,
\[
 \sum_{h=1}^H\sqrt{V_{i,h}}\le\sqrt{A_{i,H}}\sum_{m=0}^{\infty}2^{-m/2}=\frac{\sqrt2}{\sqrt2-1}\sqrt{A_{i,H}}=(2+\sqrt2)\sqrt{A_{i,H}}\le(2+\sqrt2)\sqrt{C_i},
\]
where $C_i$ is the number of actions of player $i$. By
Corollary~\ref{cor:strategic} and~\eqref{eq:online-to-batch} the gap is at most
$(2+\sqrt2)\,\Gamma_T(\sqrt{C_X}+\sqrt{C_Y})/\sqrt T\le(2+\sqrt2)\,\Gamma_T\sqrt{2C/T}$, and
$2(2+\sqrt2)^2=12+8\sqrt2<24$ because $\sqrt2<\frac32$. For the second budget apply the
remark after Corollary~\ref{cor:strategic} with $\Sigma_0=(2+\sqrt2)\sqrt{2C}$; then
$2000\,\Sigma_0^2=(24000+16000\sqrt2)\,C<47000\,C$, because $\sqrt2<\frac{23}{16}$.
\end{proof}

\citet[Thm.~4.4]{fiegel23} obtained the rate $\widetilde O(C/\varepsilon^2)$
for known trees with fixed menu sizes; the corollary shows that it holds for
unknown trees as well.

% ---------------------------------------------------------------------------
\section{A Lower Bound for Adaptive FTRL with a Uniform Reference}\label{app:published-lower}
% ---------------------------------------------------------------------------

We analyze update (U2) of \citet[Algorithm~2]{fiegel23} on the
continue-or-exit game of Section~\ref{sec:separation}. The uniform plan pays
no regularization penalty, whereas a plan that often reaches the end of the
game pays a penalty at many successive decisions. We compare these two costs
for fixed learning and exploration parameters
(Theorem~\ref{thm:published-comb}) and then substitute the bounds on the
parameters to prove Theorem~\ref{thm:comb}.

\subsection{The Update}

Throughout this appendix $q_t=q_{X,t}$ is the row player's plan in episode
$t$ of Adaptive FTRL, and $\eta>0$ and $\gamma>0$ are its base learning rate
and its exploration parameter. Before episode $t$ let $n_t(e)$ be the
cumulative reach estimate of action $e$ and $G_t(e)$ its cumulative estimated
loss, both starting at zero. When $e$ is sampled with observed loss $z_t(e)$,
\[
 n_{t+1}(e)=n_t(e)+\frac1{q_t(e)+\gamma/(1+n_t(e))},\qquad
 G_{t+1}(e)=G_t(e)+\frac{z_t(e)}{q_t(e)+\gamma/(1+n_t(e))},
\]
and unsampled actions keep their values. Let $\mathcal X$ be the set of the row
player's information sets. At an information set $x\in\mathcal X$ let
$\bar n_t(x)$ be the average of the estimates over its menu. Write
$y\succeq x$ if $y=x$ or the row player recalls visiting $x$ at $y$. The local
learning rate $\eta_t(x)$ is given by
\[
 \bar n_t(x)=\frac1{|\mathcal A(x)|}\sum_{a\in\mathcal A(x)}n_t(x,a),\qquad
 \frac1{\eta_t(x)}=\frac{1+\max_{y\in\mathcal X:\,y\succeq x}\bar n_t(y)}{\eta}.
\]
A large estimate at a descendant thus decreases the learning rate at every
preceding information set. For a plan $q$ let $\pi_q^x$ be its conditional
action distribution at $x$. The reference $\pi^{0,x}$ is uniform on
$\mathcal A(x)$ and $q^0$ is its realization plan. Adaptive FTRL chooses $q_t$
to minimize
\[
 F_t^{\mathrm A}(q)=\langle q,G_t\rangle+\sum_{x\in\mathcal X}\frac{q(\operatorname{par}(x))}{\eta_t(x)}\,
 D_{\mathrm{KL}}\bigl(\pi_q^x\,\|\,\pi^{0,x}\bigr),
\]
where an information set with zero incoming mass contributes zero. For a
budget of $T$ episodes, a row player with $A$ actions and a confidence
parameter $\delta_0\in(0,1)$, set $\iota=\ln(3AT/\delta_0)$ and
$v=1+\log_2(1+T)$. The base parameters of \citet[Thm.~5.1]{fiegel23} are
\[
 \eta_0=2\sqrt{\frac{\iota T}{vA}},\qquad\gamma_0=\sqrt{\frac{2\iota HT}{vA}} .
\]

\subsection{A Bound at a Fixed Budget}

\begin{theorem}[Uniform-reference Adaptive FTRL at a fixed budget]\label{thm:published-comb}
Let $H\ge4$, $T\ge1$ and $\eta,\gamma>0$. Consider the continue-or-exit game
with any exit loss $0<\Delta\le1$ and any number $A\ge A_0$ of row actions.
Set $g=\max\{1,\gamma\}$ and $k=\lceil4g\ln(1+g)\rceil$. The average plans of
Adaptive FTRL with the uniform reference satisfy
\begin{align*}
 \Pr\bigl\{\Gap(\bar q_X,\bar q_Y)\ge\Delta/2\bigr\}&\ge\tfrac78
 &&\text{if }T\eta\Delta\le H/64,\\
 \Pr\bigl\{\Gap(\bar q_X,\bar q_Y)\ge\Delta/8\bigr\}&\ge\tfrac78-\exp(-T/64)
 &&\text{if }k\le T/8\text{ and }\eta\Delta\le H/2048 .
\end{align*}
\end{theorem}

\begin{proof}
We first take $A=A_0$. The row player chooses between continuing and exiting
until its first exit; it remembers the exit stage and takes only forced
actions afterwards. The column player follows a single forced path. The row
loss is zero at every stage, except for a loss $\Delta$ at stage $H$ after an
exit. Let $s_t$ be the probability of continuing to the end under $q_t$,
given the past, and let $Y_t$ indicate that the player reaches the end
without exiting in episode $t$. The best plan always continues and has zero
loss, and the expected loss of $q_t$ is $\Delta(1-s_t)$. By linearity,
\begin{equation}\label{eq:comb-gap}
 \Gap(\bar q_X,\bar q_Y)=\Delta\Bigl(1-\frac1T\sum_{t=1}^Ts_t\Bigr).
\end{equation}

\emph{Cost of the reference.}
At the uniform plan all divergence terms vanish, and
$F_t^{\mathrm A}(q^0)=\langle q^0,G_t\rangle$ is nondecreasing in $t$. Given
the past, an action $e$ of stage $H$ with loss $\Delta$ is sampled with
probability $q_t(e)$, and its expected contribution to the increment is
\[
 q^0(e)\,\Delta\,\frac{q_t(e)}{q_t(e)+\gamma/(1+n_t(e))}\le q^0(e)\,\Delta .
\]
The masses of the reference at stage $H$ sum to one in this deterministic
tree. Hence $\E F_{T+1}^{\mathrm A}(q^0)\le T\Delta$, and by Markov's inequality
and optimality of $q_t$, with probability at least $\frac78$,
\begin{equation}\label{eq:comb-ref}
 F_t^{\mathrm A}(q_t)\le F_t^{\mathrm A}(q^0)\le8T\Delta\qquad(1\le t\le T).
\end{equation}

\emph{Cost of continuing.}
Let $x_h$ be the information set at stage $h$ at which the player can still
continue or exit, $p_{t,h}$ the conditional probability of continuing there,
and $b_t=\min_{h\in[H]}1/\eta_t(x_h)$ the smallest inverse learning rate along this
path. Write $P_t$ and $P^0$ for the laws of the first exit stage under $q_t$
and $q^0$, with value $H+1$ for no exit. The chain rule for relative entropy
gives
\[
 D_{\mathrm{KL}}(P_t\|P^0)=\sum_{h=1}^H\Bigl(\prod_{j=1}^{h-1}p_{t,j}\Bigr)\,\mathrm{kl}\bigl(p_{t,h},\tfrac12\bigr),
\]
with $\mathrm{kl}$ the binary relative entropy of
Appendix~\ref{app:profile}. The product is the probability of reaching $x_h$,
that is, its incoming mass. All estimated losses are nonnegative, so
$F_t^{\mathrm A}(q_t)$ is at least $b_t$ times this sum. The event of no exit
has probability $s_t$ under $P_t$ and $2^{-H}$ under $P^0$; keeping only its
indicator gives a lower bound on the relative entropy. The binary entropy is
at most $\ln2$, so whenever $s_t\ge\frac12$,
\begin{equation}\label{eq:comb-kl}
 F_t^{\mathrm A}(q_t)\ge b_t\,\mathrm{kl}\bigl(s_t,2^{-H}\bigr)\ge b_t\,(s_tH-1)\ln2>\frac{b_tH}8 ,
\end{equation}
where the last inequality uses $s_tH-1\ge\frac H2-1$, $\ln2>\frac23$ and $H\ge4$:
$\frac23(\frac H2-1)\ge\frac H8$ for $H\ge\frac{16}5$. Since $b_t\ge1/\eta$, under
$T\eta\Delta\le H/64$ the lower bound in~\eqref{eq:comb-kl} exceeds the upper
bound in~\eqref{eq:comb-ref}. On the event of~\eqref{eq:comb-ref} every
$s_t$ is therefore below $\frac12$, and the first claim follows
from~\eqref{eq:comb-gap}.

\emph{Growth of the inverse rates.}
Suppose $k\le T/8$ and $\eta\Delta\le H/2048$. A high average continuation
probability would force many complete traversals in the first half of
training, and each traversal increases the reach estimate at every decision.
Put $m=\lfloor T/2\rfloor$. Since $Y_u$ is binary with conditional mean $s_u$,
the Azuma--Hoeffding inequality gives $\sum_{u=1}^{m}(Y_u-s_u)\ge-T/16$ except
with probability at most $\exp(-2(T/16)^2/m)\le\exp(-T/64)$. Suppose this
holds and $\sum_{u=1}^Ts_u>\frac78T$. Then
\[
 \sum_{u=1}^{m}Y_u>\tfrac78T-(T-m)-\tfrac1{16}T\ge\tfrac5{16}T-\tfrac12\ge\tfrac14T ,
\]
where $T\ge8$ follows from the condition on $k$. Moreover some $t>m$ has
$s_t\ge\frac12$, since otherwise the sum would be at most
$m+(T-m)/2\le\frac34T$.

Before this episode $t$, each continuation action has been sampled at least
$T/4$ times. The realization mass is at most one, so each visit increases its
reach estimate $n$ by at least $(1+n)/(1+n+\gamma)$. While $1+n<\gamma$, a
visit multiplies $1+n$ by at least $1+1/(2g)$; since
$\ln(1+1/(2g))\ge1/(4g)$, at most $k$ visits suffice to reach
$1+n\ge\gamma$. Each later visit adds at least $\frac12$. The reach estimate
of each continuation action is therefore at least $(T/4-k)/2\ge T/16$.
Averaging over the two actions at $x_h$ gives $\bar n_t(x_h)\ge T/32$, so
$b_t\ge T/(32\eta)$, and~\eqref{eq:comb-kl} implies
\[
 F_t^{\mathrm A}(q_t)>\frac{HT}{256\,\eta}\ge8T\Delta ,
\]
contradicting~\eqref{eq:comb-ref}. Hence the mean of the $s_t$ is at most
$\frac78$ on the intersection of the two events, and~\eqref{eq:comb-gap} with
a union bound gives the second claim.

\emph{Larger trees.}
For $A>A_0$, replace the forced action of stage $H$ that follows an exit at
stage one by $1+A-A_0$ actions, all with loss $\Delta$. The row player now
has exactly $A$ actions. Only the choices at $x_1,\dots,x_H$ determine the
exit stage, the additional divergence terms are nonnegative, and the masses
of the reference at stage $H$ still sum to one. Every step above remains
valid.
\end{proof}

With the prescribed parameters $(\eta_0,\gamma_0)$ and
$\Delta=\min\{1,H/(2048\,\eta_0)\}$, the second bound gives, with probability at
least $\frac78-\exp(-T/64)$ when $k\le T/8$,
\[
 \Gap(\bar q_X,\bar q_Y)\ge\frac18\min\Bigl\{1,\frac H{4096}\sqrt{\frac{vA}{\iota T}}\Bigr\}.
\]
When the second term is at most one, this is within a factor $O(\iota)$ of the
upper bound $6H\sqrt{\iota vA/T}$ on the average regret proved by
\citet[Thm.~5.1]{fiegel23}. The analysis of Adaptive FTRL with a uniform
reference is thus tight on this family, up to logarithmic factors.

\subsection{Proof of Theorem~\ref{thm:comb}}

Fix $\delta_0\in(0,1)$ and $M,N>0$. For each $H$, $A\ge A_0$ and
$0<\varepsilon\le\frac1{16}$ we use the same game with $\Delta=16\varepsilon$
for all budgets, and verify the conditions of
Theorem~\ref{thm:published-comb} for every integer
$1\le T\le c_0H^2A/\varepsilon^2$ and all $0<\eta\le M\eta_0$,
$0<\gamma\le N\gamma_0$. The constant $c_0>0$ is chosen below. Note that
$\gamma_0^2=H\eta_0^2/2$.

\emph{Case $T<H$.} We have
\[
 \eta^2\le M^2\eta_0^2\le\frac{4M^2H\ln(3AH/\delta_0)}{A}=O_{\delta_0,M}\Bigl(\frac{\ln H}H\Bigr),
\]
uniformly in $A\ge A_0$, because $\ln(3AH/\delta_0)/A$ decreases in $A$ on
this range and $A_0\ge H^2/2$. Since $\Delta\le1$, we get
$T\eta\Delta\le H/64$ for all sufficiently large $H$, and the first bound of
Theorem~\ref{thm:published-comb} gives a gap of at least
$\Delta/2=8\varepsilon$ with probability at least $\frac78$.

\emph{Case $T\ge H$.} Write
$\iota=\ln(3/\delta_0)+3\ln T+\ln(A/T^2)$. Using $\ln(A/T^2)\le A/T^2$ and
$v=1+\log_2(1+T)$, there is a constant $C_0$ depending only on $\delta_0$
with
\[
 \eta_0^2=\frac{4\iota T}{vA}\le C_0\Bigl(\frac TA+\frac1T\Bigr),\qquad
 \gamma^2\le N^2\frac H2\eta_0^2\le\frac{3C_0N^2T}{2H},
\]
where the last step uses $A\ge H^2/2$ and $T\ge H$. Hence
$k\le1+4g^2\le5+6C_0N^2T/H\le T/8$ for all sufficiently large $H$. If
$T\le c_0H^2A/\varepsilon^2$, then
\[
 (\eta\Delta)^2\le C_0M^2\Bigl(\frac{256\,\varepsilon^2T}{A}+\frac{\Delta^2}T\Bigr)
 \le C_0M^2\Bigl(256\,c_0H^2+\frac1H\Bigr)\le\Bigl(\frac H{2048}\Bigr)^2 ,
\]
where for the last inequality we choose
$c_0\le(512\cdot2048^2\,C_0M^2)^{-1}$ and then take $H$ sufficiently large.
The second bound of Theorem~\ref{thm:published-comb} gives a gap of at least
$\Delta/8=2\varepsilon$ with probability at least
$\frac78-\exp(-T/64)\ge\frac34$ once $H\ge64\ln8$. All lower bounds on $H$
depend only on $\delta_0$, $M$ and $N$. \hfill$\square$

\subsection{Two Complements}

\paragraph{A pathwise bound on the continuation probability.}\label{app:continuation}
The next bound uses only the quantities of a single run. Fix an episode $t$, write
$\beta_{t,h}=1/\eta_t(x_h)$, $B_t=\max_{h\in[H]}\beta_{t,h}$ and
$R_t^\star=(\ln2)\sum_{h=1}^{H}\beta_{t,h}$. Since all losses on the continuation
path vanish, $R_t^\star$ is the objective value of always continuing. With
$[z]_+=\max\{z,0\}$,
\begin{equation}\label{eq:continuation}
 s_t\le\exp\Bigl(-\frac{[R_t^\star-F_t^{\mathrm A}(q^0)]_+}{B_t}\Bigr).
\end{equation}
To prove this, minimize the objective backwards from the last decision. Let
$U_h$ be the minimum cost from $x_h$ on per unit of incoming mass, with
$U_{H+1}=0$, and let $E_h$ be the estimated loss of exiting at $x_h$ plus the
minimum cost of the exit subtree per unit of mass. Both the estimated losses
and the reach-weighted divergences of a subtree scale linearly with its
incoming mass. Writing $p$ for the probability of continuing and
$\beta=\beta_{t,h}$,
\[
 U_h=\min_{p\in[0,1]}\bigl\{(1-p)E_h+pU_{h+1}+\beta\,\mathrm{kl}(p,\tfrac12)\bigr\}
 =-\beta\ln\frac{\exp(-E_h/\beta)+\exp(-U_{h+1}/\beta)}2 ,
\]
with the unique minimizer
$p_{t,h}=\exp(-U_{h+1}/\beta)/(\exp(-E_h/\beta)+\exp(-U_{h+1}/\beta))$, so that
$U_h=U_{h+1}+\beta\ln(2p_{t,h})$. Summing over the stages and substituting
$U_1=F_t^{\mathrm A}(q_t)$ and $s_t=\prod_{h=1}^{H}p_{t,h}$,
\[
 [R_t^\star-F_t^{\mathrm A}(q^0)]_+\le R_t^\star-F_t^{\mathrm A}(q_t)
 =\sum_{h=1}^{H}\beta_{t,h}\ln\frac1{p_{t,h}}\le B_t\ln\frac1{s_t},
\]
where the first inequality compares the minimizer with both $q^0$ and the
plan that always continues. Exponentiating gives~\eqref{eq:continuation} on
every training history and for all positive base parameters.

\paragraph{A single choice at the last stage.}
Even with two actions at stage $H$ and no other choice, the local learning
rate of Adaptive FTRL decreases so quickly that the worse action keeps a
substantial probability.

\begin{lemma}[A single binary decision]\label{lem:published-binary}
Suppose the column player has one action at every stage, and the row player
has one action at each of the first $H-1$ stages and two actions at stage
$H$ with losses zero and $\Delta\in(0,1]$. For all $\eta,\gamma>0$ the average
plans of uniform-reference Adaptive FTRL satisfy, on every training history,
\[
 \Gap(\bar q_X,\bar q_Y)\ge\frac\Delta{1+\exp(2\eta\Delta)} .
\]
\end{lemma}
\begin{proof}
At the start of episode $t$ let $m_0=n_t(e_0)$ and $m_1=n_t(e_1)$ be the
reach estimates of the actions with losses zero and $\Delta$; their
cumulative estimated losses are $0$ and $\Delta m_1$. Only the last
information set can contribute a nonzero divergence. Its parent has mass one
and its inverse learning rate is $\beta=(1+(m_0+m_1)/2)/\eta$. Minimizing the
objective over the probability $p$ of the action with loss $\Delta$ gives
\[
 p=\frac1{1+\exp(\Delta m_1/\beta)}\ge\frac1{1+\exp(2\eta\Delta)} ,
\]
since $m_1\le2(1+(m_0+m_1)/2)$. The gap of the average plans equals $\Delta$
times the mean of these probabilities over the episodes.
\end{proof}

In this game the total budgets are $H+1$ and $H$, so $K(H+1)+K(H)=1$ in
Theorem~\ref{thm:cap-complexity}, and the minimax rate is
$\widetilde\Theta(1/\varepsilon^2)$. Taking $\Delta=\min\{1,1/(2\eta)\}$ in
Lemma~\ref{lem:published-binary} gives a gap of at least
$\min\{1,1/(2\eta)\}/(1+\exp(1))$ on every history. For $T=H^2$ and fixed
confidence the prescribed rate $\eta_0$ is of order $\sqrt H$, so the gap is
$\Omega(H^{-1/2})$, whereas the minimax gap for these budgets is
$\widetilde\Theta(H^{-1})$.

% ---------------------------------------------------------------------------
\section{Unknown Budgets: Stopping Rules and the Gap Before Training}\label{app:stop}
% ---------------------------------------------------------------------------

Algorithm~\ref{alg:player} takes the budget $T$ as an input, and the budget
that suffices for a target accuracy depends on the size of the tree, which
the players do not know. This appendix shows how the players can decide when
to stop, what it costs to require that they stop together without
communicating, and how accurate they can be without any training.

\subsection{A Stopping Rule with One Public Bit per Player per Epoch}

A player who does not know the size of its tree can still evaluate the
right-hand side of~\eqref{eq:reg} from its own observations. For a run of $T$
episodes with failure probability $\alpha\in(0,1)$, let
$I_\alpha=\ln(4HT\log_2(8+28T)/\alpha)$ and
\[
 \mathcal B_i(T,\alpha)=\frac{22\,I_\alpha}{\sqrt T}\sum_{h=1}^H\sqrt{V_{i,h}}+\frac{25\,I_\alpha^2}{T}\sum_{h=1}^HV_{i,h},
\]
where $V_{i,h}$ counts the distinct actions sampled by player $i$ at stage
$h$ in this run. By Theorem~\ref{thm:regret}, with probability at least
$1-\alpha$ both players satisfy $\Reg_i(T)/T\le\mathcal B_i(T,\alpha)$.
By~\eqref{eq:online-to-batch} it suffices that each of the two bounds is at
most $\varepsilon/2$. The difficulty is that neither player sees the other's
bound.

\begin{proposition}[Stopping with one public bit per player and epoch]\label{prop:readiness}
Suppose both players know $H$, $\varepsilon>0$ and $\delta\in(0,1)$. Divide
training into epochs $j=0,1,\dots$. In epoch $j$ both players restart
Algorithm~\ref{alg:player} with budget $T_j=2^j$ and failure probability
$\delta_j=\delta/2^{j+1}$. At the end of the epoch each player announces one
bit indicating whether $\mathcal B_i(T_j,\delta_j)\le\varepsilon/2$ for its counts of
this epoch. The players stop at the first epoch in which both bits are
positive and return their average plans of that epoch. The following guarantees hold.
\begin{enumerate}[leftmargin=*,itemsep=1pt,topsep=2pt]
\item With probability at least $1-\delta$ the gap of the returned plans is
at most $\varepsilon$.
\item Let $j_*$ be the first epoch in which both tests pass with the numbers
$A_{i,h}$ of reachable actions in place of the sampled counts. The players
stop after at most $2^{j_*+1}-1$ episodes.
\end{enumerate}
\end{proposition}
\begin{proof}
Generate independent randomness for all epochs in advance. By
Theorem~\ref{thm:regret} the two regret bounds of epoch $j$ fail with
probability at most $\delta_j$, and $\sum_{j=0}^{\infty}\delta_j=\delta$. With
probability at least $1-\delta$ all epochs satisfy their bounds, including the
epoch selected by the tests, in which the two bounds add up to at most
$\varepsilon$. For the second claim, the counts never exceed the numbers of
reachable actions and $\mathcal B_i$ is nondecreasing in the counts. Because
the tree is finite and $\mathcal B_i(2^j,\delta/2^{j+1})\to0$ as $j\to\infty$
for fixed counts, $j_*$ is finite, both tests pass in epoch $j_*$ at the
latest, and the epochs up to $j_*$ contain $\sum_{j=0}^{j_*}2^j=2^{j_*+1}-1$
episodes.
\end{proof}

For $0<\varepsilon\le H$, both tests pass once
$T_j\ge8000\,I_{\delta_j}^2HC/\varepsilon^2$. Indeed,
$\sum_{h=1}^{H}\sqrt{V_{i,h}}\le\sqrt{HC}$ and $\sum_{h=1}^{H}V_{i,h}\le C$,
so the first term of $\mathcal B_i$ is then at most $22\varepsilon/\sqrt{8000}<\varepsilon/4$,
because $88^2=7744<8000$, and the second at most $25\varepsilon^2/(8000H)\le\varepsilon/320$.
At budget $T_j$ we have $I_{\delta_j}=I_\delta+\ln(2T_j)$.
The confidence split thus changes the logarithm by at most a constant
factor, and the total budget is less than twice the last epoch's budget.

\subsection{The Cost of Stopping Together without Messages}

If each player uses its own stopping time and the two times must agree, the
player who sees less limits how early both can stop. This happens even with
a single stage and a publicly observed reward.

\begin{proposition}[Common stopping time without communication]\label{prop:clock}
Let $H=1$ and fix an integer $M\ge4$. The row player privately observes its
menu of $n$ actions, called arms, with $1\le n\le M$. The column player
always sees the same singleton menu. Both players observe the realized
reward, and the row player alone observes the sampled arm. The players may
share a random seed. Suppose their stopping times depend on their own records
and agree almost surely on every game; denote the common value by $\tau$. For
$0<\varepsilon\le\frac1{16}$ and $0<\delta\le\frac18$, assume that on each
game the probability of stopping and returning a gap above $\varepsilon$ is
at most $\delta$. Let $\E_{1\times1}$ denote expectation in the game where both
players have one action and the rewards are independent fair coin flips.
Then
\[
 \E_{1\times1}\,\tau\ \ge\ \frac{M\ln(1/\delta)}{128\,\varepsilon^2}.
\]
\end{proposition}
\begin{proof}
Consider the game with $M$ row arms, each giving an independent fair
Bernoulli reward, and let $\Pr_0$, $\E_0$ refer to it. The column player's
menu and sequence of rewards have the same joint law with its random
choices, including the shared seed, as in the one-arm game, so its stopping
time has the same distribution in the two games. Since the players stop
together, $\E_{1\times1}\tau=\E_0\tau$, which we may assume finite.

For $j=1,\dots,M$ let $\Pr_j$ be the law when arm $j$ has mean
$\frac12+4\varepsilon$ and the other arms remain fair. If the recommended row
distribution gives mass $\pi_j$ to arm $j$, its gap in this game is
$4\varepsilon(1-\pi_j)$. Let $B_j=\{\tau<\infty,\ \pi_j<\frac34\}$. Then
$\Pr_j(B_j)\le\delta$, while under $\Pr_0$ the rule stops almost surely and
at most one arm has recommended probability at least $\frac34$, so
$\sum_{j=1}^{M}\Pr_0(B_j)\ge M-1$. Let $N_j$ count the pulls of arm $j$ up to the
stopping time and let $D_0=-\frac12\ln(1-64\varepsilon^2)$ be the relative
entropy from a fair coin to a coin of mean $\frac12+4\varepsilon$. We claim
\[
 D_0\,\E_0N_j\ \ge\ \Pr\nolimits_0(B_j)\ln\frac1\delta-\ln2 .
\]
Truncate the stopping time at a fixed integer $m$ and let $N_j(m)$ be the
number of pulls of arm $j$ up to $\min\{\tau,m\}$. The chain rule for relative
entropy applied to the two laws up to that time gives $D_0\,\E_0N_j(m)$,
because only pulls of arm $j$ change the conditional reward law. Keeping only
the indicator of $B_j\cap\{\tau\le m\}$ cannot increase the relative entropy,
and if this event has probabilities $p$ and $q\le\delta$ under $\Pr_0$ and
$\Pr_j$, its binary relative entropy is at least $p\ln(1/\delta)-\ln2$.
Letting $m\to\infty$ gives the claim by monotone convergence
\citep[Lemma~1]{kaufmann16}. Summing over $j$ and using $\sum_{j=1}^{M}N_j=\tau$,
\[
 D_0\,\E_0\tau\ \ge\ (M-1)\ln\frac1\delta-M\ln2\ \ge\ \frac{5M}{12}\ln\frac1\delta ,
\]
where the second inequality uses $\ln2\le\frac13\ln\frac1\delta$ for $\delta\le\frac18$
and $(M-1)-\frac M3\ge\frac{5M}{12}$ for $M\ge4$. Finally
$64\varepsilon^2\le\frac14$ gives $D_0\le\frac23\cdot64\varepsilon^2=128\varepsilon^2/3$.
\end{proof}

No training is needed in the one-arm game. Yet without communication
the \emph{expected} stopping time there grows at least linearly in $M$.
With one public bit from each player per epoch, the time bound in
Proposition~\ref{prop:readiness} for this game is independent of $M$.

\paragraph{A rarely observed menu.}
Even a learner with both players' observations may need many episodes to
detect a rare choice. Consider a game with singleton menus and zero rewards
at all $H$ stages, and let $\tau$ be the learner's stopping time and $\E_0$
the expectation in this game. We can assume $\E_0\tau<\infty$, since
otherwise the lower bound is immediate. In each of two alternative games the row
player sees a binary menu at the first stage with probability $p\in(0,1)$,
independently across episodes. One action yields reward one at each of the
$H$ stages and the other yields zero; the two alternatives interchange the
actions. When the binary menu does not appear, the observations are those of
the singleton game. If the recommendation gives the first action probability
$r$ at the binary menu, the two gaps are $Hp(1-r)$ and $Hpr$, with sum $Hp$.
Fix the learner's seed and use the same menu draws in both alternatives.
With probability $(1-p)^\tau$ the binary menu never appears before the
learner stops, and it then makes the same recommendation in both games; for
$Hp>2\varepsilon$ its gap exceeds $\varepsilon$ in at least one of them. If
the probability of stopping with a gap above $\varepsilon$ is at most
$\delta$ in each alternative, Jensen's inequality gives
$2\delta\ge\E_0[(1-p)^\tau]\ge(1-p)^{\E_0\tau}$. For $0<\varepsilon\le H/6$
take $p=3\varepsilon/H\le\frac12$; since $-\ln(1-p)\le2p$,
\[
 \E_0\,\tau\ \ge\ \frac H{6\,\varepsilon}\ln\frac1{2\delta},\qquad0<\delta<\tfrac12 .
\]

\subsection{The Nash Gap Before Training}\label{app:zero}

Suppose the players must recommend strategies before observing any episode.
A recommendation may specify how to act when a menu is revealed during play;
for example, each player can choose uniformly on the current menu, which is
what Algorithm~\ref{alg:player} does at a new information set. We determine
the worst-case gap of this rule and show that no recommendation has a smaller
worst-case expected gap.

Let $E_X,E_Y$ be nonnegative integers. The row and column players have at
most $H+E_X$ and $H+E_Y$ reachable actions. To see how extra actions use the
budget, fix a path and write $1+k_j$ for one player's menu size at stage $j$.
For $k=(k_1,\dots,k_H)\in\mathbb Z_{\ge0}^H$ define
\[
 B(k)=\sum_{j=1}^H(H-j+1)\,k_j,\qquad p_k(h)=\prod_{j=1}^h(1+k_j)^{-1}.
\]
Each of the $k_j$ alternatives to the prescribed action needs a distinct
continuation at every remaining stage, including $j$, so $B(k)$ is the
minimum number of extra actions that allows these menu sizes. The product
$p_k(h)$ is the mass of the prescribed actions through stage $h$ under
uniform play.

\begin{theorem}[Expected gap before the first episode]\label{thm:zeroradius}
Among learners that recommend strategies before observing any trajectory,
the minimax expected Nash gap over games with at most $H+E_X$ and $H+E_Y$
actions is
\begin{equation}\label{eq:zeroradius}
 R_H(E_X,E_Y)=\max_{k,\ell\in\mathbb Z_{\ge0}^H:\ B(k)\le E_X,\ B(\ell)\le E_Y}\ \sum_{h=1}^H\bigl(1-\min\{p_k(h),p_\ell(h)\}\bigr),
\end{equation}
where the expectation is over the learner's choice of a pair of strategies.
Uniform play at every menu guarantees a gap of at most $R_H(E_X,E_Y)$ in
every game.
\end{theorem}
\begin{proof}
\emph{Upper bound.}
Let $u_X,u_Y$ be the uniform plans. Fix pure plans $q_X,q_Y$ and the outcomes
of chance at every history. They determine a path with menu sizes
$1+k_j$ and $1+\ell_j$. There are $\sum_{j=1}^{h}k_j$ ways for the row player
to depart from this path for the first time by stage $h$, and each departure
extends to a legal prefix of length $h$. Perfect recall distinguishes the
last actions of these prefixes from one another and from the action of the
path at stage $h$. Summing the resulting lower bound $1+\sum_{j=1}^{h}k_j$ on
the number of actions over $h$ gives $H+B(k)\le H+E_X$, and similarly
$B(\ell)\le E_Y$.

Let $r_h$ be the row reward at stage $h$ on the fixed path. Under
$(q_X,u_Y)$ the players follow the path through $h$ with probability
$p_\ell(h)$, and off the path the reward is at most one. Under $(u_X,q_Y)$
the probability is $p_k(h)$, and off the path the reward is at least zero.
The difference of the expected stage rewards is therefore at most
\[
 \bigl[1-p_\ell(h)(1-r_h)\bigr]-p_k(h)\,r_h\le1-\min\{p_k(h),p_\ell(h)\},
\]
because $(1-r_h)p_\ell(h)+r_hp_k(h)$ is a convex combination. Summing over
$h$ and averaging over chance gives
$J(q_X,u_Y)-J(u_X,q_Y)\le R_H(E_X,E_Y)$. Both players have pure best
responses in a finite game, so this bounds the gap of $(u_X,u_Y)$.

\emph{Lower bound.}
Choose $k,\ell$ attaining the maximum in~\eqref{eq:zeroradius}. We construct
a distribution over games from two hidden sequences of actions. At stage $j$
the hidden row action is uniform on $\{1,\dots,1+k_j\}$ and the hidden column
action is uniform on $\{1,\dots,1+\ell_j\}$, all draws being independent. Each
pair of sequences defines a game. As long as a player's previous actions
agree with its hidden sequence, it receives the full menu at the next stage;
after the first deviation all its later moves are forced. At stage $h$ the
row player has one prefix that agrees throughout and one for each possible
first deviation, hence $1+\sum_{j=1}^{h}k_j$ actions, and the game uses
exactly $H+B(k)$ and $H+B(\ell)$ actions.

At stages with $p_k(h)\le p_\ell(h)$ the reward is one if the row player has
followed its hidden sequence through $h$ and zero otherwise. At the other
stages it is one if the column player has deviated by stage $h$ and zero
otherwise. In each such game either player can best respond to any opponent
by following its own hidden sequence. Fix a recommendation and average over
the hidden sequences. Given agreement up to the previous stage, the next
hidden action is uniform and independent of the player's history, so the
probabilities of agreement through $h$ are $p_k(h)$ and $p_\ell(h)$. At a
stage whose reward depends on the row sequence, a row best response improves
the expected reward from $p_k(h)$ to one; at the others a column best
response reduces the expected row reward from $1-p_\ell(h)$ to zero. The sum
of these gains over the stages equals~\eqref{eq:zeroradius}. Averaging also
over the learner's choice of recommendation shows that some game has an
expected gap of at least $R_H(E_X,E_Y)$.
\end{proof}

\paragraph{Example.}
Take $H=3$ and $E_X=E_Y=3$. The row budget requires
$3k_1+2k_2+k_3\le3$, so the products of menu sizes through stages $1,2,3$
are at most $2,2,4$, and likewise for the column player. With $k=(1,0,0)$ and
$\ell=(0,1,1)$ the three values of $\min\{p_k(h),p_\ell(h)\}$ are
$\frac12,\frac12,\frac14$, each the smallest possible, so
$R_3(3,3)=\frac74$.

\paragraph{When training is necessary.}
Every Nash gap lies in $[0,H]$. If a learner recommends strategies before
training and guarantees a gap of at most $\varepsilon\in[0,H]$ with
probability at least $1-\delta$ on every game, taking expectations gives
$R_H(E_X,E_Y)\le\varepsilon+(H-\varepsilon)\delta$. Whenever this inequality
fails, at least one training episode is necessary.

% ---------------------------------------------------------------------------
\section{A Newton Method on the Recorded Tree}\label{app:solver}
% ---------------------------------------------------------------------------

We compute the plan for each episode by an active-set Newton iteration.
The two passes over the recorded tree take linear time when menu sizes
are bounded. The implementation in \texttt{experiments/src/solver.hpp}
also serves as our solver for Balanced FTRL.

\subsection{The Subproblem and Its Structure}

By~\eqref{eq:subproblem}, the plan $q_t$ minimizes
\[
 F(q)=\sum_{e\in\mathcal E}\Bigl(\alpha(e)\,q(e)+\lambda(e)\,\bigl(q(e)+c\bigr)\ln\bigl(q(e)+c\bigr)\Bigr)
\]
over the realization plans of the recorded tree. In this appendix $\mathcal X$
and $\mathcal E$ denote the recorded information sets and actions of the player,
$\lambda(e)\ge0$, and
$\lambda(e)=0$ for actions that carry no statistics. For a terminal payoff
only the actions that can end a play have $\lambda(e)>0$; for pooled labels
the coefficients of all labels with the same last strategic action $s$ are
added to those of $s$. A label with constant mass one contributes only a
constant. The code stores $a_e=\alpha(e)+\lambda(e)$ and uses
$a_eq(e)+\lambda(e)(q(e)+c)(\ln(q(e)+c)-1)$, which differs from the
corresponding term of $F$ by $-c\lambda(e)$.

Write the constraints~\eqref{eq:flow} as $Mq=b$, $q\ge0$, with one row per
recorded information set: the row of $x$ has $+1$ at the actions of $x$ and
$-1$ at $\operatorname{par}(x)$, and $b_x=1$ if $x$ has no predecessor and
$b_x=0$ otherwise. The gradient and the Hessian of $F$ are
\[
 \nabla F(q)_e=\alpha(e)+\lambda(e)\bigl(1+\ln(q(e)+c)\bigr),\qquad
 \nabla^2F(q)=\operatorname{diag}\Bigl(\frac{\lambda(e)}{q(e)+c}\Bigr).
\]
Ignoring the sign constraints for a moment, the Newton step $d$ solves the
KKT system
\[
 \begin{pmatrix}\nabla^2F(q)&M^{\top}\\ M&0\end{pmatrix}\begin{pmatrix}d\\ \nu\end{pmatrix}
 =\begin{pmatrix}-\nabla F(q)\\0\end{pmatrix}.
\]
Two information sets can have the same parent action. Their rows then
overlap in its column, so even with an invertible diagonal block the
Schur complement on the rows need not be a tree. We keep the action
variables in the tree and eliminate subtrees in postorder
\citep{boyd04,davis06}. Each subtree passes two numbers to its parent
action. This also lets us handle zero curvature without inverting the
Hessian.

\subsection{One Newton Step}

For an information set $x$ and a change $D$ of its incoming mass, let
$\Psi_x(D)$ be the smallest value of the quadratic model of $F$ over the
subtree of $x$, subject to the flow equalities. First suppose the
effective curvatures below are positive. Then
$\Psi_x(D)=\Psi_x(0)+\nu_xD+\frac12\kappa_xD^2$. The constant accounts
for redistribution within the subtree at fixed incoming mass. For each
action $e=(x,a)$, its own marginal cost and curvature add to those of
all its child subtrees, giving
\[
 \mu_e=\nabla F(q)_e+\sum_{y\in\mathcal X:\,\operatorname{par}(y)=e}\nu_y,\qquad
 \chi_e=\frac{\lambda(e)}{q(e)+c}+\sum_{y\in\mathcal X:\,\operatorname{par}(y)=e}\kappa_y .
\]
Write $\mu_a,\chi_a,d_a$ for the values at $e=(x,a)$. Minimizing
$\sum_{a\in\mathcal A(x)}(\mu_ad_a+\frac12\chi_ad_a^2)$ subject to
$\sum_{a\in\mathcal A(x)}d_a=D$ gives
\begin{equation}\label{eq:schur}
 \nu_x=\frac{\sum_{a\in\mathcal A(x)}\mu_a/\chi_a}{\sum_{a\in\mathcal A(x)}1/\chi_a},\qquad
 \kappa_x=\frac1{\sum_{a\in\mathcal A(x)}1/\chi_a},\qquad
 d_a=\frac{\nu_x+\kappa_xD-\mu_a}{\chi_a}.
\end{equation}
Indeed, the marginal costs $\mu_a+\chi_ad_a$ agree at the minimum.
Summing the resulting steps gives the common value $\nu_x+\kappa_xD$,
whose negative is the multiplier in the displayed KKT system. Integrating
this affine marginal cost gives the expression for $\Psi_x(D)$.
A leaf-to-root pass computes the coefficients, and a root-to-leaf pass
assigns the steps, starting with $D=0$ at each root.

With bounds on the steps, the active set can change with $D$. The backward
pass in Algorithm~\ref{alg:newton} uses the local model at $D=0$. The
forward pass solves each menu again at the assigned $D$. Together they give
a candidate direction. They solve the equality-constrained system exactly
when all effective curvatures are positive and no bound intervenes.

\begin{algorithm}[ht]
\caption{A candidate direction and its current optimality certificate}\label{alg:newton}
\begin{algorithmic}[1]
\REQUIRE plan $q$, coefficients $\alpha,\lambda$, shift $c$
\FOR{information sets $x$ from the leaves to the roots}
\FOR{$a\in\mathcal A(x)$, with $e=(x,a)$}
\STATE $\mu_e\leftarrow\nabla F(q)_e+\sum_{y\in\mathcal X:\,\operatorname{par}(y)=e}\nu_y$;\quad
 $\chi_e\leftarrow\lambda(e)/(q(e)+c)+\sum_{y\in\mathcal X:\,\operatorname{par}(y)=e}\kappa_y$
\STATE $\omega_e\leftarrow\nabla F(q)_e+\sum_{y\in\mathcal X:\,\operatorname{par}(y)=e}\omega_y$ \hfill(value of the cheapest pure continuation)
\ENDFOR
\STATE $(\nu_x,\kappa_x)\leftarrow$ local price and curvature at $D=0$,\quad $\omega_x\leftarrow\min_{a\in\mathcal A(x)}\omega_{(x,a)}$
\ENDFOR
\STATE $\rho\leftarrow\langle\nabla F(q),q\rangle-\sum_{x\in\mathcal X:\,x\text{ is a root}}\omega_x$
\FOR{information sets $x$ from the roots to the leaves}
\STATE $D\leftarrow d(\operatorname{par}(x))$, or $0$ if $x$ has no predecessor
\STATE $(d_a)_{a\in\mathcal A(x)}\leftarrow$ water filling at $x$ with total change $D$
\ENDFOR
\STATE \textbf{return} direction $d$ and certificate $\rho$
\end{algorithmic}
\end{algorithm}

\paragraph{Water-filling inside an information set.}
For fixed subtree models, the local problem is
\[
 \min_{d\in\mathbb R^{\mathcal A(x)}}\ \sum_{a\in\mathcal A(x)}\Bigl(\mu_ad_a+\tfrac12\chi_ad_a^2\Bigr)
 \quad\text{subject to}\quad \sum_{a\in\mathcal A(x)}d_a=D,\qquad d_a\ge-\underline d_a\ \ (a\in\mathcal A(x)) .
\]
For $\chi_a>0$ we take
$\underline d_a=\min\{q(e),(1-\exp(-1))(q(e)+c)\}$.
This keeps $q(e)+d_a\ge0$ and $q(e)+d_a+c\ge\exp(-1)(q(e)+c)$.
For $\chi_a=0$ we take $\underline d_a=q(e)$. Zero effective curvature
can occur, for example, at an unplayed action with no recorded descendants.

Suppose $D\ge-\sum_{a\in\mathcal A(x)}\underline d_a$, so the local problem is feasible.
Start the flat actions at their lower bounds. For the positive curvatures,
compute the common marginal cost from~\eqref{eq:schur}, subtracting the
steps already fixed from $D$. Fix each violating step at its lower bound
and repeat. Fixing a step increases the mass assigned to it, so the price
on the remaining actions can only fall. No clipped action has to reenter.
At most $|\mathcal A(x)|$ scans of the candidate set are needed.

If there are flat actions, the price cannot exceed the smallest of
their marginal costs. At this cap, use
$d_a=\max\{-\underline d_a,(\nu-\mu_a)/\chi_a\}$ for $\chi_a>0$, where
$\nu$ is the capped price. Divide the remaining \emph{new} mass equally
among the cheapest flat actions. This rule also covers an entirely flat
menu. In either case the free actions have the same marginal cost, and
every action at its bound has marginal cost at least as large. These
conditions prove optimality for the local problem. The implementation
treats costs within $10^{-12}(1+|\nu|)$ of the cap as tied. In exact
arithmetic, sharing mass this way raises the local quadratic cost by
at most this tolerance times the mass shared. Only the linear terms
change, and each unit of shared mass costs at most that much extra.

The backward pass uses the reciprocal sum in~\eqref{eq:schur} over the
remaining free actions of positive curvature, or zero curvature when
the flat actions absorb the excess. At zero incoming mass it uses the
marginal cost and curvature of a cheapest action. The relative bounds
are local safeguards. If the new incoming mass is zero, the forward pass
sets the entire menu to zero. If a requested reduction exceeds the sum
of the local bounds, a feasible reduction can require relaxing the
relative bounds. We restore the flow constraints after each trial step
as described below.

\paragraph{Globalization.}
Let $s_0$ be the initial slope in the proposed direction. If $s_0\ge0$,
or on every 25th iteration, we use the Frank--Wolfe direction toward a
pure minimizer of the linearization. Its slope is $-\rho$. We stop if
we have no descent direction. Otherwise we try the full step, accepting
it when the slope evaluated at the trial plan is at most $-s_0/2$, with
$s_0$ updated if the direction changed. On a feasible line segment the
directional derivative is nondecreasing by convexity. If the slope
test fails, the code bisects the interval $[0,1]$ 40 times, using zero
as the target slope. It takes the lower endpoint if positive and
the upper endpoint otherwise. Clipping and rescaling can move the
trial plan off the line, so we recompute the certificate at the plan
we actually use.

\paragraph{Certificate.}
The leaf-to-root pass also evaluates $\min_{v\in Q}\langle\nabla F(q),v\rangle$
by dynamic programming over pure plans. The difference
$\rho=\langle\nabla F(q),q\rangle-\min_{v\in Q}\langle\nabla F(q),v\rangle$
bounds $F(q)-\min_{v\in Q}F(v)$ by convexity, and it is exactly the quantity that
enters the regret bound for approximate minimizers
(Appendix~\ref{app:approx}). For $r$ recorded root components we target
$\rho\le10^{-7}/r$ in each component and allow at most 200 iterations
per component per solve. We sum the current component certificates
and record the largest total attained at the end of a solve. This
separates the requested tolerance from the accuracy attained.

\subsection{Cost per Episode}

\paragraph{Decomposition.}
The incoming mass of an information set without a predecessor is one,
whatever the plan. The objective and the constraints therefore separate over
the subtrees of these information sets, which we call components. In card
games a component corresponds to a private card, together with the
opponent's first move for the player who acts second. An episode changes the
coefficients of the sampled path only, so only its component is solved again,
unless the episode samples an action for the first time, in which case the
scale of its stage changes and all components are updated.

\paragraph{Warm start.}
Each solve starts from the preceding plan. Table~\ref{tab:timing}
reports the mean number of iterations per player per episode and the
time for both players together. The number of steps can change when new actions enter the
objective or the active set changes.

\paragraph{Complexity.}
If a component contains $M_{\mathrm c}$ actions, the two tree traversals
visit $O(M_{\mathrm c})$ entries. The repeated scans in the water-filling
routine take at most $O(\sum_{x\in\mathcal X_{\mathrm c}}|\mathcal A(x)|^2)$ operations per
iteration, where $\mathcal X_{\mathrm c}$ is the set of information sets of the component. This is
$O(A_{\max}M_{\mathrm c})$ for maximum menu size $A_{\max}$.
The working storage is linear in the number of recorded actions.
The simulator also allocates arrays for the full game and fills in
uniform play at unrecorded menus for sampling and evaluation.

IXOMD and Adaptive FTRL update the sampled path in $O(HA_{\max})$
operations. Balanced FTRL with Shannon entropy also admits a path
update \citep{fiegel23}. For convenience we use the solver above for
Balanced FTRL with a shift of $10^{-14}$. Its timings include this
choice, and its numerical iterates can differ from those of the
closed-form update. Whether a path update can attain the rate of
Theorem~\ref{thm:profile} remains open (Section~\ref{sec:discussion}).

\paragraph{Numerical safeguards.}
We clip negative trial masses to zero, then rescale the entries of each
menu to sum to the new incoming mass. If the sum before rescaling is zero,
we split the incoming mass uniformly. This leaves a feasible plan
unchanged in exact arithmetic. The arguments of the logarithms are at
least $c>0$. In our tests the constraint residual stays below $10^{-10}$.
The unit tests (\texttt{experiments/src/tests.cpp})
compare the solver on random instances with an independent evaluation of the
certificate and with runs from random starting points.

% ---------------------------------------------------------------------------
\section{Experimental Details and Additional Results}\label{app:experiments}
% this appendix has many tables and figures: allow more of them on a page
\setcounter{topnumber}{3}\setcounter{totalnumber}{5}%
\renewcommand{\topfraction}{0.85}\renewcommand{\textfraction}{0.08}\renewcommand{\floatpagefraction}{0.75}%
% ---------------------------------------------------------------------------

The supplement includes the simulator, job lists, raw results and analysis
scripts in \texttt{experiments/}. From its top directory, run
\texttt{python reproduce.py analyze --out ../analysis} to recover the tables
from the archived observations. To repeat the simulations, run
\texttt{python reproduce.py simulate --out ../runs}. The README gives
the software versions and commands for individual experiments.

\subsection{Games, Methods and Protocol}

\paragraph{Card games.}
\emph{Kuhn poker} \citep{kuhn50} has three cards, an ante of one chip and one
bet of one chip; each player has $6$ information sets and $12$ actions.
\emph{Leduc poker} \citep{southey05} has six cards in two suits, two betting
rounds with bets of two and four chips, at most two raises per round and a
public card before the second round; we use the rules of OpenSpiel
\citep{lanctot19}, under which each player has $468$ information sets and
$1092$ actions. In \emph{Liar's dice} each player privately rolls one die with
$s$ sides, the players alternately raise a bid on the number of dice showing
a face, the highest face being wild, until one of them challenges the last
bid; the winner receives one. With $s=4$ each player has $512$ information
sets and $1020$ actions. \citet{fiegel23} use $s=6$ ($24{,}570$ actions); our
generator reproduces this count, and we use $s=4$ so that runs of $10^6$
episodes with an exact evaluation of the gap remain affordable for all
methods. If the first player wins $u$, the normalized payoff is
$\frac12+u/R$, where $R=4$ in Kuhn poker, $26$ in Leduc poker and $2$ in
Liar's dice. The unit tests check the sizes of all three games against the
published counts, and the values of Kuhn poker and Leduc poker against
reference values (Appendix~\ref{app:verification}).

\paragraph{Synthetic games.}
The continue-or-exit game is that of Section~\ref{sec:separation} with
$\Delta=\frac12$. In the \emph{early-choice} game the learner chooses one of
two arms at the first stage, and a Bernoulli outcome with mean
$\frac12+4\varepsilon/H$ for the better arm and $\frac12$ for the other is
paid as a loss complement at each of the $H$ stages. In the
\emph{late-choice} game the learner has $H-1$ forced moves and then chooses
among $H+1$ arms with means $\frac12+4\varepsilon$ and $\frac12$. Both are
the lower-bound instances of Theorem~\ref{thm:profile}, with
$\varepsilon=\frac1{16}$, and the better arm is drawn at random for each
seed. In the \emph{signal} game the learner chooses one of two arms at
the first stage. At the second it receives one of $m$ equally likely private
signals, makes a forced move and incurs a Bernoulli loss of mean $\frac38$
or $\frac58$, depending only on the arm. In
all synthetic games the opponent has a single strategy, so the gap of the
average plan equals the learner's regret divided by $T$.

\paragraph{Methods and their parameters.}
Let $A$ be the number of actions of a player, $X$ its number of information
sets, $A_{\max}$ its largest menu and $H$ the largest number of its own
decisions in one play. All methods use $\delta=0.05$ and the following
parameters, taken from the theorems of the respective papers.
\begin{itemize}[leftmargin=*,itemsep=1pt,topsep=2pt]
\item \ours{}: Algorithm~\ref{alg:player} with $\kappa=1$, the confidence
factor~\eqref{eq:I} and $c=4I/(9T)$. The card games pay at the end, so we use
the terminal form of Corollary~\ref{cor:terminal} ($H=1$ in~\eqref{eq:I}); we
label the terminal observation by the player's last action in the play.
This amounts to padding shorter paths with forced moves and assigning
the added moves the label of that last action. The synthetic games use pooling (Proposition~\ref{prop:pool}), in the general
form that updates all stages and, where stated, in the terminal form.
\item Adaptive FTRL \citep[Algorithm~2 and Theorem~5.1]{fiegel23}, uniform
reference, with $\eta=2\sqrt{\iota T/(vA)}$ and
$\gamma=\sqrt{2\iota HT/(vA)}$, where $\iota=\ln(3AT/\delta)$ and
$v=1+\log_2(1+T)$.
\item IXOMD \citep[Theorem~3]{kozuno21} with learning rate
$\sqrt{\ln A_{\max}/(THA_{\max})}$ and exploration parameter
$\sqrt{\iota/(2TA_{\max})}$, where $\iota=\ln(3XA_{\max}/\delta)$.
Here we supply $X$ and use the maximum menu size for games with varying
menus. For fixed menu sizes, Remark~4 of \citet{kozuno21} gives the rate
in Table~\ref{tab:rates} without $X$ as an input.
\item Balanced FTRL \citep[Algorithm~1 and Theorem~4.1]{fiegel23} with the
Shannon entropy, learning rate $\sqrt{2H\ln A/(AT)}$ and exploration
parameter $\sqrt{H\iota/(2AT)}$, $\iota=\ln(3A/\delta)$. It receives the
tree, from which it computes its balanced policy.
\end{itemize}
Adaptive FTRL and IXOMD have closed-form updates along the sampled path,
which we implement directly. For \ours{} and Balanced FTRL
we use the solver of Appendix~\ref{app:solver} with a target residual of
$10^{-7}$. The largest residual recorded after a solve in the runs of
Table~\ref{tab:bench} was $\nummaxresidual$ (three significant digits).
Balanced FTRL with Shannon entropy admits a closed-form path update
\citep{fiegel23}. We solve the full-tree objective with an entropy shift of
$10^{-14}$, so the timings refer to this implementation and the iterates
need only approximate the closed-form update. In the card games we assign
each player's loss to that player's last decision for all methods.

\paragraph{Multipliers.}
We use the prescribed parameters as our baseline. They are conservative, and \citet{fiegel23} select a
learning rate for each method and game by a grid search and set the
exploration parameter to a fixed fraction of it. We vary two factors $(a,b)$ in
Appendix~\ref{app:tuned}. For \ours{}, we replace $\eta_t(e)$ by
$a\eta_t(e)$ in~\eqref{eq:weights} and use the resulting rate in
\eqref{eq:offset} before multiplying the offset by $b$. Thus, at fixed
counts, the offset is $ab\,g_t(e)$. For the other methods we multiply
$\eta$ by $a$ and $\gamma$ by $b$ independently. The theoretical guarantees do not extend to arbitrary multipliers.

\paragraph{Protocol.}
Both players run the same method and observe only their own trajectories.
Every method takes the budget $T$ as an input, so each budget is a separate
run. The reported quantity is the exact Nash gap of the pair of average
plans, computed by a best-response recursion over the full tree. Each
configuration is repeated with $\numbenchseeds$ seeds unless stated
otherwise; a seed determines the chance moves and the players' action draws
through two independent generators, so that runs with the same seed are
paired across methods as far as their policies allow. We report means and
two-sided $95\%$ confidence intervals based on Student's $t$ distribution.
For searches over budgets we report the smallest budget on a doubling grid,
starting at $250$, at which the mean gap over the seeds is at most the
target.

\subsection{Card Games with the Prescribed Parameters}\label{app:cards}

\begin{figure}[ht]
\centering
\includegraphics[width=\textwidth]{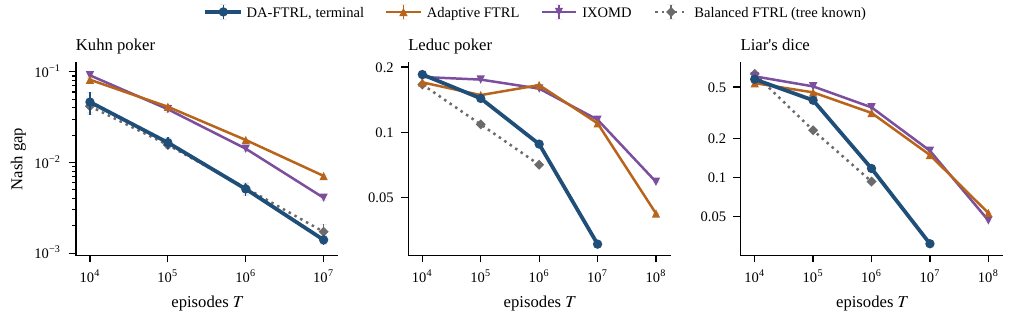}
\caption{Nash gap of the average plans against the budget on the three card
games, with the parameters prescribed by each method's theorem. Points are
means over five seeds and bars are $95\%$ confidence intervals; each point
is a separate run. The numbers are those of Tables~\ref{tab:bench}
and~\ref{tab:large}.}\label{fig:bench}
\end{figure}

\paragraph{Budgets up to $10^6$.}
Figure~\ref{fig:bench} displays Tables~\ref{tab:bench} and~\ref{tab:large}.
On Kuhn poker the gaps of \ours{} and of Balanced FTRL agree within their
confidence intervals at every budget, and at $T=10^7$ the gap of \ours{} is
smaller than those of Adaptive FTRL and IXOMD by factors of
$\numratiokuhnadaptiveTseven$ and $\numratiokuhnixomdTseven$. On Leduc poker
and Liar's dice uniform play has gaps of $\numuniformgapleduc$ and
$\numuniformgapliarsfour$, and after $10^4$ episodes no method has moved far
from it; the gap of Adaptive FTRL is then below that of \ours{} by
$\numadaptivebelowleducTfour\%$ and $\numadaptivebelowliarsfourTfour\%$. From $10^5$ episodes on \ours{} is ahead of
both methods for unknown trees, at $10^6$ by factors of
$\numratioleducadaptiveTsix$ and $\numratioleducixomdTsix$ on Leduc poker and
of $\numratioliarsfouradaptiveTsix$ and $\numratioliarsfourixomdTsix$ on Liar's
dice. Balanced FTRL, which knows the tree, has a gap below that of
\ours{} by $\numbalancedbelowleducTsix\%$ and
$\numbalancedbelowliarsfourTsix\%$ on these two games at $T=10^6$.

\begin{table}[ht]
\centering\small
\setlength{\tabcolsep}{4.5pt}
\caption{Leduc poker and Liar's dice with the prescribed parameters at
budgets up to $10^8$ episodes: gap ($\times10^{-2}$, mean and $95\%$ interval
over five seeds) and mean training time of one run of self-play in seconds
on one core, without the evaluation of the gap. Bold marks the smallest gap
among the methods that do not know the tree at the budgets at which all three
were run, and a dash means that the configuration was not run (one run of
\ours{} with $10^8$ episodes would take about $\numhoursliarsfourdaTeight$
to $\numhoursleducdaTeight$ hours). The times for Balanced FTRL refer to the
solver of Appendix~\ref{app:solver}.}\label{tab:large}
\begin{tabular}{@{}llcccccccc@{}}
\toprule
 & & \multicolumn{4}{c}{Gap ($\times10^{-2}$) after $T$ episodes} & \multicolumn{4}{c}{Time (s)}\\
\cmidrule(lr){3-6}\cmidrule(l){7-10}
Game & Method & $10^5$ & $10^6$ & $10^7$ & $10^8$ & $10^5$ & $10^6$ & $10^7$ & $10^8$\\
\midrule
Leduc poker & DA-FTRL & $\mathbf{14.3}\pm0.2$ & $\mathbf{8.81}\pm0.03$ & $\mathbf{3.04}\pm0.02$ & -- & $8.68$ & $94$ & $1281$ & -- \\
 & Adaptive FTRL & $14.8\pm0.2$ & $16.5\pm0.1$ & $11.0\pm0.1$ & $4.209\pm0.003$ & $0.06$ & $0.61$ & $6.12$ & $55$ \\
 & IXOMD & $17.5\pm0.1$ & $15.9\pm0.1$ & $11.43\pm0.03$ & $5.90\pm0.02$ & $0.03$ & $0.34$ & $3.69$ & $32$ \\
 & Balanced FTRL & $10.9\pm0.1$ & $7.07\pm0.04$ & -- & -- & $9.31$ & $104$ & -- & -- \\
\addlinespace
Liar's dice & DA-FTRL & $\mathbf{39.5}\pm0.8$ & $\mathbf{11.8}\pm0.2$ & $\mathbf{3.10}\pm0.06$ & -- & $5.99$ & $93$ & $947$ & -- \\
 & Adaptive FTRL & $45.4\pm0.4$ & $31.5\pm0.2$ & $14.9\pm0.1$ & $5.34\pm0.02$ & $0.06$ & $0.65$ & $6.12$ & $48$ \\
 & IXOMD & $50.5\pm0.2$ & $34.8\pm0.4$ & $16.1\pm0.2$ & $4.68\pm0.06$ & $0.03$ & $0.27$ & $3.02$ & $25$ \\
 & Balanced FTRL & $23.2\pm0.4$ & $9.34\pm0.16$ & -- & -- & $6.80$ & $79$ & -- & -- \\
 
\bottomrule
\end{tabular}
\end{table}

\paragraph{Why the curves of the baselines are flat.}
On Leduc poker the gap of Adaptive FTRL is not monotone in the budget
($\numgapleducadaptiveTfive$, $\numgapleducadaptiveTsix$ and
$\numgapleducadaptiveTseven$ in units of $10^{-2}$ at $10^5$, $10^6$ and
$10^7$ episodes). The confidence intervals at $10^5$ and $10^6$ episodes
are disjoint (Table~\ref{tab:large}). Each budget starts a fresh run.
The prescribed $\gamma=\sqrt{2\iota HT/(vA)}$ grows with the budget, so the
initial offset is larger in a longer run. The
learning rate of IXOMD, $\sqrt{\ln A_{\max}/(THA_{\max})}$, is small for the
whole run. The multipliers of Appendix~\ref{app:tuned} remove most of both
effects.

\begin{figure}[ht]
\centering
\includegraphics[width=\textwidth]{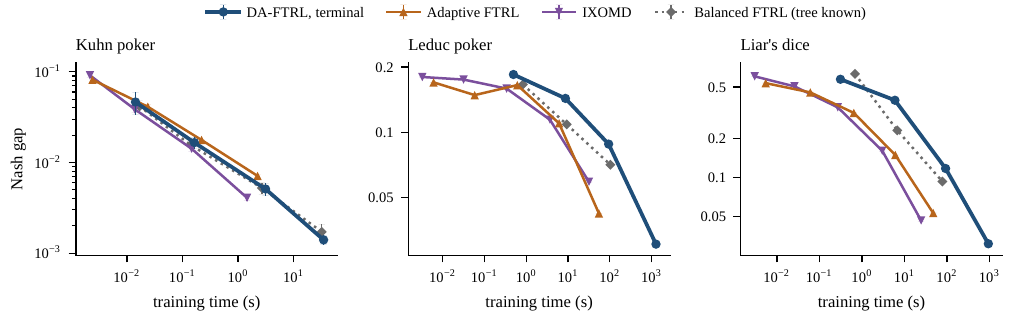}
\caption{The runs of Figure~\ref{fig:bench} against the mean training time of
one run of self-play (both players, one core, without the evaluation of the
gap). For Balanced FTRL we timed the solver of Appendix~\ref{app:solver}.}\label{fig:time}
\end{figure}

\paragraph{Larger budgets and computing time.}
Table~\ref{tab:large} continues the three methods for unknown trees to
$10^7$ episodes and the two methods with path updates to $10^8$. At $10^7$
episodes the gap of \ours{} is smaller than those of Adaptive FTRL and IXOMD
by factors of $\numratioleducadaptiveTseven$ and $\numratioleducixomdTseven$
on Leduc poker and of $\numratioliarsfouradaptiveTseven$ and
$\numratioliarsfourixomdTseven$ on Liar's dice; it is also smaller than their
gaps after $10^8$ episodes. To match the gap of \ours{} at $10^6$ episodes,
we estimate that Adaptive FTRL and IXOMD need about $\numepisoderatioleducadaptive$ and $\numepisoderatioleducixomd$
million on Leduc poker, and $\numepisoderatioliarsfouradaptive$ and
$\numepisoderatioliarsfourixomd$ million on Liar's dice. We interpolate
linearly in $\ln T$ and $\ln\Gap$ between $10^7$ and $10^8$ episodes.
To estimate the training time, we use the mean time per episode at $10^8$
for each path update. On this basis \ours{} takes about
$\numtimeratioleducadaptive$ and $\numtimeratioleducixomd$ times as long
as Adaptive FTRL and IXOMD on Leduc poker, and
$\numtimeratioliarsfouradaptive$ and $\numtimeratioliarsfourixomd$ times
as long on Liar's dice. Table~\ref{tab:timing} gives the cost per episode.
Figure~\ref{fig:time} shows the gap against the training time for all runs.

\subsection{Rate and Offset Multipliers Chosen in Hindsight}\label{app:tuned}

Table~\ref{tab:tune} reports, for each method, game and budget, the gap with
the prescribed parameters and the smallest mean gap over the grid of
multipliers.

\paragraph{Offsets and rates.}
Every method attains its smallest mean gap at a reduced offset. The
selected multiplier $b$ is at most $\numtunedmaxoffset$ in all $\numtunedcases$
cases, and it is $\frac1{256}$ or $\frac1{4096}$ in $\numtunedsmalloffset$ of
them. In $\numtunededgeoffset$ cases it is the smallest multiplier of the
grid, so still smaller offsets may improve the methods further. The offsets
of the theorems control the upper tail of the loss estimates uniformly over
all games, which the high-probability analyses need; on these games that
protection costs more than it gains. The selected rate multipliers lie
between $\frac14$ and $4$ for \ours{}, Balanced FTRL and Adaptive FTRL, and
they are $16$ or $64$ for IXOMD, whose prescribed rate is the most
conservative.

\begin{table}[ht]
\centering\small
\caption{Effect of constant factors. ``Prescribed'' is the gap
($\times10^{-2}$, mean and $95\%$ interval over three seeds) with the
parameters of the theorems, and ``best'' is the smallest mean over a grid of
pairs $(a,b)$, with the pair that attains it. For \ours{} the offset
scales by $ab$ at fixed counts. The values of $b$ are
$\{\frac1{4096},\frac1{256},\frac1{16},1\}$ for all methods; the rate
multipliers are $\{\frac14,1,4,16\}$ for \ours{} and Balanced FTRL,
$\{\frac1{16},\frac14,1,4,16\}$ for Adaptive FTRL and $\{1,4,16,64,256\}$ for
IXOMD. At $T=10^6$ Balanced FTRL is not run, and on Leduc poker and Liar's
dice the grid of \ours{} is reduced to rates $\{1,4\}$ and offsets
$\{\frac1{4096},\frac1{256},\frac1{16}\}$. Bold marks the smallest mean among the methods
that do not know the tree, separately for the two columns. The multipliers
are selected in hindsight, separately for each method, game and
budget.}\label{tab:tune}
\begin{tabular}{@{}lllccl@{}}
\toprule
Game & $T$ & Method & Prescribed & Best in grid & Rate, offset\\
\midrule
Kuhn poker & $10^5$ & DA-FTRL & $\mathbf{1.32}\pm0.36$ & $\mathbf{0.96}\pm0.15$ & $4$, $1/16$ \\
 &  & Adaptive FTRL & $3.98\pm0.17$ & $1.04\pm0.34$ & $1$, $1/4096$ \\
 &  & IXOMD & $3.90\pm0.74$ & $1.03\pm0.94$ & $16$, $1/256$ \\
 &  & Balanced FTRL & $1.52\pm0.13$ & $1.04\pm0.18$ & $1$, $1/16$ \\
\addlinespace
Kuhn poker & $10^6$ & DA-FTRL & $\mathbf{0.45}\pm0.13$ & $\mathbf{0.31}\pm0.09$ & $4$, $1/4096$ \\
 &  & Adaptive FTRL & $1.77\pm0.09$ & $0.39\pm0.27$ & $1/4$, $1/4096$ \\
 &  & IXOMD & $1.36\pm0.04$ & $0.38\pm0.13$ & $16$, $1/4096$ \\
\addlinespace
Leduc poker & $10^5$ & DA-FTRL & $\mathbf{14.3}\pm0.3$ & $8.73\pm0.35$ & $4$, $1/4096$ \\
 &  & Adaptive FTRL & $14.9\pm0.4$ & $9.22\pm0.32$ & $1$, $1/4096$ \\
 &  & IXOMD & $17.5\pm0.2$ & $\mathbf{8.59}\pm0.68$ & $64$, $1/4096$ \\
 &  & Balanced FTRL & $10.8\pm0.1$ & $9.14\pm0.50$ & $4$, $1/4096$ \\
\addlinespace
Leduc poker & $10^6$ & DA-FTRL & $\mathbf{8.80}\pm0.09$ & $\mathbf{3.83}\pm0.34$ & $4$, $1/4096$ \\
 &  & Adaptive FTRL & $16.5\pm0.1$ & $4.77\pm0.08$ & $1$, $1/4096$ \\
 &  & IXOMD & $15.9\pm0.1$ & $3.95\pm0.25$ & $64$, $1/4096$ \\
\addlinespace
Liar's dice & $10^5$ & DA-FTRL & $\mathbf{39.3}\pm1.4$ & $\mathbf{12.6}\pm1.8$ & $4$, $1/4096$ \\
 &  & Adaptive FTRL & $45.5\pm1.1$ & $14.0\pm1.4$ & $1$, $1/256$ \\
 &  & IXOMD & $50.5\pm0.6$ & $16.0\pm2.7$ & $64$, $1/256$ \\
 &  & Balanced FTRL & $23.2\pm1.0$ & $13.4\pm2.4$ & $4$, $1/256$ \\
\addlinespace
Liar's dice & $10^6$ & DA-FTRL & $\mathbf{11.7}\pm0.4$ & $\mathbf{4.03}\pm1.06$ & $4$, $1/4096$ \\
 &  & Adaptive FTRL & $31.6\pm0.4$ & $4.92\pm0.60$ & $1$, $1/256$ \\
 &  & IXOMD & $34.8\pm1.0$ & $4.65\pm0.44$ & $16$, $1/4096$ \\
 
\bottomrule
\end{tabular}
\end{table}

\paragraph{Comparison.}
With the selected multipliers \ours{} has the smallest mean gap among the
methods that do not know the tree in $\numtunedwins$ of the $\numtunedrows$
combinations of game and budget, and in the remaining one it is within
$\numtunedshortfall\%$ of the smallest. In all six cases the intervals for \ours{} and the better of the two
other methods with unknown trees overlap. These intervals describe the
three runs at the selected settings. They do not account for the search
over settings or test the difference between paired means. The multipliers improve \ours{} by factors of
$\numtunedgainminda$ to $\numtunedgainmaxda$, Adaptive FTRL by
$\numtunedgainminadaptive$ to $\numtunedgainmaxadaptive$ and IXOMD by
$\numtunedgainminixomd$ to $\numtunedgainmaxixomd$. The advantage of \ours{}
in Table~\ref{tab:bench} therefore comes mostly from prescribed parameters
that are closer to its best ones. At $T=10^6$ on the two larger games \ours{}
is tuned over fewer grid points than the other methods, which can only work
against it. The ``best'' column is optimistic for every method, since the
multipliers are selected on the reported runs, and neither
Theorem~\ref{thm:regret} nor the theorems of the other methods cover the
selected values.

\subsection{The Continue-or-Exit Game}

\begin{figure}[ht]
\centering
\includegraphics[width=\textwidth]{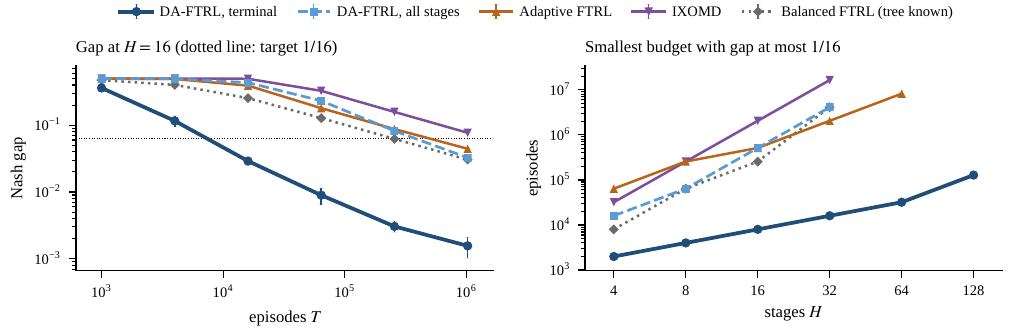}
\caption{The continue-or-exit game of Figure~\ref{fig:hard}(b) with
$\Delta=\frac12$. Left: gap against the budget for $H=16$ (mean and $95\%$
interval over five seeds; each point is a separate run). Right: the smallest
budget on a doubling grid at which the mean gap is at most $\frac1{16}$; the
numbers are those of Table~\ref{tab:comb}.}\label{fig:comb}
\end{figure}

Figure~\ref{fig:comb} and Table~\ref{tab:comb} report the gap at $H=16$ and
the budgets at which the gap falls to $\frac1{16}$. The terminal form of
\ours{} keeps statistics only for the $H+1$ labels of the last stage. Its
budget is $500H$ up to $H=64$ and $1000H$ at $H=128$,
with a fitted exponent of $\numcombslopedaterm$; Corollary~\ref{cor:terminal}
predicts linear growth up to logarithmic factors. The general form keeps
statistics at all stages and pays for them: its bound is of order
$(\sum_{h=1}^{H}\sqrt{h+1})^2\approx\frac49H^3$, and its fitted exponent is
$\numcombslopeda$. The general form does not use that the losses of the first
$H-1$ stages vanish; the terminal form is the right one when the players know
that only the last reward varies.

\begin{table}[ht]
\centering\small
\caption{Continue-or-exit game with $\Delta=\frac12$: smallest budget on the
doubling grid at which the mean gap over five seeds is at most
$\frac1{16}$. Bold marks the smallest budget among the methods that do not
know the tree. The last row is the least-squares slope of $\ln T$ against
$\ln H$ over the rows shown. A dash means that the configuration was not
run.}\label{tab:comb}
\begin{tabular}{@{}lccccc@{}}
\toprule
 & \multicolumn{2}{c}{\ours{}} & & & Balanced FTRL\\
\cmidrule(lr){2-3}
$H$ & terminal & all stages & Adaptive FTRL & IXOMD & (tree known)\\
\midrule
$4$ & $\mathbf{2{,}000}$ & $16{,}000$ & $64{,}000$ & $32{,}000$ & $8{,}000$ \\
$8$ & $\mathbf{4{,}000}$ & $64{,}000$ & $256{,}000$ & $256{,}000$ & $64{,}000$ \\
$16$ & $\mathbf{8{,}000}$ & $512{,}000$ & $512{,}000$ & $2{,}048{,}000$ & $256{,}000$ \\
$32$ & $\mathbf{16{,}000}$ & $4{,}096{,}000$ & $2{,}048{,}000$ & $16{,}384{,}000$ & $4{,}096{,}000$ \\
$64$ & $\mathbf{32{,}000}$ & -- & $8{,}192{,}000$ & -- & -- \\
$128$ & $\mathbf{128{,}000}$ & -- & -- & -- & -- \\
\midrule
fitted exponent & $1.14$ & $2.70$ & $1.70$ & $3.00$ & $2.90$ \\
 
\bottomrule
\end{tabular}
\end{table}

Adaptive FTRL needs $32$ to $256$ times the budget of the terminal form for
$H\le64$, with a fitted exponent of $\numcombslopeadaptive$. Compared with
the general form of \ours{} it needs four times as many episodes for
$H\le8$, the same number at $H=16$ and half as many at $H=32$, where it is
also ahead of Balanced FTRL. Theorem~\ref{thm:comb} gives an asymptotic lower bound of order $H^4$
for a high-probability guarantee at fixed accuracy on this family. The
table measures a mean over seeds. Moreover, none of its Adaptive FTRL
runs satisfies $\eta\Delta\le H/2048$, the condition used in the
second part of Theorem~\ref{thm:published-comb}. We omitted the
configurations marked by a dash because extrapolating the fitted slopes
from the last measured budgets gave estimates above $10^7$ episodes per run.

\subsection{Single-Decision Games}

\begin{table}[ht]
\centering\small
\caption{Budgets of Figure~\ref{fig:profile}: early-choice and late-choice
games with $\varepsilon=\frac1{16}$, smallest budget on the doubling grid at
which the mean gap over five seeds is at most $\frac1{16}$. Bold marks the
smallest budget among the methods that do not know the tree, and the rows labeled
``exponent'' give the least-squares slope of $\ln T$ against $\ln H$.}\label{tab:profile}
\begin{tabular}{@{}llcccc@{}}
\toprule
Game & $H$ & \ours{} & Adaptive FTRL & IXOMD & Balanced FTRL (tree known)\\
\midrule
early choice & $2$ & $\mathbf{2{,}000}$ & $8{,}000$ & $\mathbf{2{,}000}$ & $1{,}000$ \\
 & $4$ & $\mathbf{4{,}000}$ & $64{,}000$ & $\mathbf{4{,}000}$ & $2{,}000$ \\
 & $8$ & $16{,}000$ & $256{,}000$ & $\mathbf{8{,}000}$ & $16{,}000$ \\
 & $16$ & $\mathbf{128{,}000}$ & $2{,}048{,}000$ & $256{,}000$ & $256{,}000$ \\
 & $32$ & $\mathbf{512{,}000}$ & $8{,}192{,}000$ & $1{,}024{,}000$ & $512{,}000$ \\
 & exponent & $2.10$ & $2.50$ & $2.40$ & $2.50$ \\
\addlinespace
late choice & $2$ & $\mathbf{2{,}000}$ & $16{,}000$ & $4{,}000$ & $1{,}000$ \\
 & $4$ & $\mathbf{4{,}000}$ & $64{,}000$ & $16{,}000$ & $2{,}000$ \\
 & $8$ & $\mathbf{16{,}000}$ & $512{,}000$ & $64{,}000$ & $8{,}000$ \\
 & $16$ & $\mathbf{32{,}000}$ & $2{,}048{,}000$ & $256{,}000$ & $32{,}000$ \\
 & $32$ & $\mathbf{128{,}000}$ & $8{,}192{,}000$ & $2{,}048{,}000$ & $128{,}000$ \\
 & exponent & $1.50$ & $2.30$ & $2.20$ & $1.80$ \\
 
\bottomrule
\end{tabular}
\end{table}

In the early-choice game $\Phi=H^2$, and in the late-choice game $\Phi=H$.
The budgets of \ours{} have fitted exponents $\numrootrepslopeda$ and
$\numlateslopeda$. The second exponent exceeds one. Over this range the factor $I^2$
in the upper bound roughly doubles, and the grid resolves budgets
only up to a factor of two. Adaptive FTRL has exponents $\numrootrepslopeadaptive$
and $\numlateslopeadaptive$ and needs $4$ to $64$ times the budget of
\ours{}. Its prescribed exploration parameter $\gamma$ is of order $\sqrt T$
in both games, and since one visit increases $1+n_t(e)$ by a factor of at
most $1+1/\gamma$, an action needs more than $\gamma\ln\gamma$ visits
before its offset $\gamma/(1+n_t(e))$ falls below one when $\gamma>1$. Among the methods that do not
know the tree \ours{} needs the smallest budget, or ties for it, in $\numprofilewins$ of the
ten cases, and its budget is within a factor of two of that of Balanced FTRL
in all ten.

\subsection{Ablations}

\begin{table}[ht]
\centering\small
\caption{Variants of \ours{} on the card games (gap $\times10^{-2}$, mean
and $95\%$ interval over five seeds; bold marks the smallest mean). The
second variant uses $\kappa=\sqrt I$ (Corollary~\ref{cor:confidence}). The
third replaces the rate~\eqref{eq:rate} by the unit-prior rate described in
the text.}\label{tab:ablate}
\begin{tabular}{@{}llccc@{}}
\toprule
Game & $T$ & \ours{} ($\kappa=1$) & $\kappa=\sqrt I$ & unit prior\\
\midrule
Kuhn poker & $10^5$ & $\mathbf{1.66}\pm0.23$ & $2.36\pm0.23$ & $5.09\pm0.27$ \\
Kuhn poker & $10^6$ & $\mathbf{0.51}\pm0.08$ & $0.95\pm0.09$ & $1.61\pm0.04$ \\
Leduc poker & $10^5$ & $\mathbf{14.3}\pm0.2$ & $15.5\pm0.3$ & $17.3\pm0.2$ \\
Liar's dice & $10^5$ & $\mathbf{39.5}\pm0.8$ & $44.3\pm0.7$ & $49.9\pm0.6$ \\
 
\bottomrule
\end{tabular}
\end{table}

\paragraph{Unit prior.}
A natural alternative to~\eqref{eq:rate} keeps a prior count of one for
every action, independently of the stage: the weight of a sampled action is
$r_{h,t}(1+n_t(e))$ and its offset is $(4I'+\kappa/r_{h,t})/(1+n_t(e))$, with
$I'=\ln(16H(T+1)^4/\delta)$ and shift $c=1/(3+2T)$. This variant satisfies
a regret bound of the same form, $48\,I'\sum_{h=1}^{H}\sqrt{TV_{i,h}}$, for
$\kappa=1$. Appendix~\ref{app:verification} describes the Lean proofs
for both schedules. At fixed $r=r_{h,t}$ and $n=n_t(e)>0$, the ratio of
the weight in~\eqref{eq:weights} to the unit-prior weight is
$(r^{-2}+n)/(1+n)$. For $\kappa=1$ the unit-prior offset limits each
reach estimate to $r(1+n)$ or less, even if the sampled action has
very little mass. In Table~\ref{tab:ablate}
its gap is larger than that of \ours{} by factors between $\numablunitmin$
and $\numablunitmax$.

\paragraph{Exploration parameter.}
The choice $\kappa=\sqrt I$ improves the dependence of the bound on the
confidence level (Corollary~\ref{cor:confidence}), but it enlarges the
offsets ($\sqrt I$ lies between $4.3$ and $4.7$ at these budgets), and the gap grows by factors
between $\numablkappamin$ and $\numablkappamax$. This agrees with
Appendix~\ref{app:tuned}: in these games smaller offsets are better than the
ones required by the high-probability analysis.

\begin{table}[ht]
\centering\small
\caption{Signal game with $m$ private signals after $T=20{,}000$ episodes
(gap $\times10^{-2}$, mean and $95\%$ interval over five seeds). Without
pooling the second stage has $2m$ actions; with pooling it has two labels.
Bold marks the smaller mean before rounding. At $m=1$ the two updates
coincide in exact arithmetic. The recorded means differ by about $10^{-10}$
before rescaling.}\label{tab:pool}
\begin{tabular}{@{}cccc@{}}
\toprule
signals $m$ & actions at stage 2 & pooled & not pooled\\
\midrule
$1$ & $2$ & $1.18\pm0.09$ & $\mathbf{1.18}\pm0.09$ \\
$4$ & $8$ & $\mathbf{1.18}\pm0.09$ & $2.14\pm0.24$ \\
$16$ & $32$ & $\mathbf{1.18}\pm0.09$ & $4.15\pm0.44$ \\
$64$ & $128$ & $\mathbf{1.18}\pm0.09$ & $7.73\pm0.31$ \\
$256$ & $512$ & $\mathbf{1.18}\pm0.09$ & $10.4\pm0.2$ \\
 
\bottomrule
\end{tabular}
\end{table}

\paragraph{Pooling.}
In the signal game the loss does not depend on the signal, so the $2m$
forced actions of the second stage carry two distinct pieces of information.
Without pooling the gap grows with $m$, roughly like $\sqrt m$ up to $m=64$,
as the count $V_2$ in Theorem~\ref{thm:regret} suggests. With pooling, the signal never enters the update. For each seed, the
recorded gaps coincide across all values of $m$
(Table~\ref{tab:pool}).

\subsection{Computation}

\begin{table}[ht]
\centering\small
\caption{Cost per episode of self-play (both players, $T=10^5$, one seed,
one core). Steps count Newton and Frank--Wolfe iterations of \ours{}
across all components, averaged per player per episode. The second
column gives the numbers of actions of the two players.}\label{tab:timing}
\begin{tabular}{@{}lcccccc@{}}
\toprule
 & & \multicolumn{2}{c}{\ours{}} & Balanced FTRL & Adaptive FTRL & IXOMD\\
\cmidrule(lr){3-4}
Game & actions & $\mu$s & steps & $\mu$s & $\mu$s & $\mu$s\\
\midrule
Kuhn poker & 12/12 & $1.5$ & $1.93$ & $1.3$ & $0.22$ & $0.16$ \\
Liar's dice, 3 sides & 189/189 & $17.2$ & $1.84$ & $17.1$ & $0.41$ & $0.19$ \\
Leduc poker & 1092/1092 & $84.5$ & $3.19$ & $89.4$ & $0.58$ & $0.34$ \\
Liar's dice, 4 sides & 1020/1020 & $56.7$ & $1.80$ & $67.4$ & $0.59$ & $0.27$ \\
Liar's dice, 5 sides & 5115/5115 & $209.1$ & $1.70$ & $311.3$ & $0.79$ & $0.44$ \\
 
\bottomrule
\end{tabular}
\end{table}

\paragraph{Cost per episode.}
In Table~\ref{tab:timing}, \ours{} averages $\numstepsliarsfiveda$ to
$\numstepsleducda$ iterations per player per episode. To compare costs
across games we divide the time per episode by this mean and by
$\sum_{i\in\{X,Y\}}A_i/R_i$, where $A_i$ is the number of actions of player
$i$ and $R_i$ counts its root information sets.
The resulting times range from $\numperactionmin$ to
$\numperactionmax\,\mu$s. This normalization uses average component sizes.
A rescaling can affect several components, and the simulator also fills
in the unrecorded parts of the plan. On Leduc poker an episode costs $\numusleducda\,\mu$s, which is
$\numcostratioleducadaptive$ times the cost of Adaptive FTRL and
$\numcostratioleducixomd$ times that of IXOMD; on the largest game of the
table the ratios are $\numcostratioliarsfiveadaptive$ and
$\numcostratioliarsfiveixomd$. The path updates do not depend on the size of
the tree beyond the length of a play and the size of a menu. The cost of an
episode of \ours{} increases with the length of the run: in the runs with
$10^7$ episodes it is $\numusleducdaTseven\,\mu$s on Leduc poker
(Table~\ref{tab:large}).

\paragraph{Environment.}
The original runs used C++17 with GCC~13.3
(\texttt{-O3 -march=native}) and Python~3.13 with NumPy, SciPy,
pandas and Matplotlib. They ran on two cores of
an Intel Xeon processor at $2.1$\,GHz and $8$\,GB of memory, two runs at a
time, except those of Table~\ref{tab:timing}, which ran alone. The machine
is shared, and the training times of the ten longest runs differ by up to
$30\%$ between seeds of the same configuration. The training time of all
runs together is about $\numtotalhours$ core-hours; the exact evaluation of
the gap and the bookkeeping of the average plans come on top of it.

In three IXOMD runs on four-sided Liar's dice with $a=256$, exponential
weights underflowed and left four checkpoints undefined. We repeated
those three runs with the same seeds and a log-domain fallback
(Apple Clang~21 on Arm64, \texttt{-O3 -ffp-contract=off}). The supplement
retains the original rows. The replacements change neither the selected
pairs nor the reported gaps in Table~\ref{tab:tune}. None of these runs
enters the timing comparisons.

\FloatBarrier

% ---------------------------------------------------------------------------
\section{Verification}\label{app:verification}
% ---------------------------------------------------------------------------

The supplement contains the Lean proofs, the simulator and the data used
for the numerical checks, together with a guide that lists the formal
statements and explains how to check them.

\paragraph{Formal proofs.}
The Lean development uses Lean~4.33.0 and a fixed revision of Mathlib. We model a finite game with perfect recall, derive
the sampling probabilities from the chance kernel and both plans, and
construct the update from each player's own record. The proofs cover the
following results.
\begin{itemize}[leftmargin=*,itemsep=1pt,topsep=2pt]
\item \emph{Regret.} For the reach-balanced rates, the development proves
the bound for arbitrary $\kappa>0$ (Proposition~\ref{apd:general}), the
constants $22I$ and $25I^2$ in Theorem~\ref{thm:regret}, and
Corollaries~\ref{cor:hc}, \ref{cor:strategic} and~\ref{cor:confidence}.
The single-player result allows the opponent to randomize and adapt to
earlier episodes. There is a separate proof for the unit prior with
$\kappa=1$ in Appendix~\ref{app:experiments}.
\item \emph{Episode complexity.} The proofs include the upper and lower
bounds for depth profiles and total action budgets
(Theorems~\ref{thm:profile}, \ref{thm:depthbudgets}
and~\ref{thm:cap-complexity}), the exact-profile and regret results
(Corollaries~\ref{cor:exactprofile} and~\ref{cor:profile-regret}),
pooling, terminal payoffs and the upper bound for branching trees
(Proposition~\ref{prop:pool} and Corollaries~\ref{cor:terminal}
and~\ref{cor:branch}).
\item \emph{Adaptive FTRL.} The development proves both fixed-budget
bounds in Theorem~\ref{thm:published-comb}, their consequence in
Theorem~\ref{thm:comb} and the binary example in
Lemma~\ref{lem:published-binary}.
\item \emph{Stopping.} The proofs cover the one-bit rule
(Proposition~\ref{prop:readiness}), the cost of stopping without messages
(Proposition~\ref{prop:clock}), the lower bound for a rarely observed menu and the expected gap before training
(Theorem~\ref{thm:zeroradius}).
\item \emph{Optimization.} The proofs cover the reduction to the
recorded tree, elimination for the equality-constrained Newton step,
local water filling, the linear minimization oracle and the regret
bound with residuals. These are results in real arithmetic. The proofs
do not establish convergence within the iteration limit or certify
the floating-point code.
\end{itemize}
For the experiments in Appendix~\ref{app:experiments}, Lean also verifies
the game sizes, the value of Kuhn poker and the equivalence of the two
normalizations of the IXOMD update in real arithmetic. It also derives
the path updates of Adaptive FTRL and IXOMD and bounds the effect of
the entropy shift on the objective of Balanced FTRL. Given the reported
budgets, it checks all 13 least-squares exponents before rounding.

After building the library, the audit checks which axioms its
declarations use. Neither the simulation results nor the correspondence
between the program and the mathematical model follow from that check.

\paragraph{Numerical checks of the analysis.}
In \texttt{verification/numeric}, \texttt{check\_constants.py} evaluates
selected inequalities on parameter grids and \texttt{worked\_example.py}
reproduces the examples in Appendix~\ref{app:worked}.
The script \texttt{proof\_replay.py} checks 390 archived runs on synthetic
games with known reaches (13 configurations, three budgets and ten seeds).
For the optimal pure comparator, it checks
Lemma~\ref{apd:ftrl} with the residual allowance of
Appendix~\ref{app:approx}. At visits to labels with nonconstant mass it
checks~\eqref{apd:counts} and $c\le g_t(e)$. It also compares regret with
the bound of Proposition~\ref{apd:general} on the retained strategic
stages. All four checks passed in every run. Estimated regret was at
most $0.88$ times the sum of the stability and penalty terms alone.
Regret was at most $0.01$ times the theoretical bound.

\paragraph{Reported intervals.}
For samples of three and five observations, Lean bounds the Student
critical values to within $10^{-12}$. Using these bounds and the archived
decimal observations, \texttt{check\_intervals.py} verifies the rounding of
all 136 printed means and interval half-widths with rational arithmetic.

\paragraph{Checks of the implementation.}
The simulator tests check the numbers of information sets and actions in
the card games and compare the estimated value of Kuhn poker with $-\frac1{18}$. For Leduc poker, after $10^6$ iterations of
counterfactual regret minimization \citep{zinkevich07}, the gap was
$0.0018$ chips in both the original test and the check with Apple Clang.
The corresponding payoffs to the first player were $-0.0858$ and
$-0.0859$ chips. In the latter test the two best responses bounded
the value between $-0.086755$ and $-0.084955$ chips. This interval
contains the value $-0.085606$ from the sequence-form test in
OpenSpiel \citep{lanctot19}. The tests also run the solver on random instances
against an independent evaluation of its certificate and against runs from
random starting points. For each run of \ours{} we record the largest certificate returned by
a solve. The tests also cover the two implementation corrections described
in the AI Disclosure Statement.

\paragraph{Bibliography.}
For every reference with a DOI or an arXiv identifier, the identifier was
resolved and the returned title, authors and year were compared with the
entry.

\end{document}